\documentclass[12pt, leqno, notitlepage]{article}

\usepackage{amssymb}
\usepackage{amsmath}
\usepackage{amsthm}
\usepackage{latexsym}
\usepackage{amsfonts}
\usepackage{blkarray}
\usepackage{xcolor}
\usepackage{bbm}
\usepackage{xfrac}
\usepackage{fullpage,graphicx,lscape,fancybox,shapepar,indentfirst,setspace,easybmat, accents,mathtools}
\usepackage{caption}
\usepackage{subcaption}
\usepackage{sgame,color}
\usepackage{calligra}
\usepackage{float}
\usepackage{apptools}
\usepackage{chngcntr}
\usepackage{enumitem}
\usepackage{tikz}
\usepackage{natbib}
\usepackage[colorlinks=true,anchorcolor=red,citecolor=blue,linkcolor=red,breaklinks=true]{hyperref}
\usepackage[T1]{fontenc} 
\usepackage{mlmodern}
\allowdisplaybreaks[1]

\usepackage{titlesec}
\titlespacing{\section}{0pt}{0pt plus 0pt minus 0pt}{0pt plus 0pt minus 0pt} 
\titlespacing{\subsection}{0pt}{0pt plus 0pt minus 0pt}{0pt plus 0pt minus 0pt} 
\usepackage{titlesec}

\titleformat*{\section}{\large\bfseries}

\titleformat*{\subsection}{\normalsize\bfseries}

\DeclareMathOperator{\interior}{int}
\DeclareMathOperator{\diag}{diag}
\DeclareMathOperator{\sgn}{sgn}

\makeatletter
 \newcommand{\linkdest}[1]{\Hy@raisedlink{\hypertarget{#1}{}}}
\makeatother

\everydisplay=\expandafter{\the\everydisplay\setstretch{1}}

\usepackage{xpatch}
\makeatletter
\AtBeginDocument{\xpatchcmd{\@thm}{\thm@headpunct{.}}{\thm@headpunct{}}{}{}}
\makeatother

\newcommand{\ubar}[1]{\underaccent{\bar}{#1}}

\newcommand{\inlinered}{\tikz[baseline=-0.5ex]\draw[thick,red] (0,0) -- (2em,0);}
\newcommand{\inlinedashred}{\tikz[baseline=-0.5ex]\draw[dashed, thick,red] (0,0) -- (2em,0);}
\newcommand{\inlineblack}{\tikz[baseline=-0.5ex]\draw[thick,black] (0,0) -- (2em,0);}
\newcommand{\inlinedashblack}{\tikz[baseline=-0.5ex]\draw[dashed, thick,black] (0,0) -- (2em,0);}

\makeatletter

\theoremstyle{plain}

\newtheorem{Theorem}{Theorem}

\newtheorem{Proposition}{Proposition}

\newtheorem{fact}{Fact}
\newtheorem{caveat}{Caveat}

\newtheorem{Corollary}{Corollary}
\newtheorem{definition}{Definition}

\newtheorem{lemma}{Lemma}
\newtheorem{remark}{Remark}

\newtheorem{ATheorem}{Theorem}
\newtheorem{Alemma}{Lemma}

\AtAppendix{\counterwithin{ATheorem}{section}}
\AtAppendix{\counterwithin{Alemma}{section}}
\AtAppendix{\counterwithin{ACorollary}{section}}

\makeatletter
\renewenvironment{proof}[1][\proofname]{\par
  \pushQED{\qed}%
  \normalfont \topsep 0\p@\@plus0\p@\relax
  \trivlist
  \item[\hskip\labelsep
        \itshape
    #1\@addpunct{.}]\mbox{}
}{%
  \popQED\endtrivlist\@endpefalse
}
\makeatother

\DeclareMathAlphabet{\mathpzc}{OT1}{pzc}{m}{it}

\DeclareMathAlphabet{\mathcalligra}{T1}{calligra}{m}{n}

\begin{document}

\title{Nice Bargaining Games\thanks{This paper supersedes an unpublished working paper (\cite{Kalandrakis14}) and constitutes a significant reformulation and expansion of that previous work.  For comments to that earlier work I thank Attila Ambrus, John Duggan, Hulya Eraslan, Hari Govindan, Faruk Gul, Martin Osborne, and Wolfgang Pesendorfer as well as audiences at Princeton University, the Wallis conference on Political Economy, Johns Hopkins University, the Wallis brown bag seminar series at Rochester, the 2012 MPSA, and the 2011 Canadian Public Economics Group.   I am responsible for all errors.}}

\author{Tasos Kalandrakis\thanks{Department of Political Science and Department of Economics, University of Rochester.}}
\date{12/29/2026}
\maketitle

\begin{abstract}
I study a general class of stochastic games of bargaining and coalition formation.  I allow random preference shocks over agreements and intersperse interim strategic form interactions between bargaining stages that can affect state transitions. I show that for almost all payoff parameters there exists a finite, odd number of stationary Markov equilibrium outcome distributions and derive a sufficient condition for uniqueness.  Under a mild extra condition, each equilibrium is locally expressible as a continuously differentiable function of model parameters.  
\end{abstract}

\section{Introduction}
I study a general class of games of non-cooperative bargaining in which players can craft agreements and form coalitions through proposal-making and voting and can also interact strategically within each period both in order to achieve short-term objectives and in order to influence the future strategic environment and/or the balance of power among them.  The main goal is to establish conditions under which these models have a finite set of equilibria all of which satisfy a regularity property that (at a minimum) ensures that for every equilibrium and every sufficiently close nearby game there exists an equilibrium in the nearby game that is close to the original equilibrium.  Such properties of the equilibrium set seem indispensable for most applications. They allow comparative statics analysis under the principle that small causes have small effects. Conversely, models that fail these properties typically exhibit a continuum of fragile solutions that cease to exist with small perturbations of the model. An additional related consideration is that models with a continuum of solutions feature ill-posed equilibrium conditions that may hinder efficient numerical analysis on a computer.  

The class of games covered in this study includes and enriches models widely used in economics and political science.\footnote{A very partial list only meant to illustrate the breadth of applications in this class of models includes models of market exchange (\cite{Gul89}, \cite{RubinsteinWolinsky90}, \cite{ElliottNava19}, \cite{AbreuManea24}); labor relations (\cite{ShakedSutton84}, \cite{FernandezGlazer91}); political regime transition as in \cite{AcemogluRobinson01}; domestic or international conflict (\cite{Fearon04}, \cite{Powell13}); legislative bargaining (\cite{BaronFerejohn89}, \cite{BanksDuggan00,BanksDuggan06}; authoritarian regime politics \cite{Acemogluetal08}; elections and government formation \cite{Austen-SmithBanks88}, etc.  Additional literature is reviewed in sections \ref{s:nice} and \ref{s:special} and the reader is also directed to \cite{EraslanEvdokimov19} and monographs by \cite{Ray07} and \cite{Okada26} for in-depth reviews.} 
It includes as special cases finite state stochastic games as well as continuous action finite state stochastic games with perfect information and moves by nature. I study stationary Markov Perfect Equilibria that meet an extra (and standard) admissibility condition in the voting segment of every bargaining stage. The main results are in Theorems \ref{Th:G}, \ref{Th:Exist}, \ref{Th:CS0}, and \ref{Th:CS1}.  In Theorem \ref{Th:G}, I establish that these games are generically (in a space of payoff parameters) \emph{nice}:\footnote{The term is a nod to the work of Trout Rader (\cite{Rader73}). See Definition \ref{D:nice} and the accompanying discussion in section \ref{s:nice} for an explanation.} They have a finite number of equilibria (up to non-essential multiplicities) all of which are solutions of equilibrium equations that are differentiable at each solution with a non-singular Jacobian.  In Theorem~\ref{Th:Exist}, I show that an equilibrium exists, that for almost all payoff parameters the number of equilibria (in the sense of outcome equivalent classes) is odd, and I establish a uniqueness criterion by evaluating the sign of the Jacobian at each solution.  These arguments rely on topological degree theory for correspondences, in this case using the extension of the degree through function approximations by \cite{CellinaLasota69}, and degree theory for non-smooth functions, as in \cite{Shannon94}. In Theorem \ref{Th:CS0} I show that nice games satisfy the desired stability property so that for every sufficiently close nearby game (with perturbations that include both player payoffs as well as other features of the model such as bargaining protocol probabilities, state transitions, etc.) there always exists an equilibrium near the original equilibrium.  Because equilibrium equations are merely differentiable and not necessarily continuously differentiable at a solution, the nearby equilibrium of the nearby game need not be unique (locally) even though the equilibrium of the original game is locally unique. Theorem \ref{Th:CS1} introduces an extra (and for many purposes mild) condition pertaining to the alignment of gradients of player payoffs at any binding exogenous feasibility constraints.  Under that extra condition \hyperlink{a:CS}{(CS)}, the conclusions of Theorems  \ref{Th:G} and \ref{Th:CS0} are strengthened: Outside a \emph{closed} null set of payoff parameters, equilibrium equations are \emph{continuously} differentiable at each solution and the full force of the classic implicit function theorem can be invoked at each equilibrium. 

Following \citeauthor{Debreu70}'s (\citeyear{Debreu70}) differentiable viewpoint in the study of Walrasian economies, regularity is known to hold generically both for Nash equilibria of finite games in normal form (\cite{Harsanyi73, vanDamme91}, or \cite{GulPearceStacchetti93} for a refined version) and for Markov Perfect equilibria (MPE) of finite stochastic games (\cite{HallerLagunoff00,HeringsPeeters04,DoraszelskiEscobar10,GovindanWilson09}).  The same approach is applied by \citeauthor{KrepsWilson82} (\citeyear{KrepsWilson82}) to finite games in the extensive form.  Because generic payoffs in the extensive form need not be generic in the equivalent strategic form, the corresponding conclusions of their more general theorem take the form of determinacy of the set of \emph{outcome distributions} (instead of determinacy of equilibrium strategy profiles -- Theorem 2 of \cite{KrepsWilson82}, p. 881. See also \cite{GovindanWilson01}).   \cite{MaskinTirole01} show that MPE in \emph{finite} extensive form games are \emph{essential} (\cite{WuJiang62}) a (lower hemi-)continuity property weaker than regularity.  More generally, even generic determinacy of outcome distributions need not obtain in finite strategic form games if payoffs vary over a set of outcomes coarser than the set of pure strategy profiles, as in \cite{GovindanMcLennan01}.

Games analyzed in this study share features with all three classes of games cited above. They are stochastic games in which stage interaction starts with an extensive form involving proposing and voting and is followed by a second stage with a simultaneous move strategic form. At the extensive form stage when players vote on proposals the assignment of within period payoffs is in \emph{outcome} form (with the set of outcomes generally coarser than the set of -- within period -- terminal histories).  Even in the special case all possible action sets are assumed finite (finite action sets are assumed in all above cited studies), determinacy of outcome distributions or regularity of equilibria does not follow from existing theorems.  

Regularity or determinacy of the equilibrium set is certainly in doubt when optimal agreements are selected from continuous sets at the bargaining stage, due to the additional singularities\footnote{These take the form of failure of the Linear Independence Constraint Qualification (LICQ) or Strict Complementary Slackness (SCS).  Such singularities occur already in finite games in normal form where failure of quasi-strictness for a player $i$ choosing from finite action set $A_i$ is tantamount to failure of SCS in the individual best-response program $\max_{\sigma_i\in \Delta^{|A_i|-1}} \sum_{a\in A_i}\sigma_{i}(a)u_i(a,\sigma_{-i})$.} that arise because optimal proposals do not change smoothly with coalition partner reservation values. This failure of smoothness is analogous to the non-differentiable demand case in the theory of general economic equilibrium first addressed in \cite{Rader73}, and is potentially more damaging in the bargaining setting as the optimization problems involved are subject to endogenous constraints from downstream equilibrium play of the non-proposing players. In coalition formation applications, a seemingly critical failure occurs if the proposer's optimization problem can become infeasible, given expectations of future play. As illustrated in the example of Appendix \ref{App:example}, equilibrium existence may require play on the precipice of such a failure when reservation values align to reduce the feasible set of acceptable proposals by a coalition to a single point. The proposer's optimization problem is certainly singular in such cases and fails even the weakest constraint qualification.  Fortunately, such occurrences generically coincide with non-trivial mixed voting strategies (in the spirit of endogenous sharing rules as in \cite{SimonZame90}) which prevent a catastrophic collapse of the set of feasible proposals as equilibrium adjusts to (small) exogenous changes.  Yet, the problem remains that optimal proposals need not be differentiable nor even locally Lipschitz continuous in player continuation payoffs.

An innovation of this study is to replace the solution to the proposer's optimization problem with the solution of a related optimization program that maintains the original constraints but has as its objective to minimize the value of a coalition-specific payoff parameter. To bring the proposer's incentives back into this new program (program \ref{D:PbaruV} of subsection \ref{sub:B}) an added constraint requires that the proposer attains at least her equilibrium surplus at the joint solution (a proposal and payoff parameter).  Unlike the original program, this new program is always feasible and (though it may still fail LICQ) it always satisfies the Mangasarian-Fromovitz constraint qualification (MFCQ). Invoking an authoritative result of \cite{Robinson82},\footnote{\cite{Robinson82} also provides an example of a quadratic program that fails the stronger property of local Lipschitz continuity under the MFCQ and a second order condition (\cite{Robinson82}, p. 219-220).} solutions to these regularized optimization programs are point-wise Lipschitz (pwL) continuous.  This level of smoothness is not enough to apply Sard's Theorem (\cite{Sard42}) and, in fact, the equilibrium mapping can be a multi-valued correspondence due to the manner equilibrium voting is folded into the equilibrium conditions. Nevertheless, this correspondence is almost everywhere differentiable as a function and satisfies Lusin's condition (N), that is, maps sets of measure zero to sets of measure zero.  Using a line of argument originating in \cite{Rader73}, these properties along with a lesser known Theorem of Sard \citep{Sard58} yield Theorem \ref{Th:G}. 

In special environments (such as the legislative bargaining model of section \ref{s:special}) voting on proposed agreements is (essentially) in pure strategies. Another innovation of this study in such settings is to endow the sponsor of the bill (the proposer) with preferences over the coalition that approves (or is at least as well off with) the bill.  This assumption is natural\footnote{The sponsor of a bill may prefer to satisfy some over other coalitions or prefer (not) to rely on the vote of certain political groups or individual legislators.  The reader may recall the sustained -- though eventually unsuccessful -- efforts of the Obama administration to obtain the extra vote of Senator Olympia Snowe (R-ME) for Obamacare in 2009.\label{f:proposer}} and introduces the right amount of richness in the payoff space to ensure generic local uniqueness of solutions, including proposer mixed strategies.  In contrast, and in the absence of such payoff considerations, I have previously \citep{Kalandrakis06} only shown determinacy of equilibria in pure strategies for a special subclass of the models analyzed herein.  I elaborate on a comparison of these results after Proposition \ref{Pr:L} in section \ref{s:special}. A general caveat in that connection is that many models (including those analyzed in \cite{Kalandrakis06}) that are special cases of the model I analyze in this study are defined in a restricted subspace of the payoff parameters of the present model and equilibrium determinacy need not be generic in that subspace. I enter this well-understood caveat for reference: 
\begin{caveat}\label{cav:1}
A property generic in a space of models may fail in a (relatively) open set of positive measure when evaluated on a lower dimensional subset of that space.
\end{caveat}

In that regard, the space of games in this study qualifies as the coarsest possible for the equilibrium concept.  This is most evident in the discrete bargaining model of subsection \ref{sub:D} and Proposition \ref{Pr:D}. An analogous result fails in lower dimensional parameter spaces in which agreement payoffs do not vary with \emph{both} the status quo \emph{and} the proposer, as I show in a companion paper \citep{Kalandrakis26}. This payoff variation matches the partition of histories with respect to which Markov strategies are measurable and also ensures this latter partition is the coarsest possible (generically) as in the objective definition of MPEs of \cite{MaskinTirole01} (see also the discussion in \cite{MailathSamuelson06}). For example, histories that lead to the same proposal at the same status quo by different proposers are \emph{not} payoff equivalent (generically) in the current model.\footnote{It is, of course, also possible to study the class of objectively defined MPEs satisfying the payoff relevance criterion of \cite{MaskinTirole01} within a restricted payoff subspace compared to the current parameter space.  Strategies measurable with respect to the resulting coarser partitions of histories may be inconsistent with existence of equilibrium (for example, see the discussion in \cite{Duggan17}, page 115, last paragraph).}
If agreement payoff parameters are random (state) variables instead of fixed parameters (as in the version of the model I introduce in subsection \ref{sub:R}), then I establish generic determinacy of equilibria in an even coarser payoff parameter space.  I show that the integrals that substitute for proposer mixing probabilities in this variant of the model inherit the pwL continuity property of optimal proposals so that regularity and determinacy of equilibria follow from the same arguments. The additional parsimony in parameterization of this subclass of models is particularly welcome as it is the version most likely to be used by analysts for the purposes of empirical estimation.

To my knowledge, results on equilibrium determinacy in bargaining games except for \cite{Kalandrakis06} pertain to uniqueness of equilibrium.  The stronger result of uniqueness of subgame perfect equilibria is shown in the seminal work of \cite{Rubinstein82} for the discounted version of the model and (generically) for the version with delay costs.  Among subsequent uniqueness results, closest to the arguments in this paper and the uniqueness criterion in Theorem \ref{Th:Exist} is the general approach of \cite{EraslanMcLennan13} and the alternative proof of \citeauthor{Eraslan02}'s (\citeyear{Eraslan02}) result in \cite{Kalandrakis15a}.  These latter results pertain to payoff uniqueness (even if outcome distributions are not determinate) whereas current results pertain to (local/global) uniqueness of outcome distributions. I further discuss the connection between these approaches to uniqueness in section \ref{s:Exist}.  

In contrast to these positive results, determinacy of MPE has come into question in a number of recent studies of bargaining with endogenous status quo.  \cite{AnesiSeidmann15} study a version of the divide-the-dollar model of \cite{Kalandrakis04,Kalandrakis10} and show that, for sufficiently large discount factors, there exists a continuum of MPE.  The equilibrium construction in \cite{AnesiSeidmann15} is generalized to a wider set of models outside the divide-the-dollar setting in \cite{AnesiDuggan18}. \citeauthor{AnesiDuggan18} also establish a sufficient condition for indeterminacy to prevail which holds generically when the dimensionality of the set of agreements/status quo is large enough. Similar equilibria are constructed by \cite{Baron19}. In my view, these indeterminacy findings are best interpreted in light of Caveat~\ref{cav:1}.  The models with a continuum of states in these studies can be approximated arbitrarily closely by the discrete bargaining model with endogenous status quo of subsection \ref{sub:D}. As I already mentioned and further discuss after Proposition~\ref{Pr:D} of subsection \ref{sub:D}, indeterminacy also prevails in these discrete versions if the space of payoffs is restricted to a lower dimensional set compared to the present study but analogous to the one conceived by \cite{AnesiDuggan18}.  Conversely, the equilibria in \cite{AnesiSeidmann15,AnesiDuggan18,Baron19} are not essential (in the sense of \cite{WuJiang62}) as they do not survive small payoff perturbations. For example, these equilibria do not survive in a nearby model in which there always exists a fresh agreement that induces the same state transitions as the status quo but improves over the disagreement stage payoff from the status quo.  This perturbation may reflect the eminently plausible assumption of status quo decay as in  \cite{CallanderMartin17} or the fact that legislators may strictly prefer to `act' even if in substance they re-institute the status quo and breaks a key indifference at the voting stage that prevents replacement of initial equilibrium agreements by other weakly acceptable agreements (those in the set \citeauthor{AnesiDuggan18} call a semi-simple solution).\footnote{This is the content of the sufficient condition for assumption \hyperlink{a:PR}{(PR).(d)} in the penultimate paragraph of section \ref{s:model}.} Similarly, using a different set of model perturbations, these pathological equilibria also do not survive in nearby versions of the model that admit random shocks in preferences and status quo as in \cite{DugganKalandrakis12}. In sum, the question of determinacy of equilibrium in dynamic bargaining models with a continuum of endogenous status quo is open, merits careful elaboration of the appropriate space of models and genericity notion, and is outside the scope of this study.

I conclude this introduction with a discussion of additional literature.  Equilibrium determinacy in games is more recently viewed as a consequence of the semi-algebraic structure of the equilibrium set as in \cite{BlumeZame94} and \cite{GovindanWilson01}.  These powerful approaches require more general arguments (as in  \cite{BlumeZame92}) in order to cover the full spectrum of models analyzed in this study, because the introduction of random agreement parameters in subsection \ref{sub:R} also introduces integral and/or transcendental functions to equilibrium conditions, even in the special case preferences and feasibility constraints are represented by polynomials.  In any case, these alternative approaches are not equivalent, notably nice games in the present analysis come with verifiable derivative information at solutions of the equilibrium mapping. The line of argument in this study leading to Theorem \ref{Th:G} relies on the non-differentiable approach of \cite{Rader73} (see also \cite{Shannon94, Shannon06}) which only yields mere differentiability, instead of continuous differentiability of solutions that obtains in environments where Sard's Theorem \cite{Sard42} can be applied. For extensions of Sard's Theorem when smoothness assumptions are relaxed see \cite{McLennan21}. The gap between Theorems \ref{Th:G} and \ref{Th:CS1} cannot, in general, be bridged without the extra condition \hyperlink{a:CS}{(CS)} of section \ref{s:CS} or, alternatively, by stating a result generic with respect to feasibility (in addition to payoff) parameters as in \cite{Kalandrakis14}. Degree theory features in a multitude of applications in both general equilibrium and game theory and a recent review of the general equilibrium side of this literature appears in \cite{Villanaccietal02}.  The \cite{CellinaLasota69} extension of degree to correspondences first appears in economic theory in \cite{Kamiya88} and \cite{Jouini92}, and the reader is directed to \cite{Mclennan18} for a comprehensive treatment of index theory beyond the convex-valued, upper semicontinuous case.

\section{Baseline Model}\label{s:model}
A set of players bargain over a countable infinity of periods.  Each period starts with a \emph{state} $s$ and a player, $i_s$, who offers a proposal $x\in \mathbb{R}^D,D\geq 1$. I use $j$ to index generic players and reserve $i_s$ to denote the proposer at state $s$, whose identity is fixed across periods with that state.  Having observed the proposal, each $j\ne i_s$ decides whether to approve it or not. Voting can be simultaneous or sequential and if the set of players that approve $x$ is a \emph{decisive coalition for $x$}, then $x$ is implemented and then an \emph{interim state} $r$ is realized with probability $q(r|s,x)$. Otherwise,  a \emph{default} or \emph{status quo} outcome prevails and an \emph{interim state} $r$ is realized with probability $q^{sq}(r|s)$. Players receive within period payoff and the game moves to the next period with a new state $s'$ drawn with probability $q(s'\mid r)$ conditional on the realized interim state $r$.  Denote the set of players by $\mathcal{J}$,  the set of states by $\mathcal{S}$, and the set of interim states by $\mathcal{R}$, all three sets finite and non-empty with $|\mathcal{J}|\geq 2$. Each player $j$ discounts the future by a factor $\delta_{j}\in [0,1)$ and state transitions satisfy $\sum_{s} q(s|r)\leq 1$ for all $r$, and $\sum_{r} q^{sq}(r|s)\leq 1$, $\sum_{r} q(r|s,x)\leq 1$ for all $s,x$.  Overall payoff is given by the discounted sum of within period payoffs. 

Denote the set of coalitions decisive for $x$ at state $s$ by $\mathcal{C}_s(x)$. To model the dependence of that set on the agreement I posit, for each state $s$, a finite number of $K_s$, $K_s\geq 0$, pairs $X_{s,k}, \mathcal{C}_{s,k},$ $k=1,\ldots,K_s$, such that, for each $k$, $X_{s,k}\subset \mathbb{R}^D$ contains feasible agreements and $\mathcal{C}_{s,k}\subseteq 2^{\mathcal{J}\setminus \{i_s\}}$ contains \emph{minimally} decisive coalitions for these agreements.  I assume $X_{s,k}$ is non-empty and compact and $\mathcal{C}_{s,k}$ is non-empty for all $s,k$. A coalition is decisive for $x$ if it is a superset of a coalition minimally decisive for it, that is,
$\mathcal{C}_s(x)=\{C\in 2^{\mathcal{J}\setminus \{i_s\}}\mid \text{There exists $k$ and $\ubar{C}\in \mathcal{C}_{s,k}$ such that $x\in X_{s,k}$, $\ubar{C}\subseteq C$}\}$.\footnote{The exclusion of the proposer from these approving coalitions is for notational convenience and has no substantive consequence as the proposer's approval is implicit whenever a viable proposal is put forth. It is possible that the empty coalition is minimally decisive, $\mathcal{C}_{s,k}=\{\emptyset\}$, and the proposer can dictate an outcome from $X_{s,k}$.  Also, although the interesting case is when $K_s>0$, for full generality  (as in Remark \ref{Rem:stochastic})  I allow $K_s=0$ and inaction states $s$ at which the only possible outcome is the default or status quo.} 
This representation forces a standard monotonicity condition in the voting rule.  Note that $\mathcal{C}_s(x)=\emptyset$ for all $x\notin \cup_{k}X_{s,k}$ and such non-feasible proposals amount to the proposer's outside option to pass on the opportunity to strike an agreement and force a default outcome.

Within period (vNM) payoffs are parameterized by \emph{agreement} parameters $\boldsymbol\theta_s=(\theta_{s,k})_k \in \mathbb{R}^{K_s}$ for all $s$ and \emph{interim} parameters $\boldsymbol\theta_r=(\theta_{r,j})_j \in \mathbb{R}^{|\mathcal{J}|}$ for all $r$ as follows: If at state $s$ the proposal is $x$, the set of players that approve it is $C$, and interim state $r$ is reached at the end of the period then player $j$'s payoff is $u_j(s,\boldsymbol\theta_s,x,C)+\theta_{r,j}$ with
\begin{align}\label{a:Payoff}
u_j(s,\boldsymbol\theta_s,x,C)=\left\{
\begin{aligned}
&u_{s,j}(x,\hat{\theta}(\boldsymbol\theta_s,x,C))&&\text{if }C\in\mathcal{C}_s(x),\\
&u^{sq}_{s,j}&&\text{if }C\notin\mathcal{C}_s(x).
\end{aligned}\right.
\end{align}
Thus, agreement payoffs are evaluated by $u_{s,j}: \mathbb{R}^D\times \mathbb{R}\to \mathbb{R}$ which is assumed weakly increasing in its last argument, $u^{sq}_{s,j}$ is the disagreement or status quo payoff, and
\begin{align}\label{a:PayoffMax}
\hat{\theta}_s(\boldsymbol\theta_s,x,C)=\max_{k}\left\{\theta_{s,k}\mid \text{$x\in X_{s,k}$ and $\ubar{C}\subseteq C$ for some $\ubar{C}\in \mathcal{C}_{s,k}$} \right\}.
\end{align}
\emph{Interim} parameters $\boldsymbol\theta_r$ represent player-specific payoff, while agreement parameters $\boldsymbol\theta_s$ are agreement-set-specific (when feasibility sets $X_{s,k}$ are pairwise disjoint) and/or approving coalition-specific (for agreements $x\in X_{s,k}\cap X_{s,k'}$ and distinct $k,k'$).
In the latter case, only the proposer's payoff varies with these agreement parameters (by upcoming assumption \hyperlink{a:PR}{(PR).(b)} -- also see footnote \ref{f:proposer} in the introduction and Remark \ref{rem:coalition}) and the maximization in Equation \eqref{a:PayoffMax} implies the \emph{proposer}  claims the best payoff from approved $x$ when more than one payoff-relevant minimally decisive coalitions can be credited with passage.\footnote{See also \eqref{eq:MaxN} for an alternative interpretation of these payoff considerations on the part of the proposer.} 

Combine \emph{agreement} parameters $(\boldsymbol{\theta}_s)_s\in  \mathbb{R}^{K}$, where $K=\sum_{s\in \mathcal{S}}K_s$, and \emph{interim} parameters $(\boldsymbol{\theta}_r)_r\in \mathbb{R}^{|\mathcal{R}||\mathcal{J}|}$ into vector $\boldsymbol\theta=((\boldsymbol{\theta}_s)_s,(\boldsymbol{\theta}_r)_r)$. Let the set of admissible model payoff parameters be $\Theta\subseteq  \mathbb{R}^{K+|\mathcal{R}||\mathcal{J}|} $ and assume $\Theta$ is an open set. Games are parameterized by $\boldsymbol\theta\in \Theta$ and denoted by $\Gamma(\boldsymbol\theta)$, while all other objects defining the model are held fixed.  I denote a stationary Markov proposal strategy for $i_s$ at state $s$ by $\pi_s(\boldsymbol\theta_s)$, which is a Borel probability measure on $\mathbb{R}^{D}$. A (stationary Markov) voting strategy for $j\ne i_s$ after proposal $x$ at state $s$, $\alpha_{s,j}(\boldsymbol\theta_s,x)\in [0,1]$, is the probability that $j$ approves $x$ and is Borel measurable in $x$. If voting is sequential, these voting strategies reflect the Markov restriction that $j$ behaves identically after proposal $x$ at state $s$ independent of any preceding (within period) voting history. Denote a profile of strategies by $\sigma$, and let $V^\sigma_{r,j}$ and $\bar{U}^\sigma_{s,j}$ be the value of reaching interim state $r$ and state $s$, respectively, for $j$ under $\sigma$. These values uniquely solve the system of equations:
\begin{subequations}
\begin{align}
V^\sigma_{r,j}&=\theta_{r,j}+\delta_{j}\sum_{s}q(s\mid r) \bar{U}^\sigma_{s,j}, \text{ all }r,j,\label{eq:Vsigma}\\
\bar{U}^\sigma_{s,j}&=\int\int\sum_{C\in 2^{\mathcal{J}\setminus\{i_s\}}} \alpha^\sigma_{s}(\boldsymbol\theta_s,x,C)\left(\begin{aligned}
u_{j}(s,\boldsymbol\theta_s,x,C)&+\\
\sum_{r'}q(r'\mid s,x,C)&V^\sigma_{r',j}\end{aligned}\right)\pi_s(\boldsymbol\theta_s)(dx) F_s(d\boldsymbol\theta_s),\text{ all }s,j,\label{eq:surplus}
\end{align}
\end{subequations}
where $\alpha^\sigma_s(\boldsymbol\theta_s,x,C)=\prod_{j\in C}\alpha_{s,j}(\boldsymbol\theta_s,x)\prod_{j\notin C,j\ne i_s}(1-\alpha_{s,j}(\boldsymbol\theta_s,x))$ is the probability that proposal $x$ is approved by coalition $C\subseteq \mathcal{J}\setminus\{i_s\}$ at state $s$, and
\begin{align}\label{eq:uandq}
q(r\mid s,x,C)=\left\{
\begin{aligned}
&q(r\mid s,x)&&\text{if }C\in\mathcal{C}_s(x),\\
&q^{sq}(r\mid s)&&\text{if }C\notin\mathcal{C}_s(x).
\end{aligned}\right.
\end{align}
Distribution $F_s$ is the Dirac measure at $\boldsymbol\theta_s$ and the outer integral in \eqref{eq:surplus} and agreement parameters $\boldsymbol\theta_s$ (which are fixed at states $s\in \mathcal{S}$) are included as redundant arguments in proposal and voting strategies to unify notation with the model extension of subsection \ref{sub:R}.

Before I complete the model, I introduce some notational conventions and definitions.  For all $s,k$, denote the set of players relevant in approving agreements in $X_{s,k}$ by $C_{s,k}=\bigcup_{C\in \mathcal{C}_{s,k}}C$ and the augmented set that also contains the proposer by $C^\ast_{s,k}=C_{s,k}\cup \{i_s\}$. I use notation $V_j=(V_{r,j})_{r\in \mathcal{R}}$ and $V=(V_{r,j})_{r\in\mathcal{R},j\in\mathcal{J}}$, and let the (open) set of possible interim value vectors be $\mathcal{V}_{\Theta}=\{V\in \mathbb{R}^{|\mathcal{R}||\mathcal{J}|}\mid \text{There exists $\boldsymbol\theta\in \Theta$ and $\sigma$ of $\Gamma(\boldsymbol\theta)$ such that $V=V^\sigma$}\}$. Define $U_{s,j}(x,\theta,V_j)$ to be the (dynamic) surplus payoff for $j$ at state $s$ from agreement $x$ and applicable agreement parameter level $\theta$
\begin{align}\label{eq:uj}
U_{s,j}(x,\theta,V_j)&= u_{s,j}\left(x,\theta\right)-u^{sq}_{s,j}+\sum_{r}\left(q(r\mid s, x)-q^{sq}(r\mid s)\right)V_{r,j}.
\end{align}
I use a vector-valued version of \eqref{eq:uj} for coalition $C$, $U_{s,C}(x,\theta,V)=\left(U_{s,j}(x,\theta,V_j)\right)_{j\in C}$. Function $F$ is \emph{point-wise Lipschitz} (pwL) continuous at $y$ if there exists $M>0$ such that $||F(y')-F(y)||\leq M ||y'-y||$ for all $y'$ in some open ball containing $y$.  It is \emph{locally Lipschitz} continuous at $y$ if there exists $M>0$ such that $||F(y')-F(y'')||\leq M ||y'-y''||$ for all $y',y''$ in some open ball containing $y$. It is $C^n$ at $y$ if partial derivatives of all orders up to $n$ exist and are continuous in an open ball containing $y$. Throughout I omit the range of universal quantifiers, unless a restriction is necessary.\footnote{In particular, anticipating some objects that are defined later, $x$ ranges over $\mathbb{R}^D$, $s$ over $\mathcal{S}\cup\mathcal{S}^R$, $j$ over $\mathcal{J}$, $r$ over $\mathcal{R}$, $k$ over $\{1,\ldots,K_s\}$, $z$ over $\{0,1,\ldots,Z_{r,j}\}$, $V$ over $\mathcal{V}_{\Theta}$, $\boldsymbol\theta$ over $\Theta$, and $\theta$ and $U_s$ over $\mathbb{R}$.}    

I add a number of technical assumptions: I assume each feasibility set $X_{s,k}$ is defined by a finite number of equality and inequality constraints $H_{s,k}(x)$ and $G_{s,k}(x)$,\footnote{The number of constraints varies with $s,k$ and it is possible that there are no equality or inequality constraints for some $s,k$.\label{foot:ConNumber}}
respectively, so that $X_{s,k}=\{x\in \mathbb{R}^D: G_{s,k}( x)\geq 0, H_{s,k}( x)= 0\}$.  
I assume sufficient smoothness: \hypertarget{a:C2}{\textbf{(C2)}} For all $s,k$, and all $x\in X_{s,k}$, $G_{s,k}(x)$, $H_{s.k}(x)$, $q(r\mid s,x)$ for all $r$ are $C^2$ at $x$ and $u_{s,j}(x,\theta)$ is $C^2$ at $(x,\theta)$ for all $\theta$. Using the notation $\bar{G}_{s,k}(x)$ to represent the subset of the inequality constraints binding at $x$ (that is, $\bar{G}_{s,k}(x)=\left(G_{s,k,\ell}(x)\right)_{\ell:G_{s,k,\ell}(x)=0}$),
I require that gradients of exogenous constraints active at $x$ are \emph{linearly independent}: \hypertarget{a:LI}{\textbf{(LI)}} For all $s,k$ and all $x\in X_{s,k}$, $\begin{pmatrix}
D \bar{G}_{s,k}(x)\\DH_{s,k}(x)\end{pmatrix}$ has full (row) rank. Next, I assume agreement parameters enter payoffs according to \emph{parameter richness} assumption: \hypertarget{a:PR}{\textbf{(PR)}} For all $s,k$ (a) For all $x\in X_{s,k}$ there exists $\mathcal{J}_{s,k}(x)\subseteq \mathcal{J}$ and $\epsilon_x>0$ such that $\tfrac{\partial u_{s,j}(x,\theta)}{\partial \theta}>\epsilon_x$ and $\tfrac{\partial u_{s,j'}(x,\theta)}{\partial \theta}=\tfrac{\partial^2 u_{s,j'}(x,\theta)}{\partial x\partial \theta}=0$ for all $\theta\in \mathbb{R}$ and all $j\in \mathcal{J}_{s.k}(x), j'\notin \mathcal{J}_{s.k}(x)$, and $(C\cup\{i_s\})\cap \mathcal{J}_{s,k}(x)\ne \emptyset$ for all $C\in \mathcal{C}_{s,k}$. (b) If $X_{s,k}\cap X_{s,k'}\ne \emptyset$ for some $k'\ne k$ then $\mathcal{J}_{s,k}(x)=\{i_s\}$ for all  $x\in X_{s,k}$. (c) $\sum_r  \left| q(r\mid s,x)-q^{sq}(r\mid s)\right|+\left|u_{s,j}(x,\theta)-u^{sq}_{s,j}\right|\ne 0$ for all $x\in X_{s,k}$, $\theta\in \mathbb{R}$, and $j\in C_{s,k}$. (d) For all $V$, there exist $\bar{x}\in X_{s,k}, \bar{\theta}\in \mathbb{R}$ such that $U_{s,C^\ast_{s,k}}(\bar{x}, \bar{\theta},V)> 0$. (e) $|X_{s,k}|=1$, or $|\mathcal{C}_{s,k}|=1$, or $D=1$ and $\mathcal{J}_{s,k}(x)=\{i_s\}$ for all $x\in X_{s,k}$. Assumption \hyperlink{a:CO}{(CO)} requires that there is a feasible direction of local strict improvement at any agreement that has a weak improvement for some coalition: \hypertarget{a:CO}{\textbf{(CO)}} For all $s$, all $k$, all $x\in X_{s,k}$, all $\theta$, and all $V$, if there exists $C\subseteq C^\ast_{s,k}$ and $x'\in X_{s,k}, x'\ne x,$ such that $U_C(x',\theta,V)\geq U_C(x,\theta,V)$ then there exists $d$ such that $D_{x}U_{s,C}(x,\theta,V) d> 0$, $D_{x} \bar{G}_{s,k}(x) d> 0$, and $D_{x} H_{s,k}(x) d=0$. The final assumption is a \textit{second order condition} on the proposer's optimization over agreements:
\hypertarget{a:SO}{\textbf{(SO)}} For all $s$, all $k$, all $C\subseteq C_{s,k}$, all $x$, all $\theta$, and all $V$, if $x,\lambda$ satisfy \eqref{FJ} then $d^\top D^2_{x,x}L_{s,k,C}(x,\theta,\lambda,V) d<0$ ($L_{s,k,C}$ defined in \eqref{Lagrange})
 for all critical directions $d\in \mathcal{D}_{s,k,C}$ (defined in \eqref{eq:critical}).

With the baseline model now fully specified, I pause to comment on some of the added assumptions. The general setup subsumes models that take three modal forms: First, as in the first possibility in \hyperlink{a:PR}{(PR).(e)}, feasibility sets $X_{s,k}$ are singleton sets and the agreement space is discrete comprising isolated points. Second, classic coalition formation environments where a proposal from a continuous set $X_{s,k}$ is made exclusively to a single coalition whose members' unanimous agreement is necessary and sufficient for approval, that is, $|\mathcal{C}_{s,k}|=1$ and feasibility sets $X_{s,k}$ are pairwise disjoint. In both cases, agreement parameters $\theta_{s,k}$ can shift the payoff of both proposers and voters at agreement $x$, and voting may be in mixed strategies in equilibrium.  The third possibility is that $X_{s,k}$ is continuous and agreement parameter $\theta_{s,k}$ only enters the payoff of the proposer ($\mathcal{J}_{s,k}(x)=\{i_s\}$ for all $x$).   This environment arises whenever $X_{s,k}\cap X_{s,k'}\ne\emptyset$ for some $k'\ne k$ by  \hyperlink{a:PR}{(PR).(b)}. When the space of agreements is one-dimensional, these environments can be modeled with non-singleton sets of minimally decisive coalitions as in the third case of \hyperlink{a:PR}{(PR).(e)} and variant \hyperlink{a:LB}{(LB).(a)} of subsection \ref{sub:L}.  Note that in all cases voter agreement payoff does not vary with the composition of the approving coalition:
\begin{remark}\label{rem:coalition}
For all $s,x$, $V$, and $j\ne i_s$, $U_{s,j}(x,\hat{\theta}_s(\boldsymbol\theta_s,x,C),V_j)$ is constant in $C\in \mathcal{C}_s(x)$.
\end{remark}

Assumptions \hyperlink{a:PR}{(PR).(d)}, \hyperlink{a:CO}{(CO)}, and \hyperlink{a:SO}{(SO)} involve high-level restrictions on dynamic payoffs.  
\hyperlink{a:PR}{(PR).(d)} is automatically met when $C^\ast_{s,k}\subseteq \mathcal{J}_{s,k}(x)$ for some $x\in X_{s,k}$, as in variants \hyperlink{a:CF}{(CF).(a)} and \hyperlink{a:CF}{(CF).(c)} of the coalition formation models of subsection \ref{sub:CF}, but then $\mathcal{J}_{s,k}(x)\cap C_{s,k}\ne\emptyset$ and \hyperlink{a:PR}{(PR).(c)} jointly imply that interim transition distribution induced by agreement differs from disagreement interim transition ($\sum_r \left| q(r\mid s,x)-q^{sq}(r\mid s)\right|\ne 0$). On the other hand, \hyperlink{a:PR}{(PR).(d)} is restrictive when $\mathcal{J}_{s,k}(x)=\{i_s\}$ for all $x\in X_{s,k}$. A sufficient condition to meet \hyperlink{a:PR}{(PR).(d)} (and \hyperlink{a:PR}{(PR).(c)}) in such cases is: There exists $\bar{x}\in X_{s,k}$ such that $\sum_r \left| q(r\mid s,\bar{x})-q^{sq}(r\mid s)\right|= 0$ and $u_{s,j}(\bar{x},\theta)>u^{sq}_{s,j}$ for all $j\ne i_s$ (and all $\theta$ as $\tfrac{u_{s,j}(\bar{x},\theta)}{\partial \theta}=0$).  When $\mathcal{J}_{s,k}(x)=\{i_s\}$ for all $x\in X_{s,k}$ and the game terminates upon agreement, as in the legislative bargaining model of subsection \ref{sub:L}, interim transitions satisfy $\sum_r \left| q(r\mid s,x)-q^{sq}(r\mid s)\right|\ne 0$ for all $x$ and I provide details on alternative sufficient conditions for \hyperlink{a:PR}{(PR).(d)} in that subsection.  Assumption \hyperlink{a:CO}{(CO)} requires a generalized form of strict convexity that renders first order necessary conditions for an optimum proposal within each feasibility set $X_{s,k}$ sufficient for a unique solution. Assumption \hyperlink{a:CO}{(CO)} (and \hyperlink{a:SO}{(SO)}) holds vacuously if $X_{s,k}$ is singleton, and can be inherited by properties of stage payoffs when interim state transitions are constant in $x\in X_{s,k}$. It is most restrictive in dynamic settings in which interim state transitions vary non-trivially with agreements.\footnote{I view these restrictions as a pragmatic compromise which analysts are likely willing to endorse in applications.  That said, one of the main findings in \cite{Kalandrakis04} besides existence of a continuous equilibrium is that  \hyperlink{a:CO}{(CO)} can fail (Proposition 3 in \cite{Kalandrakis04}, page 314).} 
A sufficient condition for \hyperlink{a:CO}{(CO)} and \hyperlink{a:SO}{(SO)} to hold is:  For all $s,k,$ $H_{s,k}$ is linear, $G_{s,k}$ is concave, $u_{s,j}(x,\theta)$ is strictly concave on $X_{s,k}$ for all $\theta, j$, and $q(r\mid s,x)$ is constant or linear in $x\in X_{s,k}$ for all $s,r$.

A stationary Markov Perfect equilibrium\footnote{A number of authors (e.g., \cite{BaronKalai93}, \cite{Bhaskaretal13}) offer justifications for the restriction to MPE.  An additional perspective defending the empirical relevance of MPE (or rather their consistency with certain patterns of dynamic play), is that the assignment of payoff relevant states in these models is at the analyst's discretion.}  with undominated voting (from here on an equilibrium) is a profile $\sigma$ such that proposers optimize, that is:
\begin{align}\label{eq:PEq}
\int\sum_{C\in 2^{\mathcal{J}\setminus\{i_s\}}} \alpha^\sigma_{s}(\boldsymbol\theta_s,x,C)\left(
u_{j}(s,\boldsymbol\theta_s,x,C)+\sum_{r}q(r\mid s,x,C)V^\sigma_{r',j}\right)\pi_s(\boldsymbol\theta_s)(dx)\geq \tag*{($P$)}\\
 \sum_{C\in 2^{\mathcal{J}\setminus\{i_s\}}} \alpha^\sigma_{s}(\boldsymbol\theta_s,x,C)\left(
u_{i_s}(s,\boldsymbol\theta_s,x,C)+\sum_{r}q(r\mid s,x,C)V^\sigma_{r,i_s}\right)\text{ for all }s, x,\nonumber
\end{align}
\noindent and voters best-respond so that
\begin{align}\label{eq:VEq}
\alpha_{s,j}(\boldsymbol\theta_s,x)=\left\{\begin{aligned}
1& \text{ if $U_{s,j}(x,\hat{\theta}_s(\boldsymbol\theta_s,x,C),V^{\sigma}_{j}) > 0$ for all }C\in \mathcal{C}_s(x)\\
0& \text{ if $U_{s,j}(x,\hat{\theta}_s(\boldsymbol\theta_s,x,C),V^{\sigma}_{j}) < 0$ for all }C\in \mathcal{C}_s(x),
\end{aligned}\right.&\text{ for all $s$, $x$, $j\ne i_s$.}\tag*{($A$)}
\end{align} 

\noindent Recalling Remark \ref{rem:coalition}, \ref{eq:VEq} does not restrict the behavior of indifferent voters, is consistent with subgame perfect equilibrium play if voting is sequential, and amounts to elimination of within period weakly dominated (stage-undominated as in \cite{BaronKalai93}) voting strategies when voting is simultaneous. Though standard in the literature, we can substitute \ref{eq:VEq} with mere subgame perfect play if, among other possibilities, voting is sequential and either feasibility sets $X_{s,k}$ are pair-wise disjoint or 
 \eqref{a:PayoffMax} is replaced by 
\begin{align}\label{eq:MaxN}
\hat{\theta}_s(\boldsymbol\theta_s,x,C)=\max_{k}\left\{\theta_{s,k}\mid \text{$x\in X_{s,k}$ and $U_{s,\ubar{C}}(x,\theta_{s,k},V^\sigma)\geq 0$ for some $\ubar{C}\in \mathcal{C}_{s,k}$} \right\}.\tag{$2'$}
\end{align}

\section{Nice Games}\label{s:nice}

I establish that these bargaining games are generically nice in this section.  To clarify the meaning of ``nice,'' I formulate an equilibrium correspondence $\Phi:E\rightrightarrows\mathbb{R}^{\dim \Theta}$, so that every equilibrium of $\Gamma(\boldsymbol\theta)$ corresponds to a solution $e$ of the inclusion condition $\boldsymbol\theta\in \Phi(e)$. I will refer to such $e$ as an equilibrium, though more precisely it corresponds to a class of \emph{outcome equivalent} equilibria.\footnote{Within each such class: The agreements, intended coalitions, and probabilities with which each prevails are identical. Along the path of play, multiplicity amounts to multiple voter mixed strategies that produce the same overall voter acceptance probability for agreements and (in the special case proposer surplus is zero) multiplicity of both proposal and voter mixed strategies that produce the same outcome distribution. See the exhaustive discussion after Definition \ref{Def:OutEq} of Appendix \ref{App:exist}.\label{foot:benign}} Let $\Phi^{-1}(\boldsymbol\theta)=\{e\in E\mid \boldsymbol\theta\in \Phi(e)\}$ denote the equilibrium set of $\Gamma(\boldsymbol\theta)$. Say that:
\begin{definition}\label{D:nice}
Game $\Gamma(\boldsymbol\theta)$ is \emph{nice} if $\Phi^{-1}(\boldsymbol\theta)$ is a finite set and for every equilibrium $e\in \Phi^{-1}(\boldsymbol\theta)$ $\Phi(e)$ is differentiable as a single-valued function at $e$ with non-singular derivative $D\Phi(e)$.
\end{definition}
\noindent Thus a game is nice if it has a finite number of equilibria and they all satisfy a regularity condition weaker than the classic regularity condition (mere differentiability instead of continuous differentiability).  

\subsection{Baseline Model: Fixed agreement payoffs}\label{sub:B}

The first task is to build the equilibrium mapping $\Phi$. To isolate possible equilibrium proposals it is natural to focus on solutions of the following program (for each $s,k$ and candidate interim continuation values $V$): 
\begin{align*}
\max_{x\in X_{s,k}}\{U_{s,i_s}(x,\theta_{s,k},V_{i_s})\mid U_{s,C}(x,\theta_{s,k},V)\geq 0\text{ for some }C\in \mathcal{C}_{s,k}\}.\label{D:PthetaV}\tag*{$P_{s,k}(V)$}
\end{align*}
I will establish that only solutions of that program can be equilibrium agreements and Lemma~\ref{Lem:Unique} ensures that there exists at most one such candidate proposal for each $s,k$.  
\begin{lemma}\label{Lem:Unique}
For all $s, k$, and $V$, if \ref{D:PthetaV} is feasible then it has a unique solution.
\end{lemma}

It follows that there are at most $K_s+1$ possible equilibrium proposals at state $s$, including the proposer's outside option. But the conditional statement of Lemma \ref{Lem:Unique} also points to a possible problem: A solution may not exist or persist as interim continuation values, $V$, vary. A second difficulty is that a solution of \ref{D:PthetaV} does not readily isolate model parameters on one side of the equilibrium conditions as it is (generally) a non-separable function of both the values $V$ and agreement parameter $\theta_{s,k}$. Consider the following reformulation that adds the proposer's surplus level over the disagreement payoff, $U_s$, as an input:
\begin{align*}
\max_{(x,\theta)\in X_{s,k}\times \mathbb{R}}\{-\theta\mid U_{s,i_s}(x,\theta,V_{i_s})\geq U_s\text{ and }U_{s,C}(x,\theta,V)\geq 0\text{ for some $C\in \mathcal{C}_{s,k}$}\}.\label{D:PbaruV}\tag*{$P^\ast_{s,k}(U_s,V)$}
\end{align*}
Program \ref{D:PbaruV} has a different objective, an additional constraint requiring that proposer $i_s$ receives level of surplus at least $U_s$, and makes parameter $\theta$ (for $\theta_{s,k}$) a solution variable. I establish that it is just the right improvement over \ref{D:PthetaV} in a series of Lemmas.  
\begin{lemma}\label{Lem:StarUnique}
For all $s,k,U_s$, and $V$, a solution,  $(x^\ast_{s,k},\theta^\ast_{s,k})$, to \ref{D:PbaruV} exists and it is unique. If $\theta^\ast_{s,k}=\theta_{s,k}$ then $x^\ast_{s,k}$ solves \ref{D:PthetaV} and if, in addition, $U_{s,i_s}(x^\ast_{s,k},\theta^\ast_{s,k}, V_{i_s})>U_s$ then $x^\ast_{s,k}$ is the only feasible point of \ref{D:PthetaV}.
\end{lemma}
If the payoff parameter part of the solution of \ref{D:PbaruV} matches the actual agreement payoff parameter level, then the agreement part of the solution is the optimal candidate proposal. In addition, the slackness of the proposer constraint at the solution provides a condition for non-trivial mixed strategy voting.  This is fleshed out in equation \eqref{eq:PropIndiff} of Lemma~\ref{Lem:Connection}, which provides a more complete picture of the connection between the solution of these programs and equilibria.  To state that Lemma define, for every strategy profile $\sigma$ and state $s$ the proposer's surplus, $U^\sigma_s=\bar{U}^\sigma_{s,i_s}-u^{sq}_{s,i_s}-\sum_{r}q^{sq}(r\mid s)V^\sigma_{r,i_s}$; the probability proposal $x$ is accepted with applicable payoff parameter $\theta_{s,k}$ at state $s$, $\alpha^\sigma_{s,k}(\boldsymbol\theta_s,x)=\underset{C\in \mathcal{C}_s(x):\theta_{s,k}=\hat{\theta}_s(\boldsymbol\theta_s,x,C)}\sum \alpha^\sigma_s(\boldsymbol\theta_s,x,C)$; as well as the overall probability that it is accepted (with any applicable payoff parameter) $\alpha^\sigma_{s}(\boldsymbol\theta_s,x)=\underset{C\in \mathcal{C}_s(x)}\sum \alpha^\sigma_s(\boldsymbol\theta_s,x,C)$:
\begin{lemma}\label{Lem:Connection}
For all $\boldsymbol\theta$, suppose $\sigma$ is an equilibrium of $\Gamma(\boldsymbol\theta)$ and, for all $s\in \mathcal{S}, k$, let $(x^\ast_{s,k},\theta^\ast_{s,k})$ be the solution of $P^\ast_{s,k}(U_s^{\sigma},V^{\sigma})$.  Then $\theta_{s,k}\leq \theta^\ast_{s,k}$ and if there exists $x\in Support(\pi_s(\boldsymbol\theta_s))\cap X_{s,k}$ with $\alpha^\sigma_{s,k}(\boldsymbol\theta_s,x)>0$ then $x=x^\ast_{s,k}$, $\theta_{s,k}=\theta^\ast_{s,k}$, $\alpha^\sigma_{s,k}(\boldsymbol\theta_s,x)=\alpha^\sigma_{s}(\boldsymbol\theta_s,x)$, and
\begin{align}\label{eq:PropIndiff}
U_{s,i_s}(x,\theta_{s,k},V^\sigma_{i_s})\alpha^\sigma_{s}(\boldsymbol\theta_s,x)=U_s^{\sigma}.
\end{align}
\end{lemma}
\noindent The solution of $P^\ast_{s,k}(U_s^{\sigma},V^{\sigma})$ for $\theta$, $\theta^\ast_{s,k}$, can be strictly larger than the actual parameter $\theta_{s,k}$ because at that parameter level no alternative in $X_{s,k}$ is acceptable by a decisive coalition or because acceptable agreements fall short of proposer surplus level $U_s^{\sigma}$. The fact that the probability a proposal is approved with applicable agreement parameter level $\theta_{s,k}$ equals the total probability it is approved ($\alpha^\sigma_{s,k}(\boldsymbol\theta_s,x)=\alpha^\sigma_{s}(\boldsymbol\theta_s,x)$) is trivial if $X_{s,k}\cap X_{s,k'}=\emptyset$ for all $k'\ne k$. On the other hand, if $x\in X_{s,k}\cap X_{s,k'}$ for distinct $k,k'$, then $\mathcal{J}_{s,k}(x)=\{i_s\}$ by \hyperlink{a:PR}{(PR).(b)}, and either $x$ is strictly acceptable or it can be approached by strictly acceptable proposals (by \hyperlink{a:PR}{(PR).(d)} and \hyperlink{a:CO}{(CO)}) so that coalitions that induce the optimal payoff for the proposer must be included in the approving coalition with probability one in any equilibrium.  

Combining Lemmas \ref{Lem:Unique}, \ref{Lem:StarUnique}, and \ref{Lem:Connection}, I specify a finite dimensional set of endogenous variables for the equilibrium mapping.  In addition to the interim continuation values $V$, these include $(K_s+1)$ variables $p_s=(p_{s,0},p_{s,1},\ldots,p_{s,K_s}),$ for each state $s$, drawn from a set $\mathcal{P}_s$ defined as $\mathcal{P}_s=\{p_s\in \mathbb{R}^{K_s+1}\mid [p_{s,0}]_++\sum_{k}[p_{s,k}]_+=1\}$. The complementarity function $y\mapsto [y]_+$ is $C^{\infty}$, identically zero on $\mathbb{R}_{-}$, and strictly increasing on $\mathbb{R}_{+}$ with $[\mathbb{R}_+]_+=\mathbb{R}_+$.\footnote{
For example, $[y]_+=\begin{cases}
y exp\left(\frac{y-1}{y}\right)&y> 0,\\
0&y\leq 0.
\end{cases}$  
As shown in Appendix \ref{App:Lipschitz}, all arguments go through if $y\mapsto [y]_+$ is replaced by the non-smooth but Lipschitz function $y\mapsto \max\{0,y\}$.}
The positive part of $p_{s,k}$ determines the probability ($[p_{s,k}]_+$) with which a solution to \ref{D:PthetaV} (if it exists) is proposed, while probability $[p_{s,0}]_+$ is the corresponding probability the proposer passes on the opportunity to propose.  The negative part of these variables represents the infeasibility or sub-optimality of the respective options.  In an equilibrium $\sigma$ the sub-optimality of the proposer's outside option is equal to the proposer's surplus, that is, $[-p_{s,0}]_+=U_s^{\sigma} \text{ for all }s\in \mathcal{S}$, ensuring the proposer passes on the opportunity to strike an agreement ($[p_{s,0}]_+>0$) only if her surplus is zero. 
Let $\mathcal{P}=\bigtimes_{s\in \mathcal{S}}\mathcal{P}_s$ and define the set of all endogenous variables as $E= \mathcal{P}\times\mathcal{V}_{\Theta}$ which is itself a smooth manifold (recall $[\cdot]_+$ is smooth) with dimension equal to that of payoff parameters $\dim E=\dim \Theta=K+|\mathcal{R}||\mathcal{J}|$. Define functions $x^\ast_{s,k}:E\to \mathbb{R}^D$ and $\theta^\ast_{s,k}:E\to \mathbb{R}$ as
$(x^\ast_{s,k}(e),\theta^\ast_{s,k}(e))=\{(x,\theta)\in \mathbb{R}^{D+1}\mid (x,\theta) \text{ solves }P^\ast_{s,k}([-p_{s,0}]_+,V)\}$, for all $s\in \mathcal{S}$, and all $k$.

These definitions fully specify proposal strategies at $e$ and I now turn to voter acceptance probabilities. Define an equilibrating approval probability correspondence $A^\ast_{s,k}:E\rightrightarrows \mathbb{R}$ as:
\begin{align}
\label{eq:VotMix}
A^\ast_{s,k}(e)&=
\begin{cases}
\left\{\cfrac{[-p_{s,0}]_+}{U_{s,i_s}(x^\ast_{s,k}(e),\theta^\ast_{s,k}(e),V_{i_s})}\right\}&\text{if }U_{s,i_s}(x^\ast_{s,k}(e),\theta^\ast_{s,k}(e),V_{i_s})> 0,\\
[0,1]&\text{if }U_{s,i_s}(x^\ast_{s,k}(e),\theta^\ast_{s,k}(e),V_{i_s})=0, e\in \tilde{E}^0_{s,k},\\
\{1\}&\text{if }U_{s,i_s}(x^\ast_{s,k}(e),\theta^\ast_{s,k}(e),V_{i_s})=0, e\notin \tilde{E}^0_{s,k}.
\end{cases}
\end{align}
Correspondence $A^\ast_{s,k}(e)$ strikes a compromise between eliminating inessential multiplicities of solutions and maintaining a form of (upper semi-)continuity of the resulting equilibrium correspondence.  Recalling that equilibrium proposer surplus is $[-p_{s,0}]_+$, the first line of \eqref{eq:VotMix} sets the equilibrium approval probability to the unique solution of equation \eqref{eq:PropIndiff}.  When that fraction is less than one, the proposer constraint in $P^\ast_{s,k}([-p_{s,0}]_+,V)$ is not binding, $x^\ast_{s,k}(e)$ is the only weakly acceptable agreement in $X_{s,k}$, and there must exist pivotal indifferent voters to effect approval with that probability.  The denominator of that fraction can be equal to zero only if proposer surplus (hence $[-p_{s,0}]_+$) is zero and the proposer's constraint in $P^\ast_{s,k}(0,V)$ is binding.  In such cases, the proposer is indifferent between agreement $x^\ast_{s,k}(e)$ and the status quo and the third line of \eqref{eq:VotMix} capitalizes on the fact that any equilibrium in which $x^\ast_{s,k}(e)$ is proposed and approved with probability less than one is outcome equivalent to an equilibrium in which $x^\ast_{s,k}(e)$ is approved with probability one (after adjusting the probability with which $x^\ast_{s,k}(e)$ and the status quo are proposed). This selection applies for all points with zero proposer surplus at the proposal except at points in the discontinuity\footnote{Such a discontinuity cannot (in general) be avoided, that is, there does not exist another selection from the solutions of equation \eqref{eq:PropIndiff} that would render $A^\ast_{s,k}$ or the equilibrium mapping $\Phi$ a continuous \emph{function}. There are a number of alternatives to this formulation and it is perhaps worth justifying the approach taken.  One alternative is to make the equilibrating approval probabilities $a_{s,k}$ additional endogenous variables, adding an equal number of equations to the equilibrium mapping.  Suitably formulated, this alternative approach yields a single-valued equilibrium mapping (instead of a correspondence) but this mapping no longer maps to the space of payoff parameters: Images of that map are null in the co-domain but need not be null in the space of payoff parameters. Yet another alternative would be to make $A^\ast_{s,k}$ (and $\Phi$) a function with $A^\ast_{s,k}(e)=1$ at points $e\in \tilde{E}^0_{s,k}$. Practically equivalent arguments as those used in step 1 of Lemma \ref{Lem:AE0} yield the same result as in this formulation, including determinacy of equilibrium outcome distributions (by showing that sequences of $e\in \Phi^{-1}(\boldsymbol\theta)$ of nice games do not accumulate at discontinuity points in $\tilde{E}^0$), despite the fact that $\Phi$ in this case is a discontinuous function (instead of an upper semi-continuous correspondence).  A third approach (a variant of the first) would be to formulate an `extended' system of equilibrium equations that adds the proposer optimization conditions (along with equations \eqref{eq:PropIndiff}) to the system of equations.  This extended system is $C^1$ (not just continuous) and allows application of the Transversality Theorem (or Sard's Theorem).  This is the approach pursued in the earlier unpublished working paper version of this work (\cite{Kalandrakis14}).  Because the set of model parameters is small relative to the number of equations, that approach requires an unwieldy sequence of arguments with the same parameters used repeatedly to remove singularities in proposer optimality conditions. It also relies on additional feasibility parameters or condition \hyperlink{a:CS}{(CS)} (see section \ref{s:CS}).  In the current approach, all these singularities are identified at their source (players' continuation payoffs $V$) and mapped to null sets in the space of payoff parameters through the `reduced' multi-valued mapping $\Phi$.\label{foot:alternative}} set $\tilde{E}^0_{s,k}$ where all solutions (a continuum) of \eqref{eq:PropIndiff} are admitted. The discontinuity set $\tilde{E}^0_{s,k}\subset E$ in \eqref{eq:VotMix} is defined in \eqref{eq:Vminusi0} of Appendix~\ref{App:Main} and isolates continuation payoffs at which the solution of the relevant version of $P^\ast_{s,k}(0,V)$ fails SCS for the proposer's inequality constraint.  

In Lemma \ref{Lem:pwL} I show that the set of ill-behaved points $\tilde{E}^0_{s,k}$ is a closed set of measure zero and all equilibrium quantities satisfy a form of regularity outside that set. 

\begin{lemma}\label{Lem:pwL}
For all $s\in \mathcal{S}$ and all $k$, functions $x^\ast_{s,k}(e), \theta^\ast_{s,k}(e)$, are pwL continuous at all $e$, set $\tilde{E}^0_{s,k}$ is closed and null, 
and voter mixing correspondence $A^{\ast}_{s,k}(e)$ is pwL continuous as a single-valued function at all $e\notin \tilde{E}^0_{s,k}$.
\end{lemma}

In view of the above the set of possible players' expected payoffs at state $s$, $\bar{U}_{s}(e)=\left(\bar{U}_{s,j}(e)\right)_{j}$, (quantities corresponding to $\bar{U}^\sigma_{s,j}$ in \eqref{eq:surplus}) satisfy
\begin{align}\label{eq:US}
\bar{U}_{s}(e)&\in\left\{
\left(\sum_{k} [p_{s,k}]_+a_{s,k} U_{s,j}(x^\ast_{s,k}(e),\theta^\ast_{s,k}(e),V_j)+U^{sq}_{s,j}(e)\right)_j \Biggm| \begin{aligned}&a_{s,k}\in A^\ast_{s,k}(e)\\&\text{for all }k\end{aligned}\right\},s\in \mathcal{S}.
\end{align}
where $U^{sq}_{s,j}(e)$ is the status quo or disagreement payoff
\begin{align}\label{eq:Usq}
U^{sq}_{s,j}(e)=u^{sq}_{s,j}+\sum_r q^{sq}(r\mid s)V_{r,j}.
\end{align}
Equilibrium conditions amount to equations \eqref{eq:EqMap} for some selection from \eqref{eq:US}:
\begin{subequations}\label{eq:EqMap}
\begin{align}
\theta^\ast_{s,k}(e)-[-p_{s,k}]_{+}&=\theta_{s,k}, \text{ all }s\in \mathcal{S},k, \label{eq:EqMapa}\\
V_{r,j}-\delta_{j}\sum_{s}q(s\mid r)\bar{U}_{s,j}(e)&=\theta_{r,j},\text{ all }r,j.\label{eq:EqMapb}
\end{align}
\end{subequations}
\noindent Equilibrium equations \eqref{eq:EqMapa} ensure optimal proposals and equations \eqref{eq:EqMapb} yield interim continuation values $V$ (analogously to \eqref{eq:Vsigma}). Optimal voting is folded into these equations (by the definition of $A^\ast_{s,k}$) along with the property that any proposal $x^\ast_{s,k}(e)$ proposed with positive probability yields expected proposer surplus exactly equal to $[-p_{s,0}]_+$. Define the equilibrium correspondence $\Phi:E\rightrightarrows \mathbb{R}^{\dim\Theta}$ as the left-hand-side of equations \eqref{eq:EqMap} which is multivalued only if $\bar{U}_{s}(e)$ of \eqref{eq:US} is. It is straightforward based on Lemma \ref{Lem:Connection} that $e$ corresponds to an equilibrium if and only if $\boldsymbol\theta\in \Phi(e)$ (see Theorem \ref{Th:Econnection} of Appendix \ref{App:exist}).

Games that are not nice are image points of $\Phi$ that correspond to three types of irregular points in its domain. First, points where $\Phi$ is multi-valued.  I refer to these points as points of discontinuity and they are contained in the closed and null set
\begin{equation}\label{eq:E0}
\tilde{E}^0=\bigcup_{s\in \mathcal{S}} \bigcup_{k} \tilde{E}^0_{s,k}.
\end{equation}
By Lemma \ref{Lem:AE0} in the Appendix the image of the discontinuity set $\tilde{E}^0$ under $\Phi$, $\Phi(\tilde{E}^0)$, is also a null set. By Lemma \ref{Lem:pwL} the restriction of $\Phi$ on the open set $E\setminus \tilde{E}^0$ is pwL continuous as a function $\Phi\mid_{E\setminus \tilde{E}^0}:E\setminus \tilde{E}^0\to \mathbb{R}^{\dim\Theta}$ and the rest of the argument is as in \cite{Rader73}.  The second kind of irregular points are those in $E\setminus \tilde{E}^0$ where $\Phi\mid_{E\setminus \tilde{E}^0}$ is not differentiable: $\tilde{E}^{D}= \{e\in E\setminus \tilde{E}^0\mid \Phi\mid_{E\setminus \tilde{E}^0}\text{ is not differentiable at }e\}$. Both $\tilde{E}^{D}$ and and its image under $\Phi$, $\Phi(\tilde{E}^{D})$, are null sets by Stepanoff's Theorem and $\Phi\mid_{E\setminus \tilde{E}^0}$ satisfying Lusin's condition (N).\footnote{In this and other cases results for Euclidean domains transfer to manifold domains in the standard way using local representations.} Finally, we have singular points where $\Phi\mid_{E\setminus \tilde{E}^0}$ is differentiable but its Jacobian derivative is rank deficient, that is, $\tilde{E}^{S}=\{e\in E\setminus \tilde{E}^0 \mid \Phi\mid_{E\setminus \tilde{E}^0}\text{ is differentiable at $e$ and }detD\Phi(e)=0\}$. By Theorem 1 in \cite{Sard58}, page 253, and because $\dim E=\dim\Theta$, the set of parameters that correspond to such points of singularity, $\Phi(\tilde{E}^{S})$, is a null set in $\Theta$.  Note that $\tilde{E}^{S}$ need not be null, and that (unlike Sard's Theorem in \cite{Sard42}) Sard's Theorem 1 in \cite{Sard58} does not rely on smoothness properties of $\Phi$. Thus, games that are not nice are confined in the null set
\begin{align}\label{eq:tTheta0}
\tilde{\Theta}=\Phi(\tilde{E}^0)\cup\Phi(\tilde{E}^D)\cup  \Phi(\tilde{E}^S).
\end{align}
\noindent For $\boldsymbol\theta$ outside $\tilde{\Theta}$ and for every $e\in \Phi^{-1}(\boldsymbol\theta)$, $\Phi$ is differentiable at $e$ with $detD\Phi(e)\ne 0$.  Though $\Phi$ need not be \emph{continuously} differentiable at $e$, $e$ is a locally unique solution (Theorem 1 (\cite{Shannon94}, page 150), and we can then show that $\Phi^{-1}(\boldsymbol\theta)$ is a finite set.  In combination, these arguments establish:
\begin{Theorem}\label{Th:D}
Baseline game $\Gamma(\boldsymbol\theta)$ is nice for all $\boldsymbol\theta$ outside the null set $\tilde{\Theta}$.
\end{Theorem}
\noindent To avoid duplication, I prove Theorem \ref{Th:D} by proving the more general Theorem \ref{Th:G}.

\subsection{Random agreement payoffs}\label{sub:R}

In this subsection, I extend the model by allowing a finite set of states at which the corresponding agreement parameters, $\boldsymbol\theta_s$, are randomly drawn at the beginning of each period (instead of being fixed parameters). Let such states belong in set $\mathcal{S}^R$, which is disjoint from $\mathcal{S}$ ($\mathcal{S}^R\cap \mathcal{S}=\emptyset$), with elements of $\mathcal{S}^R$ still denoted by $s$. In this more general model, the set of all states is $\mathcal{S}\cup\mathcal{S}^R$,\footnote{The terminology is mildly incongruous. Effectively, this section adds the possibility of an infinity of states $\cup_{s\in \mathcal{S}^R}\left(\{s\}\times Support(F_s)\right)$ along with the finite set of states $\mathcal{S}$ (or rather $\{(s,\boldsymbol\theta_s)\}_{s\in \mathcal{S}}$) of the baseline model, and player strategies are stationary Markov and measurable with respect to that product set.\label{foot:state}} the setup of section \ref{sub:B} is a special case when $\mathcal{S}^R=\emptyset$, and it is now possible that $\mathcal{S}=\emptyset$. I use the notation $\boldsymbol\theta_{s,-k}$ to denote the vector of all coordinates of $\boldsymbol\theta_s$ except $\theta_{s,k}$. All assumptions of section \ref{s:model} extend to states $s\in \mathcal{S}\cup\mathcal{S}^R$ with the addition of \emph{random agreement} parameters assumption: \hypertarget{a:RA}{\textbf{(RA)}} For all $s\in\mathcal{S}^R$ (a) Agreement parameters $\boldsymbol\theta_s$ are drawn i.i.d. at the beginning of every period with state $s$ from a distribution $F_s$ that has density $f_s$ with respect to Lebesgue measure on $\mathbb{R}^{K_s}$ and are publicly observed before the proposal. (b) For all $k$, all $x\in X_{s,k}$, and all $j\in \mathcal{J}_{s,k}(x)$, $u_{s,j}(x,\theta_{s,k})=u_{s,j}(x)+\theta_{s,k}$ and if $|X_{s,k}|>1$ then $\mathcal{J}_{s,k}(x)=\{i_s\}$ for all $x\in X_{s,k}$. (c) There exists $B_{s}\in \mathbb{R}_{++}$ such that for all $k,k'$, $k\ne k'$, $\int \max\{1,|\theta_{s,k}|\} \sup_{\theta_{s,k'}}f_{s}(\boldsymbol\theta_{s})d\boldsymbol\theta_{s,-k'}\leq B_{s}$.

Strategies at states $s\in\mathcal{S}^R$ (still denoted $\pi_s$, $\alpha_{s,j}$) are now non-trivial functions of the realized agreement parameters $\boldsymbol\theta_s$ and both $\alpha_{s,j}(\boldsymbol \theta_s,x)$ and $\pi_s(\boldsymbol \theta_s)$ are (jointly) measurable in all arguments.  Interim continuation values $V^\sigma$ are obtained as solutions to the same equations \eqref{eq:Vsigma} (with $\bar{U}^\sigma_{s,j}$ as defined in  \eqref{eq:surplus} but distribution $F_s$ as assumed in \hyperlink{a:RA}{(RA)} for states $s\in \mathcal{S}^R$). Profile $\sigma$ is an equilibrium if \ref{eq:PEq}  and \ref{eq:VEq} hold for all states $s$ and for all $\boldsymbol\theta_s\in Support(F_s)$. In order to characterize optimal proposals at states $s\in\mathcal{S}^R$, we start with the observation that for all $k$ and for all $V$, \hyperlink{a:RA}{(RA)}.(b) implies that any solution of \ref{D:PthetaV} is independent of  $\theta_{s,k}$,\footnote{\emph{Existence} of such a solution does depend on $\theta_{s,k}$ if $|X_{s,k}|=1$ and $C_{s,k}\cap \mathcal{J}_{s,k}(x)\ne \emptyset$.}
obviously so when $X_{s,k}$ is singleton and because neither the feasible set of \ref{D:PthetaV} nor the proposer's gradient with respect to agreements vary with $\theta_{s,k}$ when $|X_{s,k}|>1$.   Using Lemma \ref{Lem:StarUnique}, whenever a solution to \ref{D:PthetaV} exists, it is equal to the solution of \ref{D:PbaruV} with $U_s=0$.  Define functions $x^{0\ast}_{s,k}:\mathcal{V}_{\Theta}\to \mathbb{R}^D$ and $\theta^{0\ast}_{s,k}:\mathcal{V}_{\Theta}\to \mathbb{R}$ as
$$
(x^{0\ast}_{s,k}(V),\theta^{0\ast}_{s,k}(V))=\{(x,\theta)\in \mathbb{R}^{D+1}\mid (x,\theta) \text{ solves }P^\ast_{s,k}(0,V)\},\text{ for all }s\in\mathcal{S}^R\text{ and all $k$.} 
$$
Now, $\theta^{0\ast}_{s,k}(V)$ is the minimum realization of $\theta_{s,k}$ above which $x^{0\ast}_{s,k}(V)$ is both feasible in \ref{D:PthetaV} and the proposer prefers it over the status quo (that is, when the now variable proposer payoff from optimal proposal in $X_{s,k}$ satisfies $U_{s,i_s}(x^{0\ast}_{s,k}(V), \theta_{s,k},V)\geq 0$).  Of course, in order for proposal $x^{0\ast}_{s,k}(V)$ to be offered when feasible it must be preferred over other feasible proposals $x^{0\ast}_{s,k'}(V), k'\ne k$, or, such alternative proposals must not be feasible. Specifically, conditional on realizations of $\theta_{s,k}\geq \theta^{0\ast}_{s,k}(V)$, proposal $x^{0\ast}_{s,k}(V)$ is preferred over other agreements if $\theta_{s,k'}< \theta^{k'}_{s,k}(V,\theta_{s,k})$ for all $k'\ne k$, where
\begin{align}\label{eq:Max2}
\theta^{k'}_{s,k}(V,\theta_{s,k})=\max\{\theta^{0\ast}_{s,k'}(V),U_{s,i_s}(x^{0\ast}_{s,k}(V),\theta_{s,k},V_{i_s})-U_{s,i_s}(x^{0\ast}_{s,k'}(V),0,V_{i_s})\}.
\end{align}
The dual form of \eqref{eq:Max2} arises from two possibilities: Either $\theta^{0\ast}_{s,k'}(V)>U_{s,i_s}(x^{0\ast}_{s,k}(V),\theta_{s,k},V_{i_s})-U_{s,i_s}(x^{0\ast}_{s,k'}(V),0,V_{i_s})$ and we equivalently have (using \hyperlink{a:RA}{(RA)}.(b))
$$
U_{s,i_s}(x^{0\ast}_{s,k'}(V),0,V_{i_s})+\theta^{0\ast}_{s,k'}(V)=U_{s,i_s}(x^{0\ast}_{s,k'}(V),\theta^{0\ast}_{s,k'}(V),V_{i_s})> U_{s,i_s}(x^{0\ast}_{s,k}(V),\theta_{s,k},V_{i_s})\geq 0,
$$
that is, the proposer's constraint is not binding at the solution of $P^\ast_{s,k'}(0,V)$ and $x^{0\ast}_{s,k'}(V)$ would otherwise be preferred over $x^{0\ast}_{s,k}(V)$ but $\theta_{s,k'}< \theta^{k'}_{s,k}(V,\theta_{s,k})=\theta^{0\ast}_{s,k'}(V)$ implies $x^{0\ast}_{s,k'}(V)$ is not feasible in $P_{s,k'}(V)$; or 
$\theta^{0\ast}_{s,k'}(V)\leq U_{s,i_s}(x^{0\ast}_{s,k}(V),\theta_{s,k},V_{i_s})-U_{s,i_s}(x^{0\ast}_{s,k'}(V),0,V_{i_s})$, and  $\theta_{s,k'}< \theta^{k'}_{s,k}(V,\theta_{s,k})$ becomes $\theta_{s,k'}< U_{s,i_s}(x^{0\ast}_{s,k}(V),\theta_{s,k},V_{i_s})-U_{s,i_s}(x^{0\ast}_{s,k'}(V),0,V_{i_s})$ which in turn is equivalent to $U_{s,i_s}(x^{0\ast}_{s,k'}(V),\theta_{s,k'},V_{i_s})< U_{s,i_s}(x^{0\ast}_{s,k}(V),\theta_{s,k},V_{i_s})$, that is, $x^{0\ast}_{s,k'}(V)$ is suboptimal even if feasible. Conversely, if the reverse strict inequality $\theta_{s,k'}> \theta^{k'}_{s,k}(V,\theta_{s,k})$ holds for some $k'$, then $x^{0\ast}_{s,k'}(V)$ is both feasible and strictly preferred over $x^{0\ast}_{s,k}(V)$.

To summarize, realizations of $\boldsymbol\theta_s$ at states $s\in\mathcal{S}^R$ that render proposal $x^{0\ast}_{s,k}(V)$ optimal are contained in the interior of the set
$$
\Theta^{\ast}_{s,k}(V)=\{\boldsymbol\theta_s\mid \theta_{s,k}\geq \theta^{0\ast}_{s,k}(V), \theta_{s,k'}\leq\theta^{k'}_{s,k}(V,\theta_{s,k})\text{ for all }k'\ne k\},
$$
which is defined using weak inequalities to include zero probability events at which more than one proposals may be optimal. Outside such knife-edge events, either voters of a decisive coalition strictly prefer that unique best proposal when $|X_{s,k}|=1$ or, when $|X_{s,k}|>1$, that proposal is approachable by strictly acceptable agreements and is accepted with probability one in any equilibrium, that is, any equilibrium is (essentially) in pure proposal and voting strategies for states $s\in\mathcal{S}^R$.  For all $s\in\mathcal{S}^R$, $k$, and $j$, define the contribution of a proposal in $X_{s,k}$ to $j$'s expected surplus by
\begin{align}
\bar{U}^\ast_{s,k,j}(V)=\int_{\Theta^{\ast}_{s,k}(V)} U_{s,j}(x^{0\ast}_{s,k}(V),\theta_{s,k},V_j)f_s(\boldsymbol\theta_s)d\boldsymbol\theta_{s}.
\end{align}
The equilibrium mapping is still defined by the left-hand-side of \eqref{eq:EqMap} except $\bar{U}_{s,j}(e)$ for states $s\in\mathcal{S}^R$ is now given by 
\begin{align}\label{eq:ubars}
\bar{U}_{s,j}(e)&=
\sum_{k}\bar{U}^\ast_{s,k,j}(V)+U^{sq}_{s,j}(e),\text{ all }j,s\in\mathcal{S}^R,
\end{align}
 (and by \eqref{eq:US} for $s\in \mathcal{S}$). The set of endogenous variables remains $E= \mathcal{P} \times \mathbb{R}^{|\mathcal{R}||\mathcal{J}|}$ with $\dim E=\dim \Theta=K+|\mathcal{R}||\mathcal{J}|$, keeping $K=\sum_{s\in \mathcal{S}}K_s$ as random variables $\boldsymbol\theta_s, s\in\mathcal{S}^R$, are \emph{not} model parameters.   The following Lemma ensures the equilibrium mapping $\Phi$ preserves a key property of the version with $\mathcal{S}^R=\emptyset$:
 \begin{lemma}\label{Lem:IntpwL}
For all $s\in \mathcal{S}^R$, $k$, $j$, and $V$, $\bar{U}^\ast_{s,k,j}(V)$ is pwL continuous at $V$.
\end{lemma}
\noindent With set $\tilde{\Theta}$ defined as in \eqref{eq:tTheta0} and using Lemma~\ref{Lem:IntpwL}, we conclude as in Theorem~\ref{Th:D}:

\begin{Theorem}\label{Th:R}
Game $\Gamma(\boldsymbol\theta)$ with random agreement payoff states is nice for all $\boldsymbol\theta$ outside the null set $\tilde{\Theta}$.
\end{Theorem}
\noindent Models covered by Theorem \ref{Th:R} include those in \cite{MerloWilson95} and \cite{EraslanMerlo02} (under unanimity). Also related, with differences in the exact manner random preference parameters enter player payoffs, are models in \cite{DugganKalandrakis12} and \cite{Austen-Smithetal19}. As an immediate Corollary we conclude: 
\begin{Corollary}\label{Cor:R}
If $\mathcal{S}= \emptyset$, game $\Gamma(\boldsymbol\theta)$ with random agreement payoff states is nice for almost all interim payoff parameters $(\boldsymbol\theta_r)_{r\in \mathcal{R}}$. 
\end{Corollary}
\noindent For an illustration of the impact of Corollary \ref{Cor:R} compare Propositions \ref{Pr:D} and \ref{Pr:DR} of section \ref{s:special}.

\subsection{Interim strategic forms}\label{sub:G}

In this subsection, I introduce the most general version of the model allowing for the possibility that upon reaching interim state $r$ each player $j$ can (simultaneously) make a choice $z$ from a finite action set $\{0,1,\ldots,Z_{r,j}\}$ where $Z_{r,j}\geq 0$.  Let interim parameter $\theta_{r,j}$ now be a vector $\theta_{r,j}=(\theta_{r,j,0},\theta_{r,j,1},\ldots, \theta_{r,j,Z_{r,j}})\in \mathbb{R}^{Z_{r,j}+1}$ instead of a scalar. Interim strategy choices can affect both within period payoff as well as the transition to next period's state. Denote a profile of pure action choices by players at the interim stage by $\boldsymbol z$ and write $\boldsymbol z=(z,\boldsymbol z_{-j})$ if player $j$'s choice of action is $z$ and that of other players is $\boldsymbol z_{-j}$. Each player is endowed with an interim payoff function $w_{r,j}:\times_{j}\{0,\ldots,Z_{r,j}\}\to \mathbb{R}$ so that if a period starts with state $s$, reaches interim state $r$, and action profile $\boldsymbol z=(z,\boldsymbol z_{-j})$ prevails, then player $j$ (vNM) payoff for that period is equal to $u(s,\boldsymbol\theta_s,x,C)+w_{r,j}(z,\boldsymbol z_{-j})+\theta_{r,j,z}$ if proposal $x$ is approved by coalition $C$ (with either fixed or randomly realized agreement parameters $\boldsymbol\theta_s$).  Next period's state is drawn from a distribution that depends on the joint interim action profile, so that the probability of reaching state $s'$ is $q(s'\mid r, \boldsymbol z)$ with $\sum_{s}q(s\mid r, \boldsymbol z)\leq 1$ for all $r, \boldsymbol z$.

Let $\beta_{r,j}\in \Delta^{Z_{r,j}}$ denote a  (stationary Markov) mixed strategy for $j$ at interim state $r$, where $\Delta^N$ is the $N$-dimensional unit simplex in $\mathbb{R}^{N+1}$. Denote interim strategy profiles by $\boldsymbol \beta_r=(\beta_{r,j})_j$, and let $\boldsymbol \beta_{r,-j}$ be a profile of such choices by players other than $j$. By setting 
\begin{align*}
\bar{w}_{r,j}(z,\boldsymbol\beta_{r,-j})&=\sum_{\boldsymbol z_{-j}}\left(\prod_{j'\ne j}\beta_{r,j',z_{j'}}\right)w_{r,j}(z,\boldsymbol z_{-j}),\\
\bar{q}_{r,j}(s\mid z,\boldsymbol\beta_{r,-j})&=\sum_{\boldsymbol z_{-j}}\left(\prod_{j'\ne j}\beta_{r,j',z_{j'}}\right)q(s\mid r,(z,\boldsymbol z_{-j})),
\end{align*}
interim values induced by a strategy profile $\sigma$ now satisfy
\begin{align*}
V^\sigma_{r,j}=&\sum_z\beta_{r,j,z}\left(\bar{w}_{r,j}(z,\boldsymbol\beta_{r,-j})+\theta_{r,j,z}+\delta_{j}\sum_{s}\bar{q}_{r,j}(s\mid z,\boldsymbol\beta_{r,-j})\bar{U}^\sigma_{s,j}\right)\text{ for all }r,j,
\end{align*}
instead of \eqref{eq:Vsigma} and $\bar{U}^\sigma_{s,j}$ is as in \eqref{eq:surplus}. The setup of section \ref{sub:R} (or \ref{sub:B}) is a special case in which $Z_{r,j}=0$ for all $r,j$, $w_{r,j}$ is identically zero, and $\theta_{r,j}=(\theta_{r,j,0})$. 
In addition to equilibrium conditions \ref{eq:PEq}, \ref{eq:VEq}, an equilibrium $\sigma$ also satisfies 
\begin{align}\label{eq:BEq}
V^\sigma_{r,j}\geq 
\bar{w}_{r,j}(z,\boldsymbol\beta_{r,-j})+\theta_{r,j,z}+\delta_{j}\sum_{s}\bar{q}_{r,j}(s\mid z,\boldsymbol\beta_{r,-j})\bar{U}^\sigma_{s,j},&\text{ for all $r,j,z$}. \tag*{($B$)}
\end{align}

To ensure optimal play in interim strategic forms through equilibrium mapping $\Phi$, define for each $r,j$ the set $\mathcal{B}_{r,j}=\{b_{r,j}\in \mathbb{R}^{Z_{r,j}+1}\mid \sum_{z}[b_{r,j,z}]_+=1\}$ and let $\mathcal{B}=\underset{r\in \mathcal{R},j\in \mathcal{J}} \times \mathcal{B}_{r,j}$, which is a $Z$-dimensional smooth manifold (without boundary),  $Z=\sum_{r\in \mathcal{R},j\in \mathcal{J} } Z_{r,j}$. Collect endogenous variables in $e=(\boldsymbol p, V, \boldsymbol b)\in E$ where $\boldsymbol b\in \mathcal{B}$ and $E=\mathcal{P}\times \mathbb{R}^{|\mathcal{R}||\mathcal{J}|}\times\mathcal{B}$ has dimension $\dim E=K+|\mathcal{R}||\mathcal{J}|+Z$.  Similarly, we have introduced $Z$ additional parameters in $\boldsymbol\theta=((\theta_{r,j})_{r,j},(\boldsymbol\theta_s)_s)\in \Theta$.  The equilibrium mapping, $\Phi:E\rightrightarrows \mathbb{R}^{K+|\mathcal{R}||\mathcal{J}|+Z}$, is the left-hand-side of \eqref{eq:EqMapa} and \eqref{eq:EqMapN} (which replaces \eqref{eq:EqMapb})
\begin{align}\label{eq:EqMapN}
&V_{r,j}-[-b_{r,j,z}]_+-\bar{w}_{r,j}(z,[\boldsymbol b_{r,-j}]_+)-\delta_{j}\sum_s\bar{q}_{r,j}(s\mid z,[\boldsymbol b_{r,-j}]_+)\bar{U}_{s,j}(e)=\theta_{r,j,z},\text{ all }r,j, z.
\end{align}
Above, function $y\mapsto [y]_+$ outputs a vector (applied coordinate-wise) when the input is a vector. Equation \eqref{eq:EqMapN} ensures players best-respond using best actions with probability $[b_{r,j,z}]_+$ while the negative part of $b_{r,j,z}$ represents the level of sub-optimality of unused pure actions. Using the same notation, the subset of non-nice parameters $\tilde{\Theta}$ remains as in \eqref{eq:tTheta0} but with $E$ and all relevant subsets accordingly updated to include coordinates in $\mathcal{B}$. Because this generalized equilibrium mapping preserves the pwL continuity property outside the closed set $\tilde{E}^0$, the conclusion of  Theorems \ref{Th:D} and \ref{Th:R} is now subsumed by Theorem \ref{Th:G}:
\begin{Theorem}\label{Th:G}
Game $\Gamma(\boldsymbol\theta)$ with random agreement payoff states and interim strategic forms is nice for all $\boldsymbol\theta$ outside the null set $\tilde{\Theta}$.
\end{Theorem}
\noindent A number of bargaining models incorporate finite action choices by players between bargaining stages, for example, \cite{FernandezGlazer91}, \cite{BuschWen95}, \cite{AnderliniFelli01}, \cite{AcemogluRobinson01}, \cite{Fearon04}, \cite{Powell13}.  Models in which players exert effort or resources to become the proposer as in \cite{Evans97}, \cite{Yildirim07}, \cite{Ali15}, involve continuous action choices so Theorem \ref{Th:G} provides results for discrete approximations of these models (but see also Appendix \ref{App:interim}).
 
Corollary \ref{Cor:R} extends to this more general setting and (when $K_s=0$ for all $s$):
\begin{remark}\label{Rem:stochastic}
The class of games $\Gamma(\boldsymbol\theta)$ subsumes finite stochastic games.
\end{remark}
\noindent Theorem~\ref{Th:G} then recovers determinacy results for finite state stochastic games, and a more detailed comparison with this literature appears after upcoming Theorem \ref{Th:Exist}. I conclude with a discussion of two additional extensions of the model.  The first extension accommodates rejector-dependent protocols origninating in \cite{Selten81} and widely used in the literature on coalition formation (e.g., \cite{Chatterjeeetal93}, \cite{MoldovanuWinter95}, \cite{Bloch96}, \cite{RayVohra99}, \cite{HyndmanRay07}, \cite{CompteJehiel10}) and I expand on that extension in Appendix \ref{App:RP}. The second extension is to assume action sets for each player and interim state are $Z_{r,j}$-dimensional continuous sets instead of finite sets $\{0,1,\ldots, Z_{r,j}\}$.  I flesh out the details on this extension in Appendix \ref{App:interim}.

\section{Existence and Uniqueness of equilibrium}\label{s:Exist}

I turn to the question of existence and possible uniqueness of equilibrium in this section.  Existence of equilibrium is addressed in a comprehensive class of bargaining models by \cite{Duggan17}.  While he admits some additional generality the models are not nested. Specifically with regard to the version of the model with random agreement payoff parameters introduced in subsection \ref{sub:R}, existence of equilibrium is also established in the bargaining models studied in \cite{DugganKalandrakis12}. They are the first to introduce noise in preference parameters explicitly with the objective of obtaining existence of equilibrium in a stochastic game with continuous state space, but their environment also covers finite state spaces. Random agreement payoff parameters enter differently in the current setup: Either they only enter the proposer's payoff function and their effect generally depends on the coalition that approves the proposal, or they can be shared by both voters and the proposer in the discrete case (singleton $X_{s,k}$) (whereas both proposer and voter payoffs are subjected to distinct preference shocks in \cite{DugganKalandrakis12}).  

For the arguments in this and the next section, I unpack the definition of the equilibrium mapping by adding the equations that define manifolds $\mathcal{P},\mathcal{B}$ as additional output coordinates and switching to Euclidean domain. This is an equivalent formulation that allows more elementary arguments and is likely to be more useful in applied work.\footnote{We could equivalently fix an orientation for manifold $E$ in order to consistently sign the Jacobian of $\Phi$ for the purposes of Theorem \ref{Th:Exist}. The equivalent mapping $\hat{\Phi}$ obviates the need to use local representations or keep track of orientation, besides the convention stipulated in footnote \ref{foot:order}.}  In particular, define the correspondence $\hat{\Phi}:\mathbb{R}^{|\mathcal{S}|+K+2|\mathcal{R}||\mathcal{J}|+Z}\times \Theta \rightrightarrows \mathbb{R}^{|\mathcal{S}|+K+2|\mathcal{R}||\mathcal{J}|+Z}$ by \eqref{eq:EqMapHat}:\footnote{For these arguments, $e$ is an element of $\mathbb{R}^{|\mathcal{S}|+K+2|\mathcal{R}||\mathcal{J}|+Z}$ (instead of an element of the submanifold $E$) and the order of states $s\in \mathcal{S}$ in \eqref{Hata} and of $r,j$ in  \eqref{Hatb} and  \eqref{Hatc} matches the order in which the corresponding coordinates $\ldots,p_{s,0},\ldots,p_{s,K_s},\ldots$, $\ldots,V_{r,j},\ldots$, and $\ldots,b_{r,j,0},\ldots,b_{r,j,Z_{r,j}},\ldots$ are ordered in $e$ (but can otherwise be arbitrary). Similarly, the order of output coordinates within each of \eqref{Hata} (for specific $s$) and \eqref{Hatc} (for specific $r,j$) is as listed, starting with the coordinate that ensures mixing probabilities sum up to one and then following the enumeration of $k$ and $z>0$ in input $e$, respectively. The above also apply for function $\hat{\Phi}_0$ defined in \eqref{eq:EqMapHat0} in the Appendix.\label{foot:order}}
\begin{subequations}\label{eq:EqMapHat}
\begin{align}
\left.\begin{aligned}\label{Hata}
[p_{s,0}]_++\sum_k [p_{s,k}]_+-1,&\\
\theta^\ast_{s,k}(e)-[-p_{s,k}]_{+}-\theta_{s,k},& \text{ all }k,
\end{aligned}
\right\}  &\text{ all $s\in \mathcal{S}$}\\
\left.\begin{aligned}\label{Hatb}
V_{r,j}-[-b_{r,j,0}]_+-\theta_{r,j,0}-\Biggl(\bar{w}_{r,j}(0,[\boldsymbol b_{r,-j}]_+)+&\\
\left.\delta_{j}\sum_s\bar{q}_{r,j}(s\mid 0,[\boldsymbol b_{r,-j}]_+)\bar{U}_{s,j}(e)\right)&
\end{aligned}\right\}&\text{ all }r,j.\\
\left.\begin{aligned}\label{Hatc}
\sum_{z\geq 0} [b_{r,j,z}]_+-1,&\\
V_{r,j}-[-b_{r,j,z}]_+-\theta_{r,j,z}-\Biggl(\bar{w}_{r,j}(z,[\boldsymbol b_{r,-j}]_+)+&\\
\left.\delta_{j}\sum_s\bar{q}_{r,j}(s\mid z,[\boldsymbol b_{r,-j}]_+)\bar{U}_{s,j}(e)\right),&\text{ all } z>0,
\end{aligned}\right\}&\text{ all }r,j.
\end{align}
\end{subequations}
\noindent By relying on the extension of topological degree theory for correspondences developed in \cite{CellinaLasota69} and on Theorem \ref{Th:G}, I show the following:

\begin{Theorem}\label{Th:Exist}
An equilibrium exists for all $\boldsymbol\theta$. If $\boldsymbol\theta\notin \tilde{\Theta}$ then the number of equilibria is odd. Furthermore, if $\det D_e\hat{\Phi}(e;\boldsymbol\theta)>0$ for all $e\in \Phi^{-1}(\boldsymbol\theta)$, then there is a unique equilibrium. 
\end{Theorem}
\noindent Recall that uniqueness as well as the number of equilibria in Theorem \ref{Th:Exist} is with regard to equivalence classes of equilibria (see footnote \ref{foot:benign}).  In the special case game $\Gamma(\boldsymbol \theta)$ is a stochastic game per Remark~\ref{Rem:stochastic}, Theorems~\ref{Th:G} and \ref{Th:Exist} recover or strengthen analogous results for finite stochastic games (\cite{HallerLagunoff00}, \cite{HeringsPeeters04}, \cite{GovindanWilson09}, \cite{DoraszelskiEscobar10}). There are some differences in parameterization among these results and genericity here is established with regard to the space of action-specific payoff parameters as used in \cite{KohlbergMertens86} and \cite{GovindanWilson09} as opposed to stage outcome payoff parameters ($Z=\sum_{r\in \mathcal{R}}\sum_{j\in \mathcal{J}}(Z_{r,j}+1)$ versus $\sum_{r\in \mathcal{R}}\left(\prod_{j\in \mathcal{J}}(Z_{r,j}+1)\right)$ parameters).
  
In bargaining games, the uniqueness criterion of Theorem~\ref{Th:Exist} is also applied in a special case of the models in \cite{Kalandrakis06}.  A more general version of this approach to uniqueness (using degree/index theory for correspondences and assigning an index to connected components of equilibria) is used by \cite{EraslanMcLennan13}.  A different but related uniqueness condition is used by \cite{Kalandrakis15a} who recovers the uniqueness result of \cite{Eraslan02}.  Whereas Theorem \ref{Th:Exist} relies on a local Jacobian sign condition and a proper homotopy, the Jacobian condition in \cite{Kalandrakis15a} is a more stringent global condition, imposing restrictions on principle minors as well as on the Jacobian itself of an almost everywhere differentiable equilibrium mapping. That stronger condition yields the stronger conclusion of injectivity of the equilibrium map.

\section{Comparative Statics}\label{s:CS}

I turn to the question of how equilibrium changes locally as we vary model primitives in this section.  To address this question comprehensively, I introduce additional parameters $\boldsymbol \eta \in\mathcal{H}\subseteq \mathbb{R}^{D_{\boldsymbol \eta}}$ distinct from payoff parameters $\boldsymbol \theta$, which may enter non-trivially in any of the following model objects: $u^{\boldsymbol \eta}_{s,j}(x,\theta)$, $u^{sq,\boldsymbol \eta}_{s,j}$, $q^{\boldsymbol \eta}(r|s,x)$, $\delta^{\boldsymbol \eta}_{r,j}$, $H^{\boldsymbol \eta}_{s,k}(x)$, $G^{\boldsymbol \eta}_{s,k}(x)$, $q^{\boldsymbol \eta}(s| r,\boldsymbol z)$, $w^{\boldsymbol \eta}_{r,j}(\boldsymbol z)$ for all $j, s, k, r, \boldsymbol z$.  I follow the convention of entering parameters $\boldsymbol \eta$ as a superscript in all functions (except the equilibrium mapping) to conserve space. I assume that $\mathcal{H}$ is open and that, in addition to smoothness assumptions in \hyperlink{a:C2}{(C2)}, all above model functions and their first derivatives with respect to $x,\theta,$ are jointly continuously differentiable in these arguments and $\boldsymbol \eta$ for all $\boldsymbol \eta\in \mathcal{H}$, and that all versions of the model obtained by specifying $\boldsymbol \eta$ in $\mathcal{H}$ satisfy all extant assumptions.  Parameters $\boldsymbol \eta$ were up to now (implicitly) fixed at initial value $\boldsymbol \eta_0\in \mathcal{H}$ and all objects that are functions of $\boldsymbol\eta$ but have not featured it as an argument are evaluated at this, heretofore fixed, point $\boldsymbol\eta_0$ (e.g., $u_{s,j}(x,\theta)=u^{\boldsymbol \eta_0}_{s,j}(x,\theta)$, $U_{s,j}(\cdot)=U^{\boldsymbol\eta_0}_{s,j}(\cdot)$, etc.).  Viewed as parameters in optimization program \ref{D:PbaruV},  $x^\ast_{s,k},\theta^\ast_{s,k}, x^{0\ast}_{s,k},\theta^{0\ast}_{s,k}$ become functions of these parameters, $x^{\ast\boldsymbol\eta}_{s,k},\theta^{\ast\boldsymbol\eta}_{s,k}$, etc.,\footnote{The arguments of Lemma~\ref{Lem:pwL} apply verbatim to ensure that these functions are pwL continuous at $(e,\boldsymbol\eta_0)$.}  and by extension so do $A^{\ast\boldsymbol\eta}_{s,k}$ and $\bar{U}^{\ast\boldsymbol\eta}_{s,k,j}$.  I explicitly introduce parameters $\boldsymbol\eta$ as an argument in equilibrium mappings $\Phi(e;\boldsymbol \eta),\hat{\Phi}(e;\boldsymbol\theta,\boldsymbol \eta)$ (that is, $\Phi(e)=\Phi(e;\boldsymbol \eta_0)$ and $\hat{\Phi}(e;\boldsymbol\theta)=\hat{\Phi}(e;\boldsymbol\theta,\boldsymbol \eta_0)$) with $\boldsymbol\eta$ entering both directly through model primitives, as well as indirectly via $x^{\ast\boldsymbol\eta}_{s,k},\theta^{\ast\boldsymbol\eta}_{s,k}$ (and $A^{\ast\boldsymbol\eta}_{s,k}$, and $\bar{U}^{\ast\boldsymbol\eta}_{s,k,j}$).  We readily obtain:

\begin{Theorem}\label{Th:CS0}
For all $\boldsymbol\theta_0\notin \tilde{\Theta}$ and all $e_0$ satisfying $0\in \hat{\Phi}(e_0;\boldsymbol\theta_0,\boldsymbol \eta_0)$ there exist open neighborhoods $N_{\boldsymbol\theta}$ of $\boldsymbol\theta_0$, $N_{\boldsymbol\eta}$ of $\boldsymbol\eta_0$, and $N_e$ of $e_0$ and a continuous function $\boldsymbol e: N_{\boldsymbol\theta}\times N_{\boldsymbol\eta}\to N_e$ such that $\boldsymbol e(\boldsymbol\eta_0,\boldsymbol\theta_0)=e_0$ and $0\in \hat{\Phi}(\boldsymbol e(\boldsymbol\theta,\boldsymbol\eta);\boldsymbol\theta,\boldsymbol \eta)$ for all $\boldsymbol\eta\in N_{\boldsymbol\eta},\boldsymbol\theta \in N_{\boldsymbol\theta}$.
\end{Theorem}
\noindent Theorem~\ref{Th:CS0} invokes the continuous Implicit Function Theorem of \cite{HurwiczRichter03} and ensures that equilibria of nice games persist locally: For any original equilibrium and any (small enough) changes in model parameters, there is a nearby equilibrium.  Yet, such nearby equilibria need not be unique (even though the original equilibrium in a nice game is locally unique), because we rely only on local continuity of the equilibrium mapping and mere differentiability at the original equilibrium.\footnote{In fact, the Inverse function Theorem of \cite{HurwiczRichter03} (Theorem 4, p. 84-85) can also be used to deduce (mere) differentiability of an inverse function $\boldsymbol e(\boldsymbol\eta_0,\cdot):N_{\boldsymbol\theta}\to N_e$ at $\boldsymbol\theta_0$. Again, such inverse functions need not be unique (though they all share the same derivative).}  

To strengthen these results, we need stronger properties of the equilibrium mapping at each solution. The main objective is to strengthen mere differentiability to continuous differentiability so that the classic Implicit Function Theorem can be applied.  The source of the residual non-smoothness are solution functions $x^{\ast\boldsymbol\eta}_{s,k},\theta^{\ast\boldsymbol\eta}_{s,k},x^{0\ast\boldsymbol\eta}_{s,k},\theta^{0\ast\boldsymbol\eta}_{s,k}$ and, specifically,  the fact that program \ref{D:PbaruV} may fail LICQ and SCS, properties that are known to characterize continuous differentiability of solutions to non-linear programs under the SOSC (\cite{FiaccoIshizuka90}, Theorem 5.1, pages 224-225). In view of assumption \hyperlink{a:LI}{(LI)}, failure of LICQ arises from binding player inequality constraints.  But configurations of player binding constraints are determined by interim continuation values and LICQ indeed obtains generically in these continuation values (Lemma \ref{Lem:ALICQ}).\footnote{This refers to LICQ in program \ref{D:PbaruV}. Both LICQ and the MFCQ can fail in a robust way in equilibrium for program \ref{D:PthetaV}.  See the equilibrium corresponding to Figure \ref{fig:example}.c in Appendix \ref{App:example}.}  Similarly, SCS holds generically in interim continuation values for all player inequality constraints. Unfortunately, SCS may still fail for any binding exogenous inequality constraints, $G^{\boldsymbol \eta}_{s,k}$. One possible resolution of this last source of non-smoothness is to derive a result that is generic in parameters $\Theta$ as well as additional parameters $\boldsymbol \eta$ that suitably appear in exogenous inequalities $G^{\boldsymbol \eta}_{s,k}$. But this extra parameterization may be unnecessary in a wide set of applications and in the spirit of limiting the analysis to results generic in payoff parameters, I will instead introduce the following condition: \hypertarget{a:CS}{(\textbf{CS})} For all $s,k$, all $C\in \mathcal{C}_{s,k}$, all $U_s,V$, all $x\in X_{s,k}$, and all $\theta$, if $U_{s,C\cup\{i_s\}}(x,\theta,V)\geq \mathbbm{1}_{\mathcal{S}\times \{i_s\}}(s,j)U_s$ for all $j\in C\cup\{i_s\}$ and $G_{s,k,\ell}(x)=0$ for some $\ell$ then there exists $d$ such that 
 $\left\{\begin{aligned}
&D_xU_{s,\bar{C}}(x,\theta,V)d>0\\
&D_x\bar{G}_{s,k,\ell'}(x)d\geq 0, \ell'\ne\ell,\\
&D_xH_{s,k}(x)d=0\end{aligned}\right.$ or 
$\begin{pmatrix}
D_{x,\theta}U_{s,\bar{C}}(x,\theta,V)\\ 
D_{x,\theta}\bar{G}_{s,k}(x)\\ 
D_{x,\theta}H_{s,k}(x)\end{pmatrix}$ is (row) rank-defficient, where $\bar{C}=\{j\in C\cup\{i_s\}\mid U_{s,j}(x,\theta,V)= \mathbbm{1}_{\mathcal{S}\times \{i_s\}}(s,j)U_s\}$.
\noindent Condition \hyperlink{a:CS}{(CS)} holds vacuously if there are no inequality feasibility constraints (e.g., when $X_{s,k}$ is singleton). If there exist any binding feasibility inequality constraints then there are two ways to meet \hyperlink{a:CS}{(CS)}: One possibility is that absent that specific binding constraint there is a feasible direction of strict improvement for all indifferent players (e.g., when the constraint limits a local public good or a local public bad).  Existence of such a direction either precludes such points from being optimal agreements (if $D_xG_{s,k,\ell}(x)d\geq 0$) or if such points are optimal agreements it ensures the feasibility inequality constraint binds with SCS.  The second possibility allows failure of SCS at an optimal agreement but requires failure of LICQ, such as when the gradient of the offending feasibility constraint is duplicated by linear combinations of gradients of player constraints.  For example, \hyperlink{a:CS}{(CS)} holds in case \hyperlink{a:CF}{(CF).(a)} of subsection \ref{sub:CF} where $q(r\mid s,x)$ is constant in $x\in\{k\}\times Y_{s,k}$, the gradient of the feasibility constraint $y_j\geq 0$ is a multiple of the gradient of player $j$'s acceptance constraint, and the only way for the non-negativity constraint $y_j\geq 0$ to be binding with failure of SCS at an optimum is for player $j$'s constraint to also be binding, that is, a failure of SCS must coincide with failure of LICQ.  Because LICQ holds for almost all continuation values, continuous differentiability obtains generically for all relevant equilibrium functions under this extra assumption.

\begin{lemma}\label{Lem:C1}
If \hyperlink{a:CS}{(CS)} holds, then for all $s\in \mathcal{S}$ and all $k$ there exists a closed null set $\tilde{E}^{1}_{s,k}$ such that $\tilde{E}^{0}_{s,k}\subseteq \tilde{E}^{1}_{s,k}$ and $\theta^{\ast\boldsymbol\eta}_{s,k}(e)$, $x^{\ast\boldsymbol\eta}_{s,k}(e)$ are $C^1$ at $(e,\boldsymbol\eta_0)$ for all $e\notin \tilde{E}^{1}_{s,k}$. In addition, for all $s\in\mathcal{S}^R$, all $k$, and all $j$ there exists a closed null set $\tilde{\mathcal{V}}^{1}_{s,k}$ such that $\bar{U}^{\ast\boldsymbol\eta}_{s,k,j}(V)$ is $C^1$ at $(V,\boldsymbol\eta_0)$ for all $V\notin \tilde{\mathcal{V}}^{1}_{s,k}$.
\end{lemma}
Using Lemma~\ref{Lem:C1} we obtain the following substantial strengthening of Theorems~\ref{Th:G} and \ref{Th:CS0}:
\begin{Theorem}\label{Th:CS1}
If \hyperlink{a:CS}{(CS)} holds, then there exists a \underline{closed} and null set $\tilde{\tilde{\Theta}}$ with $\tilde{\Theta}\subseteq \tilde{\tilde{\Theta}}$, such that for all $\boldsymbol\theta_0 \notin  \tilde{\tilde{\Theta}}$ and for all $e_0$ satisfying $0\in \hat{\Phi}(e_0;\boldsymbol\theta_0,\boldsymbol\eta_0)$, $\hat{\Phi}$ is a single-valued $C^1$ function at $(e_0,\boldsymbol\theta_0,\boldsymbol\eta_0)$ and function $\boldsymbol e: N_{\boldsymbol\theta}\times N_{\boldsymbol\eta}\to N_e$ of Theorem \ref{Th:CS0} is $C^1$ and for all $\boldsymbol\eta\in N_{\boldsymbol\eta}$ and $\boldsymbol\theta \in N_{\boldsymbol\theta}$,  $e=\boldsymbol e(\boldsymbol\theta,\boldsymbol\eta)$ is the unique solution of $\hat{\Phi}(e;\boldsymbol\theta,\boldsymbol \eta)=0$ in $N_e$ and $D_{\boldsymbol\theta,\boldsymbol\eta} \boldsymbol e(\boldsymbol\theta,\boldsymbol\eta)=-[D_e\hat{\Phi}(\boldsymbol e(\boldsymbol\eta,\boldsymbol\theta);\boldsymbol\theta,\boldsymbol\eta)]^{-1}
D_{\boldsymbol\theta,\boldsymbol\eta}\hat{\Phi}(\boldsymbol e(\boldsymbol\eta,\boldsymbol\theta);\boldsymbol\theta,\boldsymbol\eta)$.
\end{Theorem}
\noindent Theorem \ref{Th:CS1} isolates non-nice games in a \emph{closed} subset $\tilde{\tilde{\Theta}}$ of payoff parameters, a superset of the set $\tilde{\Theta}$ of Theorem \ref{Th:G}.  For the significance of isolating pathological models in a closed null set see \cite{Debreu70}. On the other hand, Theorem \ref{Th:G} holds even if \hyperlink{a:CS}{(CS)} does not.

\section{Special Cases}\label{s:special}

To illustrate these results, I specialize the model to a subset of modal applications.  The emphasis is in clarifying the manner such applications map to the general model formulation, and on the interpretation of payoff parameters $\boldsymbol\theta$.

\subsection{Coalition Formation}\label{sub:CF}

I borrow elements from the general framework of \cite{GomesJehiel05} to cover several coalition formation (from now on CF) models as special cases.  Interim states $r\in \mathcal{R}$ are a \emph{state of the world} and a state state $s=(r,i)$ is a state of the world and a proposer (so $\mathcal{S}\subseteq \mathcal{R}\times \mathcal{J}$).  Possible agreements at state $s=(r,i)$ are drawn from feasibility sets $X_{s,k}$ where each $k=1,\ldots, K_s$ corresponds to a pair $C_{s,k},r_{s,k}$, that is, a coalition $C_{s,k}\subseteq \mathcal{J}\setminus \{i\}$ and a state of the world $r_{s,k}\in \left(\mathcal{R}\setminus \{r\}\right)\cup\{r_0\}$ to transition to. Let $\mathcal{C}_{s,k}=\{C_{s,k}\}$ and $X_{s,k}=\{k\}\times Y_{s,k}\subset \mathbb{R}^D$, so that $X_{s,k}\cap X_{s,k'}=\emptyset$ for all distinct $k,k'$. Interim state transition probabilities satisfy $q(r_{s,k}\mid s,x)=1$ if $x\in X_{s,k}$ and $r_{s,k}\in \mathcal{R}$, while $\sum_{r}q(r\mid s,x)=0$ if $x\in X_{s,k}$ and $r_{s,k}=r_0$, so $r_0\notin \mathcal{R}$ corresponds to any agreements upon which the game terminates.  If a proposal is rejected the game remains at the original state of the world, $q^{sq}(r\mid s)=1$ if $s=(r,i)$. If state of the world $r'$ prevails at the end of a period, then next period state is $s'=(r',i')$ and $\sum_{i'}q((r',i')\mid r')=1$.  Assume disagreement payoff $u^{sq}_{s,j}=0$ for all $s,j$ and \hypertarget{a:CF}{(\textbf{CF})} For all $s,k$ one of the following holds: (a) $Y_{s,k}=\{y\in \mathbb{R}^{|\mathcal{J}|}_+\mid \sum_{j} y_j=1\}$ and $u_{s,j}(x,\theta_{s,k})=\theta_{s,k} y_j$, $\theta_{s,k}>0$. (b)  $Y_{s,k}=\{y\in [-\bar{y},\bar{y}]^{|\mathcal{J}|}\mid  \text{$\sum_{j\in C^\ast_{s,k}} y_j=0$ and $y_j=0$ for all $j\notin C^\ast_{s,k}$}\}$, $\bar{y}>0$ and $u_{s,j}(x,\theta_{s,k})=y_j+\mathbbm{1}_{\{i_s\}}(j)\theta_{s,k} $. (c) $Y_{s,k}\subseteq \mathbb{R}^{D-1}$ is a compact, convex set defined by constraints that satisfy \hyperlink{a:LI}{(LI)}, \hyperlink{a:C2}{(C2)} and $u_{s,j}(x,\theta_{s,k})=v_{j}(y)+\mathbbm{1}_{C^\ast_{s,k}}(j)\theta_{s,k}$ for some strictly concave, $C^2$ function $v_j:Y_{s,k}\to \mathbb{R}$ for all $j$.

Variant \hyperlink{a:CF}{(CF).(b)} effectively captures a Transferable Utility (TU) framework as in \cite{GomesJehiel05} by setting $\bar{y}$ sufficiently large relative to players' discount factors and admissible payoff parameters in $\Theta$.  In particular, it is assumed that \hyperlink{a:PR}{(PR).(d)} is satisfied in case \hyperlink{a:CF}{(CF).(b)} where $\mathcal{J}_{s,k}(x)=\{i_s\}$ for all $x$.  Cases \hyperlink{a:CF}{(CF).(a)} and \hyperlink{a:CF}{(CF).(c)} are NTU environments, with obvious possible externalities in case \hyperlink{a:CF}{(CF).(c)} (though externalities are admitted in all cases via the interim parameters $\theta_{r,j}$), and \hyperlink{a:PR}{(PR).(d)} certainly holds in these cases because $C^\ast_{s,k}\subseteq \mathcal{J}_{s,k}(x)$ for all $s,k$ and some $x\in X_{s,k}$. Agreement parameter $\theta_{s,k}$ enters  multiplicatively in case \hyperlink{a:CF}{(CF).(a)} where it is equal to the \emph{value} of the coalition (as in case \hyperlink{a:CF}{(CF).(b)}).  Assumptions  \hyperlink{a:C2}{(C2)}, \hyperlink{a:LI}{(LI)}, and \hyperlink{a:PR}{(PR)} are clearly satisfied.  \hyperlink{a:CO}{(CO)} and \hyperlink{a:SO}{(SO)} are also satisfied as transitions $q(r\mid s,\cdot)$ are constant in $y$ and either $u_{s,j}$ is strictly concave or the set of critical directions is empty at optimal allocations when $u_{s,j}$ is linear in $y$. We therefore conclude from Theorem \ref{Th:D}:
\begin{Proposition}\label{Pr:Coal}
The CF model is nice for almost all $\boldsymbol\theta$.
\end{Proposition}
\noindent Besides the TU model of \cite{GomesJehiel05}, Proposition \ref{Pr:Coal} covers a number of non-cooperative models of CF as special cases, including models with random proposers with or without externalities as in \cite{HartMas-Colell96}, \cite{HyndmanRay07}, \cite{CompteJehiel10}, \cite{Okada11}, \cite{Battaglini21}. Assuming $Y_{s,k}$ is singleton in case \hyperlink{a:CF}{(CF).(c)}, it also covers bargaining over discrete spaces originating in \cite{vanDammeetal90} with prime coalition formation applications in \cite{Acemogluetal08} and \cite{Acemogluetal12}, where interim parameters $\theta_r$ can stand for the payoff from these discrete agreements.

\subsection{Discrete Bargaining with endogenous status quo}\label{sub:D}
Discrete bargaining (DB) is over a finite set of alternatives $X=\{x_1,\ldots,x_k,\ldots,x_{\bar{K}}\}\subset \mathbb{R}^D$ as in \cite{Anesi10} or \cite{DiermeierEgorovSonin17}.  Each period starts with a state $s=(\tilde{x},i)$, where $\tilde{x}\in X$ is the status quo and $i$ the proposer.  Proposer $i$ can propose any $x\in X\setminus \{\tilde{x}\}$ or pass. Proposal $x$ is voted upon and if a coalition in the non-empty set $\mathcal{C}_{s,x}\subset 2^{\mathcal{J}\setminus \{i\}}$ of coalitions decisive for $x$ at state $s=(\tilde{x},i)$ support it then it is approved, otherwise the status quo $\tilde{x}$ prevails.  Players receive within period payoffs, and the game moves to the next period with a new state. This setup matches the baseline model by assuming a set of interim states equal to the set of possible status quo $\mathcal{R}=X$, letting the set of possible states $\mathcal{S}\subseteq X\times \mathcal{J}$ consist of status quo and proposer pairs, setting $K_s=\bar{K}-1$, $X_{s,k}=\{x_k\}$, and $\mathcal{C}_{s,k}=\mathcal{C}_{s,x_k}$ for all $s=(\tilde{x},i)$ and all $k=1,\ldots,\bar{K}$ such that $x_k\ne \tilde{x}$. Interim state transitions satisfy $q(x \mid s,x)=q^{sq}(\tilde{x} \mid s)=1$ for all $s=(\tilde{x},i)$ and all $x\ne \tilde{x}$, and state transitions $q((\tilde{x}',i)\mid \tilde{x})$ can be general lotteries over states conditional on interim state $\tilde{x}$ (as a special case, $\sum_iq((\tilde{x},i)\mid \tilde{x})=1$ for all $\tilde{x}\in X$).  Set payoffs $u^{sq}_{s,j}=0$ for all $s,j$, and $u_{s,j}(x_k,\theta_{s,k})=\theta_{s,k}$ for all $s, k$, and $j$.  This leaves interim payoff parameters $\theta_{r,j}$ to capture the systematic payoff from agreement $x_k=r$ (or disagreement status quo outcome $\tilde{x}=r$) in any period, and agreement parameters $\theta_{s,k}$ for state $s=(\tilde{x},i)$ reflect the impact (on all players' payoff) of transitioning to agreement $x_k$ from status quo $\tilde{x}$ under proposer $i$. With $\boldsymbol\theta=\left((\theta_{r,j})_{r,j},(\theta_{s,k})_{s,k}\right)$, Theorem \ref{Th:D} yields:
\begin{Proposition}\label{Pr:D}
The DB model with endogenous status quo is nice for almost all $\boldsymbol\theta$.
\end{Proposition}
Caveat \ref{cav:1} is particularly relevant in these environments.  In \cite{Kalandrakis26} I show that the conclusion of Proposition \ref{Pr:D} does not obtain in a lower dimensional space of parameters, notably we cannot restrict $\theta_{s,k}=0$ for all $s,k$, nor even remove the dependence of these payoffs on the proposer by setting $\theta_{s,k}=\theta_{s',k}$ for all $s=(\tilde{x},i),s'=(\tilde{x},i')$ and all $\tilde{x}$, as in either case there is an open set of payoff parameters (in the set of payoffs under these restrictions) with a continuum of equilibria that are not outcome or even payoff-equivalent.  But, if agreement parameters $(\theta_{s,k})_{k}$ are drawn randomly at the beginning of every period at every state $s$ ($\mathcal{S}=\emptyset$) as in \hyperlink{a:RA}{(RA)}, then we conclude from Corollary \ref{Cor:R}:
\begin{Proposition}\label{Pr:DR}
The DB model with random agreement payoffs at every state is nice for almost all $\boldsymbol\theta=(\theta_{r,j})_{r,j}$.
\end{Proposition}
\noindent The space of games in Proposition \ref{Pr:DR} is $\bar{K}|\mathcal{J}|$-dimensional, and coincides with the space of the systematic individual stage payoffs from each of the $\bar{K}$ agreements.  

\subsection{Legislative Bargaining}\label{sub:L}

I simplify by letting the set of players $\mathcal{J}=\{1,\ldots,j,\ldots,\bar{\kappa}\}$ for some $\bar{\kappa}\geq 2$ and assume these players form a legislature that operates under a quota voting rule requiring approval by $\kappa\leq \bar{\kappa}, \kappa>1,$ legislators for passage of a proposal. Denote minimally decisive coalitions when the proposer is player $i$ by $\mathcal{C}_i=\{C\subset \mathcal{J}\setminus \{i\}\mid |C|=\kappa-1\}$.  Noting that $|\mathcal{C}_i|=|\mathcal{C}_{i'}|$ for all $i,i'$, let $\bar{K}=|\mathcal{C}_i|$ and $C_{i,1}, \ldots, C_{i,\bar{K}}$ be any (henceforth fixed) enumeration of the elements of $\mathcal{C}_i$.  Let possible bills produced by the legislature be contained in a convex, compact set $X\subset \mathbb{R}^{D}$ defined by inequalities that satisfy \hyperlink{a:LI}{(LI)} and \hyperlink{a:C2}{(C2)}. Each period before an agreement is reached, player $i$ becomes the proposer with probability $q_i\geq 0$ and offers a proposal in $X$. If the proposal is approved, then it is implemented and the game ends with that policy implemented thereafter.  If the proposal is rejected, a status quo $\tilde{x}\in X$ remains in effect and the game moves to the next period with a new proposer.  All players discount by a common discount factor so that $\delta_j=\delta$ for all $j$. To translate this setup to the baseline model, let the set of states be the possible proposers $\mathcal{S}=\{i\in\mathcal{J}\mid q_i>0\}$ and assume a single interim state, that is, $\mathcal{R}=\{r\}$. Interim state $r$ signifies an agreement has not been reached at the end of a period and accordingly I assume transition probabilities satisfy $q(s\mid r)=q_{i_s}$ for all $s$, and $q^{sq}(r\mid s)=1$ for all $s$ and $q(r\mid s,x)=0$ for all $s,x\in X$, capturing the end of the game. Each player is endowed with a $C^2$ utility function $v_j:X\to\mathbb{R}$, and agreement stage payoff functions take the form $u_{s,j}(x,\theta)=\frac{v_{j}(x)}{1-\delta}+\mathbbm{1}_{\{i_s\}}(j)\theta$, while status quo payoff is set to $u^{sq}_{s,j}=v_j(\tilde{x})$ for all $j,s$. I further specialize to one of three possibilities: \hypertarget{a:LB}{(\textbf{LB})} One of the following holds (a) $X\subset \mathbb{R}$, $v_j$ is strictly concave on $X$ for all $j$, and $K_s=1$ with $X_{s,1}=X$ and $\mathcal{C}_{s,1}=\mathcal{C}_{i_s}$ for all $s$. (b) $X\subset \mathbb{R}^D, D\geq  1$, $v_j$ is strictly concave on $X$ for all $j$, $K_s=\bar{K}$ with $X_{s,k}=X$ and $\mathcal{C}_{s,k}=\{C_{i_s,k}\}$ for all $s$ and all $k=1,\ldots,\bar{K}$. (c) $X=\{x\in \mathbb{R}^{\bar{\kappa}}_+\mid \sum_jx_j\leq 1\}$, $v_j(x)=x_j$ for all $j$, $K_s=\bar{K}$ with $X_{s,k}=X$ and $\mathcal{C}_{s,k}=\{C_{i_s,k}\}$ for all $s$ and all $k=1,\ldots,\bar{K}$.  Interim payoff parameter $\theta_{r,j}$ is interpreted as a delay cost so that $\theta_{r,j}<0$.\footnote{Thus $\theta_{r,j}=-c_j$ in the notation used by \cite{Rubinstein82} in his alternative to the discounting model.  Alternatively, we can set $u^{sq}_{s,j}=0$ and interpret $\theta_{r,j}$ as the payoff from the status quo for all $j$ and then add a mild status quo inefficiency assumption, i.e., there exists $x\in X$ such that $\theta_{r,j}<v_j(x)$ for all $j$.\label{foot:delay}}  Letting $\boldsymbol\theta_{s}=(\theta_{s,k})_k$ represent the vector of agreement parameters, proposer $i_s$ secures an extra payoff $\hat{\theta}(\boldsymbol\theta_s,x,C)$ if proposal $x$ is approved by coalition $C$. This reflects a payoff shift for striking any agreement in case \hyperlink{a:LB}{(LB).(a)} and varies non-trivially with the approving coalition in cases \hyperlink{a:LB}{(LB).(b)-(c)}.

This model satisfies \hyperlink{a:C2}{(C2)},  \hyperlink{a:LI}{(LI)}, \hyperlink{a:CO}{(CO)}, \hyperlink{a:SO}{(SO)}, and all components of \hyperlink{a:PR}{(PR)} except possibly \hyperlink{a:PR}{(PR).(d)} as $\mathcal{J}_{s,k}(x)=\{i_s\}$ for all $x\in X$.  In particular, it is possible that $j\ne i$ rejects all proposals of $i$ anticipating a large future payoff boost from agreement parameters $\boldsymbol\theta_s$ when $i_s=j$ is a proposer.  With delay costs $\theta_{r,j}<0$, \hyperlink{a:PR}{(PR).(d)} can be satisfied when agreement parameters $\theta_{i,k}$ are sufficiently small, a substantively plausible restriction in this setting given the payoff considerations parameters $\theta_{s,k}$ represent.   To elaborate, let
$\Theta=\{\boldsymbol\theta_{r}\in \mathbb{R}^{|J|}_{--},(\boldsymbol\theta_s)_{s\in \mathcal{S}}\in \mathbb{R}^{K}\mid \delta q_{i_s} \theta_{i_s,k}<-\theta_{r,i_s}\text{ for all $s,k$}\}$. For all strategy profiles $\sigma$ let $x^\sigma\in X$ be the mean of the continuation distribution (in the terminology of \cite{BanksDuggan06}, page 57). For all $s$, all $j\ne i_s$, and all $k$ we have $U_{s,j}(x^\sigma,\theta_{s,k},V^\sigma)>0$ by concavity and $\delta q_{j} \theta_{s'=j,k}<-\theta_{r,j}$, so \hyperlink{a:PR}{(PR).(d)} holds with $\bar{x}=x^\sigma$. We then obtain from Theorem \ref{Th:D}:
\begin{Proposition}\label{Pr:L}
The LB model is nice for almost all $\boldsymbol\theta\in \Theta$. 
\end{Proposition}
\noindent At the cost of extra parameterization, Proposition \ref{Pr:L} is a significant improvement over the result of \cite{Kalandrakis06}.  That model exhibits a severe form of status quo inefficiency (as in \cite{BaronFerejohn89} and \cite{BanksDuggan00}) and yields regularity of \emph{pure} strategy equilibria generically in discount factors or delay costs.  In the present model, status quo inefficiency due to delay costs can be arbitrarily small, mixed proposal strategies that are generally necessary for existence of equilibrium are allowed, but discount factors are restricted to be equal. Re-iterating Caveat~\ref{cav:1}, while it is possible to nest the current model to that of \cite{BanksDuggan06} by setting $\boldsymbol\theta_s=0$ for all $s$, the model thus restricted need not belong in the generic set identified by Proposition \ref{Pr:L}. Furthermore, while there always exists some proposal that is unanimously approved by legislators other than the proposer (by  \hyperlink{a:PR}{(PR).(d)}), the proposer may prefer to pass on an agreement and non-trivial (that is, non-static) delay may occur even with strictly concave $v_j$ in variants \hyperlink{a:LB}{(LB).(a)} and \hyperlink{a:LB}{(LB).(b)} (in contrast to the conclusion in Theorem 4 of \cite{BanksDuggan06}).

\section{Conclusions}
I have established generic determinacy and continuity properties of Markovian equilibria in a broad class of non-cooperative sequential bargaining models.  While I have strived to cover many applications in the literature, I have limited my analysis to models with finite state spaces. As discussed in the introduction, the question of equilibrium determinacy in models with a continuous state space is open and hinges on specification of the appropriate space of models and genericity notion. A related literature on infinite Walrasian economies (as reviewed in, for example, \cite{ShannonZame02}) provides a lead on possible extension of this work in that direction.

\appendix

\setcounter{lemma}{0}
\setcounter{Theorem}{0}
\setcounter{Corollary}{0}
\setcounter{equation}{0}
\renewcommand{\theequation}{\thesection-\arabic{equation}}

\section{Proofs of Main Results}\label{App:Main}

\begin{proof}[\textbf{Proof of Lemma~\ref{Lem:Unique}}]
 Fix $s, k$, and $V$.  If \ref{D:PthetaV} is feasible, then it has a solution as $X_{s,k}$ is compact and $U_{s,j}$ continuous for all $j$ by \hyperlink{a:C2}{(C2)}. For uniqueness, consider three cases (per \hyperlink{a:PR}{(PR).(e)}): \noindent \textbf{Case 1,}  $|X_{s,k}|=1$. Obvious.
 \noindent \textbf{Case 2,} $|\mathcal{C}_{s,k}|=1$. \ref{D:PthetaV} is the same as $P_{s,k,C_{s,k}}(\theta_{s,k},V)$. Fritz-John conditions \eqref{FJ} are necessary for $P_{s,k,C_{s,k}}(\theta_{s,k},V)$. Uniqueness follows from Lemma \ref{Lem:AFJKKT}.
 \noindent \textbf{Case 3,} $D=1$, $\mathcal{J}_{s,k}(x)=\{i_s\}$ for all $x\in X_{s,k}$, and $|X_{s,k}|>1$, $|\mathcal{C}_{s,k}|>1$. By \hyperlink{a:PR}{(PR).(d)} there exists $\bar{x}\in X_{s,k}, \bar{\theta}$ such that $U_{s,C_{s,k}}(\bar{x},\bar{\theta},V)=U_{s,C_{s,k}}(\bar{x},\theta_{s,k},V)>0$ (using $\mathcal{J}_{s,k}(\bar{x})=\{i_s\}$ and  \hyperlink{a:PR}{(PR).(a)}), and therefore for all $C\in \mathcal{C}_{s,k}$, $P_{s,k,C}(\theta_{s,k},V)$ is feasible and has a solution.  For each $C\in \mathcal{C}_{s,k}$, the feasible set of $P_{s,k,C}(\theta_{s,k},V)$, $\{x\in X_{s,k}\mid U_{s,C}(x,\theta_{s,k},V)\geq 0\}$ is an interval.  If not, then it is the union of two disjoint closed sets and therefore $P_{s,k,C}(\theta_{s,k},V)$ admits two distinct $x,x'$ that satisfy necessary conditions for a local maximum \eqref{FJ} for some $\lambda, \lambda'$, respectively, which is impossible by Lemma~\ref{Lem:AFJKKT}. Because all these intervals share a common point $\bar{x}$, the feasible set of \ref{D:PthetaV} is also an interval.  Now suppose there are two distinct points $x,x'$ that solve \ref{D:PthetaV}, hence $U_{s,i_s}(x,\theta_{s,k},V_{i_s})=U_{s,i_s}(x',\theta_{s,k},V_{i_s})$. The interval $[x,x']$ (or $[x',x]$) is a subset of the feasible interval of \ref{D:PthetaV}. By \hyperlink{a:CO}{(CO)} there exists $d_x,d_{x'}\in \{-1,1\}$ such that $D_xU_{s,i_s}(x,\theta_{s,k},V_{i_s})d_x> 0$ and $D_xU_{s,i_s}(x',\theta_{s,k},V_{i_s})d_{x'}>0$. Neither direction $d_x,d_{x'}$ can be pointing to the interior of the feasible interval $[x,x']$ (or $[x',x]$), therefore $d_x,d_{x'}$ have opposite signs.  Since $U_{s,i_s}$ is $C^1$ there is intermediate feasible point $x''$ such that $D_xU_{s,i_s}(x'',\theta_{s,k},V_{i_s})= 0$.  But this is impossible because $U_{s,i_s}(x'',\theta_{s,k},V_{i_s})\leq U_{s,i_s}(x',\theta_{s,k},V_{i_s})$ and then \hyperlink{a:CO}{(CO)} would require the existence of $d_{x''}\in \{-1,1\}$ such that $0=D_xU_{s,i_s}(x'',\theta_{s,k},V_{i_s})d_{x''}> 0$.
\end{proof}

The next few proofs invoke the well known fact (by application of the implicit function theorem under $C^1$ as in the proof of Lemma 1 of \cite{MangasarianFromovitz67}):
\begin{fact}\label{fact}
If the MFCQ holds at feasible point $x$, then for all $\epsilon>0$ there exists $x'\in B_\epsilon(x)$ that is feasible with all inequalities satisfied strictly.
\end{fact}
\begin{proof}[\textbf{Proof of Lemma~\ref{Lem:StarUnique}}]
Fix $s$, $k, U_s$, and $V$.   First we will argue that for all $C\in \mathcal{C}_{s,k}$, \ref{D:PbaruVC} has a unique solution $(x^\ast_{s,k,C},\theta^\ast_{s,k,C})$.  Program  \ref{D:PbaruVC} is feasible by \hyperlink{a:PR}{(PR).(d)}.  Because $X_{s,k}$ is compact and $\theta$ is bounded from below by \hyperlink{a:PR}{(PR).(a)}, a solution exists. Since the MFCQ holds by Lemma~\ref{Lem:ACQSO}, \eqref{FJ} and \eqref{KKT} are necessary at a solution. Uniqueness of the solution of \ref{D:PbaruVC} follows from Lemma \ref{Lem:AFJKKT}.  Define
\begin{align}\label{eq:Usol}
 \mathcal{C}^\ast_{s,k}(U_s,V)=\arg\min_{C\in \mathcal{C}_{s,k}}\theta^\ast_{s,k,C}.
\end{align}
Clearly $\theta^\ast_{s,k}=\theta^\ast_{s,k,C}=\theta^\ast_{s,k,C'}$ for all $C, C'\in \mathcal{C}^\ast_{s,k}(U_s,V)$ and uniqueness of the solution of \ref{D:PbaruV} amounts to $x^\ast_{s,k,C}=x^\ast_{s,k,C'}$ for all  $C,C'\in \mathcal{C}^\ast_{s,k}(U_s,V)$. This is trivial if $|X_{s,k}|=1$ or $|\mathcal{C}_{s,k}|=1$. By \hyperlink{a:PR}{(PR)}.(\textit{e}), the only other possibility is $D=1$, $\mathcal{J}_{s,k}(x)=\{i_s\}$ for all $x\in X_{s,k}$, and $|X_{s,k}|>1$, $|\mathcal{C}_{s,k}|>1$. Since $U_{s,i_s}(x^\ast_{s,k,C},\theta^\ast_{s,k},V_{i_s})=U_{s,i_s}(x^\ast_{s,k,C'},\theta^\ast_{s,k},V_{i_s})=U_s$ (as $\mathcal{J}_{s,k}(x)=\{i_s\}$ for all $x\in X_{s,k}$), $x^\ast_{s,k,C}=x^\ast_{s,k,C'}$  follows by the same argument as in Case 3 of the proof of Lemma~\ref{Lem:Unique}.
Next we argue that if $\theta^\ast_{s,k}=\theta_{s,k}$, then $x^\ast_{s,k}$ solves \ref{D:PthetaV}. If not, and since \ref{D:PthetaV} is feasible in this case, there exists $x\in X_{s,k}, x\ne x^\ast_{s,k}$, and $C\in \mathcal{C}_{s,k}$ such that $U_{s,i_s}(x,\theta_{s,k},V_{i_s})>U_{s,i_s}(x^\ast_{s,k},\theta_{s,k},V_{i_s})\geq U_s$, and $U_{s,C}(x,\theta_{s,k},V_{i_s})\geq 0$. But then $x,\theta_{s,k}$ is feasible in \ref{D:PbaruV}, contradicting uniqueness of its solution. So indeed $x^\ast_{s,k}$ solves \ref{D:PthetaV} if $\theta^\ast_{s,k}=\theta_{s,k}$.  It remains to show that $x^\ast_{s,k}$ is the only feasible point of \ref{D:PthetaV} if $\theta^\ast_{s,k}=\theta_{s,k}$ and $U_{s,i_s}(x^\ast_{s,k},\theta_{s,k},V_{i_s})>U_s$.  For some $C\in \mathcal{C}^\ast_{s,k}(U_s,V)$ we have $(x^\ast_{s,k},\theta_{s,k}, \lambda)$ satisfy \eqref{FJ} and \eqref{KKT} for some $\lambda$ with $\lambda^U_{i_s}= 0$. There must exist $j\in \mathcal{J}_{s,k}(x^\ast_{s,k}), j\ne i_s$, otherwise  \eqref{FJn0} cannot be satisfied. Suppose there is another feasible point $x\ne x^\ast_{s,k}$ of \ref{D:PthetaV}, to get a contradiction. Since $|X_{s,k}|>1$ and $\mathcal{J}_{s,k}(x^\ast_{s,k})\ne \{i_s\}$,  we have $|\mathcal{C}_{s,k}|=1$ by \hyperlink{a:PR}{(PR).(e)}. Then \ref{D:PthetaV} is the same as \ref{D:PthetaVC} with $C=C_{s,k}, \theta=\theta_{s,k}$.  The existence of distinct feasible points for the latter and \hyperlink{a:CO}{(CO)} imply that the MFCQ holds at $x^\ast_{s,k}$ for \ref{D:PthetaVC}.  By Fact~\ref{fact}, for all $\epsilon>0$ there exists $x'\in B_\epsilon(x^\ast_{s,k})$ such that $U_{s,C_{s,k}}(x',\theta_{s,k},V)> 0$ and (for $\epsilon$ small enough) $U_{s,i_s}(x',\theta_{s,k},V_{i_s})>U_s$.  But then $x',\theta_{s,k}$ is another solution of  \ref{D:PbaruV}, a contradiction.
\end{proof}

\begin{proof}[\textbf{Proof of Lemma~\ref{Lem:Connection}}]
Throughout fix $s\in \mathcal{S}$ and $k$ and an equilibrium $\sigma$.  The proof proceeds in a number of Steps:

\textbf{Step 1.} \textit{If $x$ is feasible in $P_{s,k}(V^\sigma)$ and $\mathcal{J}_{s,k}(x)=\{i_s\}$ then for all $\epsilon>0$ there exists $x'\in B_{\epsilon}(x)\cap X_{s,k}$ and $C\in \mathcal{C}_{s,k}$ such that $U_{s,C}(x',\theta_{s,k},V^{\sigma})>0$ or $\emptyset\in \mathcal{C}_{s,k}$.} We need to show the existence of $C$ when $\emptyset\notin\mathcal{C}_{s,k}$. Since $x$ is feasible there exists $C\in \mathcal{C}_{s,k}$ such that $U_{s,C}(x,\theta_{s,k}, V^{\sigma})\geq 0$. By \hyperlink{a:PR}{(PR).(d)} there exists $\bar{x}\in X_{s,k}, \bar{\theta}$ such that $U_{s,C}(\bar{x},\bar{\theta},V^{\sigma}) >0$. By $\mathcal{J}_{s,k}(x)=\{i_s\}$, $U_{s,C}(x,\theta_{s,k}, V^{\sigma})=U_{s,C}(x,\bar{\theta}, V^{\sigma})$. If $\bar{x}=x$ we reach the desired conclusion with $x'=x=\bar{x}$. If $\bar{x}\ne x$, let $\bar{C}=\{j\in C\mid U_{s,j}(x,\bar{\theta}, V^{\sigma}_j)=0\}$. We have $U_{s,\bar{C}}(\bar{x},\bar{\theta}, V^{\sigma})>U_{s,\bar{C}}(x,\bar{\theta}, V^{\sigma})$ and, by \hyperlink{a:CO}{(CO)},  there exists $d$ such that $D_{x}U_{s,\bar{C}}(x,\bar{\theta}, V^{\sigma})d>0$, $D_{x}\bar{G}_{s,k}(x)d>0$, $D_{x}H_{s,k}(x)d=0.$ But then the MFCQ holds at $x$ as $D_xU_{s,\bar{C}}(x,\bar{\theta}, V^{\sigma})=D_xU_{s,\bar{C}}(x,\theta_{s,k}, V^{\sigma})$ by \hyperlink{a:PR}{(PR).(a)}, $\mathcal{J}_{s,k}(x)=\{i_s\}$. Conclusion now follows from Fact~\ref{fact}. 

\textbf{Step 2.}\textit{ $\theta^\ast_{s,k}\geq \theta_{s,k}$.} Assume instead that $ \theta_{s,k}> \theta^\ast_{s,k}$ to get a contradiction.  There exists $C\in \mathcal{C}_{s,k}$ (see \eqref{eq:Usol}) such that $(x^\ast_{s,k},\theta^\ast_{s,k})$ solves $P^\ast_{s,k,C}(U_s^{\sigma},V^\sigma)$.  By the MFCQ (Lemma~\ref{Lem:ACQSO}) and Fact~\ref{fact}, for all $\epsilon>0$ there is $(x',\theta')\in B_\epsilon(x^\ast_{s,k},\theta^\ast_{s,k})$ that is feasible in $P^\ast_{s,k,C}(U_s^{\sigma},V^\sigma)$ with all inequalities satisfied strictly and (for $\epsilon$ small enough) $\theta_{s,k}>\theta'>\theta^\ast_{s,k}$. Then $x'$ is feasible in $P_{s,k,C}(\theta',V^\sigma)$, and by the monotonicity of payoffs in $\theta$ it is also feasible in $P_{s,k,C}(\theta_{s,k},V^\sigma)$ with $U_{s,C}(x',\theta_{s,k},V^{\sigma})\geq U_{s,C}(x',\theta',V^{\sigma})>0$ and $U_{s,i_s}(x',\theta_{s,k},V^\sigma_{i_s})\geq U_{s,i_s}(x',\theta',V^\sigma_{i_s})> U_s^{\sigma}$.  By \ref{eq:VEq}, $x'$ is approved with probability one in $\sigma$ which contradicts $\sigma$ is an equilibrium with proposer surplus $U_s^{\sigma}$. We conclude that $ \theta_{s,k}\leq \theta^\ast_{s,k}$ as we wished to show.

\textbf{Step 3.} \textit{If $x\in Support(\pi_s)\cap X_{s,k}$ and $\alpha^\sigma_{s,k}(\boldsymbol\theta_s,x)>0$ then $U_{s,i_s}(x,\theta_{s,k},V^{\sigma}_{i_s})\geq U_s^{\sigma}$ and if $\mathcal{J}_{s,k}(x)=\{i_s\}$ then $U_{s,i_s}(x,\theta_{s,k},V^{\sigma}_{i_s})= U_s^{\sigma}$.} If $\mathcal{J}_{s,k}(x)\ne \{i_s\}$ then there does not exist $k'\ne k$ such that $x\in X_{s,k'}$ (by \hyperlink{a:PR}{(PR).(b)}), $U_{s,i_s}(x,\theta_{s,k},V^{\sigma}_{i_s})$ is the only possible payoff from approval of proposal $x$ for proposer $i_s$, and $U_{s,i_s}(x,\theta_{s,k},V^{\sigma}_{i_s})\geq U_s^{\sigma}$ is obvious, else $x$ cannot be an equilibrium proposal.  We need to show $U_{s,i_s}(x,\theta_{s,k},V^{\sigma}_{i_s})= U_s^{\sigma}$ when $\mathcal{J}_{s,k}(x)= \{i_s\}$.  We will assume $U_{s,i_s}(x,\theta_{s,k},V^{\sigma}_{i_s})\ne U_s^{\sigma}$ and show a contradiction. First, consider the case $U_{s,i_s}(x,\theta_{s,k},V^{\sigma}_{i_s})> U_s^{\sigma}$.  By Step 1 either $\emptyset\in \mathcal{C}_{s,k}$ or there exists $x'$ arbitrarily close to $x$ and $C\in \mathcal{C}_{s,k}$ that strictly prefer $x'$ so that by \ref{eq:VEq} $x'$ is approved with probability one in $\sigma$ and $U_{s,i_s}(x',\theta_{s,k},V^{\sigma}_{i_s})\approxeq U_{s,i_s}(x,\theta_{s,k},V^{\sigma}_{i_s})>U_s^{\sigma}$.  Then $i_s$ can improve on attained proposer surplus $U_s^{\sigma}$, contradicting $\sigma$ is an equilibrium. The second possibility is $U_{s,i_s}(x,\theta_{s,k},V^{\sigma}_{i_s})< U_s^{\sigma}$, but then for proposal $x$ to be optimal it must be that there exists $k^{\prime}\ne k$ such that $x\in X_{s,k'}$ and $\alpha^\sigma_{s,k^{\prime}}(\boldsymbol\theta_s,x)>0$ and $U_{s,i_s}(x,\theta_{s,k^{\prime}},V^{\sigma}_{i_s})> U_s^{\sigma}$.  But we have already shown that is impossible.  So $U_{s,i_s}(x,\theta_{s,k},V^{\sigma}_{i_s})= U_s^{\sigma}$ as we wished to show.

\sloppy \textbf{Step 4.}  \textit{If $x\in Support(\pi_s)\cap X_{s,k}$ and $\alpha^\sigma_{s,k}(\boldsymbol\theta_s,x)>0$ then $(x,\theta_{s,k})$ solves $P^\ast_{s,k}(U_s^{\sigma},V^{\sigma})$.}
$(x,\theta_{s,k})$ is feasible in $P^\ast_{s,k}(U_s^{\sigma},V^{\sigma})$ by $\alpha^\sigma_{s,k}(\boldsymbol\theta_s,x)>0$, \ref{eq:VEq}, and $U_{s,i_s}(x,\theta_{s,k},V^{\sigma}_{i_s})\geq U_s^{\sigma}$ from Step 3. Therefore it cannot be that $\theta^\ast_{s,k}>\theta_{s,k}$ as that would contradict the optimality of $(x^\ast_{s,k},\theta^\ast_{s,k})$.  But by Step 2 it cannot be $\theta_{s,k}>\theta^\ast_{s,k}$. Thus, $\theta^\ast_{s,k}=\theta_{s,k}$.  Since $P^\ast_{s,k}(U_s^{\sigma},V^{\sigma})$ has a unique solution by Lemma~\ref{Lem:StarUnique}, we have $(x,\theta_{s,k})=(x^\ast_{s,k},\theta^\ast_{s,k})$ as we wished to show.

\sloppy \textbf{Step 5.}  \textit{If $x\in Support(\pi_s)\cap X_{s,k}$ and $\alpha^\sigma_{s,k}(\boldsymbol\theta_s,x)>0$ then $\alpha^\sigma_{s,k}(\boldsymbol\theta_s,x)=\alpha^\sigma_{s}(\boldsymbol\theta_s,x)$ and \eqref{eq:PropIndiff} holds.} If $x\notin X_{s,k'}$ for all $k'\ne k$ then $\alpha^\sigma_{s,k}(\boldsymbol\theta_s,x)=\alpha^\sigma_{s}(\boldsymbol\theta_s,x)$ is obvious.  If there exists $k'\ne k$ such that $x\in X_{s,k'}$ then $\mathcal{J}_{s,k}(x)=\{i_s\}$ by \hyperlink{a:PR}{(PR).(b)} and by Step 3 we have $U_{s,i_s}(x,\theta_{s,k'},V^\sigma_{i_s})=U_s^{\sigma}$ for all $k'$ such that $\alpha^\sigma_{s,k'}(\boldsymbol\theta_s,x)>0$. Then $\alpha^\sigma_{s,k}(\boldsymbol\theta_s,x)=\alpha^\sigma_{s}(\boldsymbol\theta_s,x)$ because $\theta_{s,k}=\theta_{s,k'}$ for all such $k'$. In both cases \eqref{eq:PropIndiff} follows as $x$ is an equilibrium proposal.

The Lemma now follows from Steps 2, 3, 4, and 5.
\end{proof}

\begin{proof}[\textbf{Proof of Lemma~\ref{Lem:pwL}}]
The first part follows from Lemma \ref{Lem:ApwL}. For the second part, first use \eqref{eq:NullVi} to define
\begin{equation*}
\tilde{\mathcal{V}}^0_{s,k}(\boldsymbol p)=
\begin{cases}
 \bigcup_{C\in \mathcal{C}_{s,k}} \tilde{\mathcal{V}}^{i_s}_{s,k,C}(0)&\text{if $[-p_{s,0}]_+= 0$,}\\
\emptyset&\text{otherwise.}
\end{cases}
\end{equation*}
Set $\tilde{\mathcal{V}}^0_{s,k}(\boldsymbol p)$ is closed and null for all $\boldsymbol p$, obviously so if empty or by Lemma~\ref{Lem:ASCS} and the fact that $\mathcal{C}_{s,k}$ is finite when non-empty.  Define
\begin{equation}\label{eq:Vminusi0}
\tilde{E}^0_{s,k}=\{e\in E\mid V\in \tilde{\mathcal{V}}^0_{s,k}(\boldsymbol p)\}\setminus\hat{E}^0_{s,k},
\end{equation}
where $\hat{E}^0_{s,k}=\{e\in E\mid U_{s,C}(x^\ast_{s,k}(e),\theta^\ast_{s,k}(e),V)>0\text{ for some }C\in \mathcal{C}_{s,k}\}$. $\tilde{E}^0_{s,k}$
is closed and null because $\{e\in E\mid V\in \tilde{\mathcal{V}}^0_{s,k}(\boldsymbol p)\}$ is closed (as $\tilde{\mathcal{V}}^0_{s,k}(\boldsymbol p)$ is closed) and null by Fubini's Theorem, and $\hat{E}^0_{s,k}$ is open. We will show that $A^\ast_{s,k}(e)$ is pwL continuous as a single-valued function for all $e\notin \tilde{E}^0_{s,k}$. Fix $e\notin \tilde{E}^0_{s,k}$ and distinguish two cases:
\textbf{Case 1}, \textit{$U_{s,i_s}(x^\ast_{s,k}(e),\theta^\ast_{s,k}(e),V_{i_s})> 0$.} By pwL continuity of $x^\ast_{s,k}(e),\theta^\ast_{s,k}(e),$ and $U_{s,i_s}(\cdot)$ (as the composition of pwL functions), $A^\ast_{s,k}(e)$ is pwL continuous at $e$ as the ratio of pwL functions.
\textbf{Case 2},  \textit{$U_{s,i_s}(x^\ast_{s,k}(e),\theta^\ast_{s,k}(e),V_{i_s})= 0$.} Then $A^\ast_{s,k}(e)=\{1\}$. It suffices to show that there exists $\epsilon>0$ such that $A^\ast_{s,k}(e')=\{1\}$ for all $e'\in B_\epsilon(e)$, that is, $A^\ast_{s,k}$ is locally a constant function. Since $ \tilde{E}^0_{s,k}$ is closed, we can pick $\epsilon>0$ such that $B_{\epsilon}(e)\cap \tilde{E}^0_{s,k}=\emptyset$.
We will distinguish two subcases: \textbf{Subcase 2.a}, \textit{$e \in \hat{E}^0_{s,k}$.} There exists $\hat{C}\in \mathcal{C}_{s,k}$ such that $U_{s,\hat{C}}(x^\ast_{s,k}(e),\theta^\ast_{s,k}(e),V)>0$ so, for small enough $\epsilon>0$, $U_{s,\hat{C}}(x^\ast_{s,k}(e'),\theta^\ast_{s,k}(e'),V')>0$ for all $e'\in B_{\epsilon}(e)$.  But this can only be if $U_{s,i_s}(x^\ast_{s,k}(e'),\theta^\ast_{s,k}(e'),V'_{i_s})=[-p'_{s,0}]_+$ for all $e'\in B_{\epsilon}(e)$, otherwise $x^\ast_{s,k}(e'),\theta^\ast_{s,k}(e')$ do not solve $P^\ast_{s,k}([-p'_{s,0}]_+,V')$. We then indeed have $A^\ast_{s,k}(e')=\{1\}$ for all $e'\in B_{\epsilon}(e)$ by \eqref{eq:VotMix} and $A^\ast_{s,k}(e)$ is pwL as a constant function in this subcase.  \textbf{Subcase 2.b}, $e\notin \hat{E}^0_{s,k}$. We will argue by contradiction. Suppose $A^\ast_{s,k}$ is not locally constant, that is, suppose that for all $n$ there exists $e_n\in B_{\tfrac{1}{n}}(e)$ such that $A^\ast_{s,k}(e_n)\ne \{1\}$.  For large enough $n$ (so that $n \epsilon>1$) we have $e_n\notin \tilde{E}^0_{s,k}$ and in order for $A^\ast_{s,k}(e_n)\ne \{1\}$ per definition \eqref{eq:VotMix}, we must have $$U_{s,i_s}(x^\ast_{s,k}(e_n),\theta^\ast_{s,k}(e_n),V_{i_s,n})> [-p_{s,0,n}]_+\geq 0.$$ Obviously, the sequence $\{e_n\}$ converges to $e$ and $(x^\ast_{s,k}(e_n),\theta^\ast_{s,k}(e_n))\to (x^{\ast}_{s,k}(e),\theta^\ast_{s,k}(e)).$ For each $n$ there also exists $C_n\in \mathcal{C}_{s,k}$ and $\lambda_n$ such that $(x^\ast_{s,k}(e_n),\theta^\ast_{s,k}(e_n))$ solve $P^\ast_{s,k,C_n}([-p_{s,0,n}]_+,V_n)$ and $(x^\ast_{s,k}(e_n),\theta^\ast_{s,k}(e_n),\lambda_n)$ satisfy necessary conditions \eqref{FJ} and \eqref{KKT} of $P^\ast_{s,k,C_n}([-p_{s,0,n}]_+,V_n)$.  Since $\mathcal{C}_{s,k}$ is finite (and going to a further subsequence if necessary) we can assume $C_n= \hat{C}$ for all $n$ and some $\hat{C}\in \mathcal{C}_{s,k}$ and there exists $\hat{\lambda}$ such that $\lambda_n\to \hat{\lambda}$ and $((x^{\ast}_{s,k}(e),\theta^{\ast}_{s,k}(e), \hat{\lambda})$ is a KKT point of $P^\ast_{s,k,\hat{C}}(0,V)$ satisfying \eqref{FJ} and \eqref{KKT} (by \cite{Robinson82}, Corollary 4.3, page 218 -- see also \cite{FiaccoIshizuka90}, condition (5.5) of Theorem 5.4, page 228). We have in that subsequence $U_{s,i_s}(x^\ast_{s,k}(e_n),\theta^\ast_{s,k}(e_n), V_{i_s,n})-[-p_{s,0,n}]_+>0$ for all $n$, that is, $\lambda^U_{i_s,n}=0$ for all $n$ by \eqref{KKT}. As a consequence, $\lambda^U_{i_s,n}\to \hat{\lambda}^U_{i_s}=0$.  To summarize, $(x^\ast_{s,k}(e),\theta^\ast_{s,k}(e), \hat{\lambda})$ is a KKT point of $P^\ast_{s,k,\hat{C}}(0,V)$ with $\hat{\lambda}^U_{i_s}=0$, that is, $V\in \tilde{\mathcal{V}}^{i_s}_{s,k,\hat{C}}(0)$ and $[-p_{s,0}]_+=0$ or $V\in \tilde{\mathcal{V}}^0_{s,k}(\boldsymbol p)$. Since $e\notin \hat{E}^0_{s,k}$, we conclude $e\in \tilde{E}^0_{s,k}$, a contradiction. Indeed, there exists $\epsilon>0$ such that $A^\ast_{s,k}(e')=\{1\}$ for all $e'\in B_\epsilon(e)$ completing the proof of pwL continuity of $A^\ast_{s,k}(e)$ in this case.
\end{proof}

\begin{proof}[\textbf{Proof of Theorem~\ref{Th:D}}]
Follows from Theorem \ref{Th:G}.\end{proof}

\begin{proof}[\textbf{Proof of Lemma~\ref{Lem:IntpwL}}]
By Lemma \ref{Lem:ApwL}, functions $U_{s,j}(x^{0\ast}_{s,k}(V),0,V_j)$, $\theta^{0\ast}_{s,k}(V)$, and $$U_{s,i_s}(x^{0\ast}_{s,k}(V),0,V_{i_s})-U_{s,i_s}(x^{0\ast}_{s,k'}(V),0,V_{i_s}),$$ for all $s, j, k, k'$, are pwL continuous in $V$, so that there exists $\epsilon>0$ and constants $M_{U_{s,j}}, M^k_{s,k},M^{k'}_{s,k}$ for all $k$ and all $k'\ne k$ such that for all $V'\in B_\epsilon(V)$:
\begin{align}
\lvert U_{s,j}(x^{0\ast}_{s,k}(V),0,V_j)-U_{s,j}(x^{0\ast}_{s,k}(V^{\prime}),0,V^{\prime}_j) \rvert\leq & M_{U_{s,j}}||V-V'||,\nonumber\\
|\theta^{0\ast}_{s,k}(V)-\theta^{0\ast}_{s,k}(V^{\prime})|\leq &M^{k}_{s,k}||V-V'||,\nonumber\\
  \max \{\lvert U_{s,i_s}(x^{0\ast}_{s,k}(V),0,V_{i_s})-U_{s,i_s}(x^{0\ast}_{s,k'}(V),0,V_{i_s})-\left(U_{s,i_s}(x^{0\ast}_{s,k}(V'),0,V'_{i_s})\right. &\nonumber\\
\left. -U_{s,i_s}(x^{0\ast}_{s,k'}(V'),0,V_{i_s}')\right)\rvert,\lvert\theta^{0\ast}_{s,k'}(V)-\theta^{0\ast}_{s,k'}(V')\rvert \}\leq &M^{k'}_{s,k}||V-V'||.\nonumber
\end{align}
Combining the above with inequality \eqref{eq:UisDif} of Lemma \ref{Lem:AIntLip} we obtain (for all $V'\in B_\epsilon(V)$): 
\begin{align*}
\lvert\bar{U}^{\ast}_{s,k,j}(V)-\bar{U}^{\ast}_{s,k,j}(V^{\prime})\rvert&\leq \left(M_{U_{s,j}}+M^{k}_{s,k}\bar{B}+\sum_{k'\ne k}M^{k'}_{s,k}\bar{B}\right)||V-V'||.&\nonumber
\end{align*}\end{proof}

\begin{proof}[\textbf{Proof of Theorem~\ref{Th:R}}]
Follows from Theorem \ref{Th:G}.\end{proof}

Before we prove Theorem~\ref{Th:G}, we establish some Lemmas. First, a mild generalization of \citeauthor{Rader73}'s \citeyearpar{Rader73} Lemmas 2 and 3:
\begin{Alemma}\label{Lem:ALusin}
If $F:M\to \mathbb{R}^m$ is pwL continuous and $M$ is a smooth $m$-dimensional submanifold of $\mathbb{R}^{n}$, $m\leq n$, then $F$ satisfies Lusin's condition (N), $\tilde{M}^D$ is null in $M$, and $F(\tilde{M}^D)$, $F(\tilde{M}^S)$ are null in $\mathbb{R}^m$, where $\tilde{M}^D=\{y\in M \mid \text{$F$ is not differentiable at $y$}\}$, $\tilde{M}^S=\{y\in M\setminus \tilde{M}^D \mid \det (DF(y))=0\}$.
\end{Alemma}
\begin{proof}
$M$ is a smooth submanifold, therefore it has (\cite{Lee13}, Proposition 1.19, page 15) a countable base of regular coordinate balls $\{U_a,\phi_a\}_{a\in \mathbb{N}}$ where each $\phi_a:U_a\to \hat{U}_a$ is a smooth diffeomorphism with $\phi_a(U_a)=\hat{U}_a\subseteq \mathbb{R}^{m}$, $\phi_a^{-1}(\hat{U}_a)=U_a\subseteq M$,  $\bigcup_{a\in \mathbb{N}} U_a=M$, and sets $\hat{U}_a, U_a$ are open and bounded.  By Theorem 6.9, \cite{Lee13}, page 128, $Y_a\subseteq U_a$ is null in $U_a$ if and only if $\hat{Y}_a=\phi_a(Y_a)$ is null in $\hat{U}_a$. For all $a$, function $F \circ \phi^{-1}_a:  \hat{U}_a \to \mathbb{R}^{m}$ is pwL continuous as the composition of pwL function $F$ and smooth function $\phi^{-1}_a$.  $F \circ \phi^{-1}_a$ satisfies Lusin's condition (N) and is differentiable everywhere outside a null set $\tilde{\hat{U}}^{D}_a$ by \citeauthor{Rader73}'s \citeyearpar{Rader73}, Lemma 3, page 918.  We show $F$ satisfies Lusin's condition (N). Consider any null set $\tilde{M}\subset M$. Define $\tilde{M}_{a}=U_a\cap \tilde{M}$ and $\hat{\tilde{M}}_{a}=\phi_a(\tilde{M}_{a})$. $\tilde{M}_{a}$ is null in $U_a$, $\hat{\tilde{M}}_{a}$ is null in $\mathbb{R}^m$, and $\bigcup_{a\in \mathbb{N}}  \tilde{M}_{a}=\tilde{M}$.  $F(\tilde{M})=\bigcup_{a\in \mathbb{N}} F \circ \phi^{-1}_{a}(\hat{\tilde{M}}_{a})$ is null as the countable union of null sets.  Next, we have $\tilde{M}^{D}=\bigcup_{a\in \mathbb{N}} \phi^{-1}_a(\tilde{\hat{U}}^{D}_{a})\subset M$ is null as the countable union of null sets and $F(\tilde{M}^D)$ is null by Lusin's condition (N). Finally, let $\tilde{\hat{U}}^{S}_a=\{y\in \hat{U}_a\setminus \tilde{\hat{U}}^{D}_a \mid \det(DF \circ \phi^{-1}_a(y))=0 \}$. By \citeauthor{Sard58}'s \citeyearpar{Sard58} Theorem 1, page 258, $F \circ \phi^{-1}_a(\tilde{\hat{U}}^{S}_a)$ is a null set, so $F(\tilde{M}^S)=\bigcup_{a\in \mathbb{N}} F \circ \phi^{-1}_a(\tilde{\hat{U}}^{S}_{a})$ is a null set as the countable unions of null sets.
\end{proof}

\begin{Alemma}\label{Lem:AE0}
The image of $\tilde{E}^0$ under the equilibrium mapping, $\Phi(\tilde{E}^0)$, is a null set. 
\end{Alemma}
\begin{proof}
We define a finite collection of continuous functions whose domains are an open cover of $E$,  and agree with $\Phi$ up to possible points of multivalued-ness of the latter.  Note that by the arguments of Lemma \ref{Lem:pwL}, $\Phi$ is possibly multivalued due to the possible multivalued-ness of $A^\ast_{s,k}$ when $[-p_{s,0}]_+=0$, $s\in \mathcal{S}$. Define the open subset of $\mathcal{P}_s$ with the restriction that proposer surplus is strictly positive: $\mathcal{P}_{s,+}=\{(p_{s,0},p_{s,1},\ldots,p_{s,K_s})\in\mathcal{P}_s\mid [-p_{s,0}]_+>0\}$.  For any subset $\mathcal{S}'\subseteq \mathcal{S}$ define a function $\Phi_{\mathcal{S}'}$ that restricts proposer surplus to be strictly positive for states $s\in\mathcal{S}'$ and removes the possibly offending correspondence $A^\ast_{s,k}$ for states $s\notin \mathcal{S}'$. Let $\mathcal{P}_{\mathcal{S}'}= \bigtimes_{s\in \mathcal{S}'}\mathcal{P}_{s,+} \times  \bigtimes_{s\in \mathcal{S}\setminus \mathcal{S}'}\mathcal{P}_{s}$ and let the domain of $\Phi_{\mathcal{S}'}$, $E_{\mathcal{S}'}=\mathcal{P}_{\mathcal{S}'}\times \mathcal{V}_{\Theta}\times \mathcal{B}\subseteq E$.  Define $\Phi_{\mathcal{S}'}:E_{\mathcal{S}'}\to \mathbb{R}^{\dim\Theta}$ as the left-hand-side of \eqref{eq:EqMapa} and \eqref{eq:EqMapN} but with 
\begin{align*}
\bar{U}_{s,j}(e)&=\left\{\begin{aligned}
&\sum_{k} [p_{s,k}]_+A^\ast_{s,k}(e)U_{s,j}(x^\ast_{s,k}(e),\theta^\ast_{s,k}(e),V_j)+U^{sq}_{s,j}(e),&s\in \mathcal{S}',\\
&\sum_{k} [p_{s,k}]_+ U_{s,j}(x^\ast_{s,k}(e),\theta^\ast_{s,k}(e),V_j)+U^{sq}_{s,j}(e),&s\in \mathcal{S}\setminus \mathcal{S}',\\
&\sum_{k}\bar{U}^\ast_{s,k,j}(V)+U^{sq}_{s,j}(e),&s\in\mathcal{S}^R.
\end{aligned}\right.
\end{align*}
$A^\ast_{s,k}(e)$ is used as a single-valued function above as $[-p_{s,0}]_+>0$ in the domain of $\Phi_{\mathcal{S}'}$ when $s\in \mathcal{S}'$. A key feature of this construction is that for every $e\in \tilde{E}^0$, the image points in $\Phi(e)$ can also be generated by $\Phi_{\mathcal{S}'}$ for some $\mathcal{S}'$ and $e'\in \tilde{E}^0\cap E_{\mathcal{S}'}$.

\sloppy \textbf{Step 1.} \textit{ For all $e\in \tilde{E}^0$, $\Phi(e)\subseteq \Phi_{\mathcal{S}_e}(\tilde{E}^0\cap E_{\mathcal{S}_e})$ where $\mathcal{S}_e=\{s\in \mathcal{S}\mid [-p_{s,0}]_+>0\}$.}  Fix any $y\in \Phi(e)$. It corresponds to a selection $(a_{s,k})_{s\in \mathcal{S}\setminus \mathcal{S}_e,k}$ where $a_{s,k}\in A^\ast_{s,k}(e), s\in \mathcal{S}\setminus \mathcal{S}_e,k$ (recall $ A^\ast_{s,k}(e)$ is single-valued for $s\in  \mathcal{S}_e$). We need to show there exists $e'\in \tilde{E}^0\cap E_{\mathcal{S}_e}$ such that $y= \Phi_{\mathcal{S}_e}(e')$.  To construct such $e'\in \tilde{E}^0\cap E_{\mathcal{S}_e}$, let $\boldsymbol b'=\boldsymbol b$, $V'=V$, and $p'_{s,k}=p_{s,k},p'_{s,0}=p_{s,0}$ for all $s\in \mathcal{S}_e$. For all $s\in \mathcal{S}\setminus \mathcal{S}_e$, let $p'_{s,k}$ be the unique solution of $[p'_{s,k}]_+=[p_{s,k}]_+a_{s,k}$ if $[p_{s,k}]_+a_{s,k}>0$; let $p'_{s,k}=p_{s,k}$ if $p_{s,k}\leq 0$, and let $p'_{s,k}=0$ if $p_{s,k}>0$ and $a_{s,k}=0$. Set $p'_{s,0}$ as the unique solution to $[p'_{s,0}]_++\sum_k[p'_{s,k}]_+=1$ if $\sum_k[p'_{s,k}]_+<1$ and set $p'_{s,0}=0$ otherwise.  In all these cases $[-p'_{s,k}]_+=[-p_{s,k}]_+$, $[p'_{s,k}]_+=[p_{s,k}]_+a_{s,k}$, and $[p'_{s,0}]_+\geq [p_{s,0}]_+, [-p'_{s,0}]_+= [-p_{s,0}]_+=0$ for all $s\in \mathcal{S}\setminus \mathcal{S}_e$.   We therefore have $x^\ast_{s,k}(e')=x^\ast_{s,k}(e)$ and $\theta^\ast_{s,k}(e')=\theta^\ast_{s,k}(e)$ for all $s\in \mathcal{S},k$ and it is easily verified that for selected $y\in \Phi(e)$ we have $y=\Phi_{\mathcal{S}_e}(e')$ and $e'\in \left(\tilde{E}^0\cap E_{\mathcal{S}_e}\right)$, since membership in $\tilde{E}^0$ is only contingent on the values of $[-p'_{s,0}]_+, s\in \mathcal{S}, V'$ and those are identical in $e, e'$. Since $y$ was arbitrary, we conclude $\Phi(e)\subseteq \Phi_{\mathcal{S}_e}(\tilde{E}^0\cap E_{\mathcal{S}_e})$, as we wished to show.

\sloppy \textbf{Step 2.} \textit{For all $\mathcal{S}'$, $\Phi_{\mathcal{S}'}:E_{\mathcal{S}'}\to \mathbb{R}^{\dim\Theta}$ is pwL continuous.} $A^\ast_{s,k}$ for all $s\in \mathcal{S}', k$ is pwL continuous as a function on $E_{\mathcal{S}'}$ because $[-p_{s,0}]_+>0$. Sums, products, and compositions of pwL continuous functions are pwL, so $\Phi_{\mathcal{S}'}:E_{\mathcal{S}'}\to \mathbb{R}^{\dim\Theta}$ is pwL by Lemmas \ref{Lem:pwL} and \ref{Lem:IntpwL}.

By Step 1, we have 
$\Phi(\tilde{E}^0)\subseteq \bigcup_{\mathcal{S}'} \Phi_{\mathcal{S}'}\left(E_{\mathcal{S}'}\cap \tilde{E}^0\right)$. By Lemma~\ref{Lem:pwL}, $E_{\mathcal{S}'}\cap \tilde{E}^0$ is a null set because $\tilde{E}^0$ is null. By Step 2, the fact that $E_{\mathcal{S}'}$ is open, and Lemma~\ref{Lem:ALusin}, $\Phi_{\mathcal{S}'}$ satisfies Lusin's condition (N) for all $\mathcal{S}'$. Now $\Phi(\tilde{E}^0)$ is a null set because it is contained in $\bigcup_{\mathcal{S}'} \Phi_{\mathcal{S}'}\left(E_{\mathcal{S}'}\cap \tilde{E}^0\right)$ which is null as the finite union of null sets.
\end{proof}

\begin{proof}[\textbf{Proof of Theorem~\ref{Th:G}}]
$\Phi(\tilde{E}^0)$ is a null set by Lemma~\ref{Lem:AE0}. $\Phi\mid_{E\setminus \tilde{E}^0}$ is pwL continuous by Lemmas \ref{Lem:pwL} and \ref{Lem:IntpwL} and because sums, products, and compositions of pwL functions are pwL. $\Phi(\tilde{E}^D)$ and $\Phi(\tilde{E}^S)$ are null by Lemma~\ref{Lem:ALusin}, so $\tilde{\Theta}$ is null. For all $\boldsymbol \theta \notin \tilde{\Theta}$ and all $e\in \Phi^{-1}(\boldsymbol\theta)$, we have $e\notin \tilde{E}^0\cup \tilde{E}^S \cup \tilde{E}^D$ and $D\Phi(e)$ exists with $\det \left(D\Phi(e)\right)\ne 0$. Then $e$ is locally unique by Shannon (1994), Theorem 1, p. 150. By Lemma \ref{Lem:AhatH} (with $\bar{\Theta}=\{\boldsymbol\theta\}$, $t=1$) $\Phi^{-1}(\boldsymbol\theta)$ is compact, hence it is a finite set. Game $\Gamma(\boldsymbol\theta)$ is nice as we wished to show.
\end{proof}

Before I prove Theorem \ref{Th:Exist} I show a Lemma. Define a function $\hat{\Phi}_0:\mathbb{R}^{|\mathcal{S}|+K+2|\mathcal{R}||\mathcal{J}|+Z}\to \mathbb{R}^{|\mathcal{S}|+K+2|\mathcal{R}||\mathcal{J}|+Z}$ as the left-hand-side of:
\begin{subequations}\label{eq:EqMapHat0}
\begin{align}
\left.\begin{aligned}
[p_{s,0}]_++\sum_k [p_{s,k}]_+-1&\\
[p_{s,k}]_+-\tfrac{1}{K_s+1},& \text{ all }k
\end{aligned}
\right\} & \text{ all $s\in \mathcal{S}$,}\\
\left.\begin{aligned}
V_{r,j}
\end{aligned}\right\}&\text{ all }r,j,\\
\left.\begin{aligned}
\sum_{z\geq 0} [b_{r,j,z}]_+-1&\\
V_{r,j}+[b_{r,j,z}]_+-\tfrac{1}{Z_{r,j}+1}&,\text{ all } z> 0
\end{aligned}\right\}&\text{ all }r,j.
\end{align}
\end{subequations}
I introduce a correspondence  $\hat{H}:[0,1]\times \mathbb{R}^{|\mathcal{S}|+K+2|\mathcal{R}||\mathcal{J}|+Z}\times \Theta \rightrightarrows \mathbb{R}^{|\mathcal{S}|+K+2|\mathcal{R}||\mathcal{J}|+Z}$ using \eqref{eq:EqMapHat} and \eqref{eq:EqMapHat0} as $\hat{H}(t,e,\boldsymbol\theta)=t\hat{\Phi}(e;\boldsymbol\theta)+(1-t)\hat{\Phi}_0(e)$. A key result is that $\hat{H}$ is a proper homotopy: 

\begin{Alemma}\label{Lem:AhatH}
For all compact $\bar{\Theta}\subset \Theta$ the set $\{(t,e,\boldsymbol\theta)\in [0,1]\times  \mathbb{R}^{|\mathcal{S}|+K+2|\mathcal{R}||\mathcal{J}|+Z}\times\bar{\Theta}\mid  0\in \hat{H}(t,e,\boldsymbol\theta)\}$ is compact.  
\end{Alemma}

\begin{proof}
Consider sequence $\{(t_n,e_n,\boldsymbol\theta_n)\}\subset  [0,1]\times  \mathbb{R}^{|\mathcal{S}|+K+2|\mathcal{R}||\mathcal{J}|+Z}\times\bar{\Theta}$ such that $0\in \hat{H}(t_n,e_n,\boldsymbol\theta_n)$ for all $n$.  We will show it has a convergent subsequence.  All subsequences in what follows are still indexed by $n$ to reduce notational clutter. First, because $[0,1]$ and $\bar{\Theta}$ are compact we conclude there exists a subsequence such that $t_n,\boldsymbol\theta_n$ converge.  Similarly, since $[p_{s,k,n}]_+,[b_{r,j,z,n}]_+$ are probabilities in $[0,1]$ there is a further subsequence such that $[p_{s,k,n}]_+,[b_{r,j,z,n}]_+$ converge. For all $r,j,n$ along the sequence there exists $z_{r,j,n}$ such that $b_{r,j,z_{r,j,n},n}>0$ so that from the definition of $\hat{H}$ and the sequence for all $n$ there exists a selection from \eqref{eq:US} so that $V_n$ satisfy 
\begin{align*}
V_{r,j,n}=&t_n\left(\theta_{r,j,z_{r,j,n},n}+\bar{w}_j(r,z_{r,j,n},[\boldsymbol b_{r,-j,n}]_+)+\delta_{j}\sum_s\bar{q}_{r,j}(s\mid z_{r,j,n},[\boldsymbol b_{r,-j,n}]_+)\bar{U}_{s,j}(e_n)\right)\\
&+(1-\mathbbm{1}_{\{0\}}(z_{r,j,n}))(1-t_n)([b_{r,j,z_{r,j,n},n}]_+-\tfrac{1}{Z_{r,j}+1}), \text{ all }r,j.
\end{align*}
Since $t_n\in [0,1]$ and expected per period payoffs are bounded (by \hyperlink{a:C2}{(C2)}, the compactness of $X_{s,k}$ and $\bar{\Theta}$, and \hyperlink{a:RA}{(RA)}.(c), and boundedness of $w_j$), we conclude that there exists $\bar{B}_{V}>0$ such that $V_{r,j,n}\in [-\bar{B}_{V},\bar{B}_{V}]$ for all $r,j,n$.  As a result, there exists a further subsequence such that $V_n$ converge.  Finally, because $V_n$ is bounded, the negative parts of $\boldsymbol p, \boldsymbol b$, $[-p_{s,k,n}]_+,[-b_{r,j,z,n}]_+$ also converge, so that $\boldsymbol p_n, \boldsymbol b_n$, hence $e_n$, converge.  Since initial sequence was arbitrary, the set $\{(t,e,\boldsymbol\theta)\in [0,1]\times E\times\bar{\Theta}\mid  0\in \hat{H}(t,e,\boldsymbol\theta)\}$ is indeed compact.\end{proof}

\begin{proof}[\textbf{Proof of Theorem~\ref{Th:Exist}}]
Fix arbitrary $\boldsymbol\theta\in \Theta$. By Lemma~\ref{Lem:AhatH}, there exists a bounded open set $\mathcal{E}\subset \mathbb{R}^{|\mathcal{S}|+K+2|\mathcal{R}||\mathcal{J}|+Z}$ such that $\{e \in \mathbb{R}^{|\mathcal{S}|+K+2|\mathcal{R}||\mathcal{J}|+Z}\mid  0\in \hat{H}(t,e,\boldsymbol\theta)\text{ for some }t\in [0,1]\}\subset \mathcal{E}$. The restriction of $\hat{\Phi}$ on $\bar{\mathcal{E}}$, $\hat{\Phi}\mid_{\bar{\mathcal{E}}}$, is a finite dimensional vector field. In particular, $\hat{\Phi}(e;\boldsymbol\theta)=e-\left(e-\hat{\Phi}(e;\boldsymbol\theta)\right)$ and $e-\hat{\Phi}(e;\boldsymbol\theta)$ restricted on $\bar{\mathcal{E}}$ is an upper-semi-continuous, compact correspondence.  We have by the definition of $\mathcal{E}$ that $0\notin \hat{H}(t,\partial \mathcal{E},\boldsymbol\theta)$ for all $t\in [0,1]$.  Since $\hat{\Phi}$ is also convex-valued, by Proposition 2 of \cite{CellinaLasota69} (pages 438-439), we conclude $\deg(0,\hat{\Phi}\mid_{\bar{\mathcal{E}}},\mathcal{E})=\deg(0,\hat{\Phi}_0\mid_{\bar{\mathcal{E}}},\mathcal{E})$. Function $\hat{\Phi}_0$ has a unique solution $e_0=(\hat{\boldsymbol p},0,\hat{\boldsymbol b})$ (where $\hat{p}_s>0$ uniquely solves $[\hat{p}_s]_+=\tfrac{1}{K_s+1}$ for all $s\in \mathcal{S}$ and $\hat{b}_{r,j}$ uniquely solvoes $[\hat{b}_{r,j}]_+=\tfrac{1}{Z_{r,j}+1}$ for all $r, j$) and its Jacobian at that solution (respecting the order of coordinates stipulated in footnote \ref{foot:order}) is lower block triangular and each diagonal block is upper-triangular so that $\det D_e\hat{\Phi}_0(e_0)=\prod_{s\in \mathcal{S}}\left([\hat{p}_s]'_+\right)^{K_s+1}\prod_{r,j}\left([\hat{b}_r]'_+\right)^{Z_{r,j}+1}>0$. We conclude $\deg(0,\hat{\Phi}\mid_{\bar{\mathcal{E}}},\mathcal{E})=+1$.  There exists $e^\ast$ such that $0\in \hat{\Phi}(e^\ast;\boldsymbol\theta)\Leftrightarrow \boldsymbol\theta\in \Phi(e^\ast)$ (by Proposition 5 of \cite{CellinaLasota69}, page 439), that is, an equilibrium exists for all $\boldsymbol\theta$.  Next, fix arbitrary $\boldsymbol\theta\notin \tilde{\Theta}$.  By Theorem \ref{Th:G} there is a finite set of equilibria $e_\ell, \ell=1,\dots,|\Phi^{-1}(\boldsymbol\theta)|$. Because the multi-valuedness set $\tilde{E}^0$ is closed, there exist pairwise disjoint open sets $\mathcal{E}_\ell\subset \mathcal{E}$ for each $\ell$ such that $e_\ell\in \mathcal{E}_\ell$ and $\mathcal{E}_\ell\cap \tilde{E}^0=\emptyset$.  By Proposition 3 of \cite{CellinaLasota69}, page 439, we have $\deg(0,\hat{\Phi}\mid_{\bar{\mathcal{E}}},\mathcal{E})=\sum_{\ell=1}^{|\Phi^{-1}(\boldsymbol\theta)|}\deg(0,\hat{\Phi}\mid_{\bar{\mathcal{E}}},\mathcal{E}_\ell)$. By Theorem \ref{Th:G} and because $\hat{\Phi}$ is a single-valued function on $\mathcal{E}_\ell$, we have $\deg(0,\hat{\Phi}\mid_{\bar{\mathcal{E}}},\mathcal{E}_\ell)=\sgn \det D_e\hat{\Phi}(e_\ell;\boldsymbol\theta)$, by Theorem 9, page 158, of \cite{Shannon94}. 
Thus, $|\Phi^{-1}(\boldsymbol\theta)|$ is odd.  It is straightforward that if distinct $e,e'\in \Phi^{-1}(\boldsymbol\theta), \boldsymbol\theta\notin \tilde{\Theta},$ then they are not equivalent (if they were, then $V=V'$, $\boldsymbol b=\boldsymbol b'$, and there exists $s\in \mathcal{S}, k$ with $[p_{s,k}]_+\ne [p'_{s,k}]_+$. But $A^\ast_{s,k}(e),A^\ast_{s,k}(e')$ are single-valued for all $s,k$ as $e,e'\notin \tilde{E}^0$, so equivalence would then entail $\sum_{k':x^\ast_{s,k}(e)=x^\ast_{s,k'}(e)}[p_{s,k}]_+=\sum_{k':x^\ast_{s,k}(e')=x^\ast_{s,k'}(e')}[p'_{s,k}]_+$ and $\theta_{s,k}=\theta_{s,k'}$ for all $k'$ in that summation class. But in that case there exists a continuum of solutions which is impossible). $|\Phi^{-1}(\boldsymbol\theta)|=1$ if the additional sign condition $\sgn \det D_e\hat{\Phi}(e_\ell;\boldsymbol\theta)=+1$ for all $\ell$ holds.
\end{proof} 

\begin{proof}[\textbf{Proof of Theorem~\ref{Th:CS0}}]
$\hat{\Phi}$ is a continuous function in a neighborhood of $(e_0,\boldsymbol\theta_0,\boldsymbol \eta_0)$, and result follows from Theorem \ref{Th:G} and Theorem 2, page 76, of  \cite{HurwiczRichter03}.
\end{proof} 

\begin{proof}[\textbf{Proof of Lemma \ref{Lem:C1}}] Define (using \eqref{eq:Vscs})
$$
 \tilde{E}^1_{s,k}= \bigcup_{\boldsymbol p\in \mathcal{P}}\left(\{\boldsymbol p\}\times \left(\bigcup_{C\in \mathcal{C}_{s,k}} \tilde{\mathcal{V}}^1_{s,k,C}([-p_{s,0}]_+)\right)\times \mathcal{B}\right), s\in \mathcal{S}, k.
$$
Clearly, $\tilde{E}^0_{s,k}\subseteq \tilde{E}^1_{s,k}$ (compare \eqref{eq:Vscs} and \eqref{eq:Vminusi0}). $\tilde{E}^1_{s,k}$ is closed and null by Fubini's Theorem and Lemma \ref{Lem:AC1}. So for all $e\notin \tilde{E}^1_{s,k}$, and all $C\in \mathcal{C}_{s,k}$, the solution of $P^\ast_{s,k,C}([-p_{s,0}]_+,V)$ is  $C^1$ at $(e,\boldsymbol\eta_0)$.  Furthermore, for all optimal $C\in \mathcal{C}_{s,k}$ (as in \eqref{eq:Usol}) and all $j\in C_{s,k}\setminus C$ we have $U_{s,j}(x^{\ast\boldsymbol\eta}_{s,k}(e),\theta^{\ast\boldsymbol\eta}_{s,k}(e),V_j)\ne 0$ by the last conclusion of Lemma~\ref{Lem:AC1}, so that there is $\epsilon>0$ such that set $\mathcal{C}^\ast_{s,k}([-p_{s,0}]_+,V)$ of \eqref{eq:Usol} is constant for all $(e',\boldsymbol\eta')\in B_{\epsilon}(e,\boldsymbol\eta_0)$, and $x^{\ast\boldsymbol\eta}_{s,k},\theta^{\ast\boldsymbol\eta}_{s,k}$ are $C^1$ at $(e,\boldsymbol\eta_0)$ for all $e\notin \tilde{E}^1_{s,k}$.

Also define $\tilde{\mathcal{V}}^1_{s,k}= \bigcup_{C\in \mathcal{C}_{s,k}} \tilde{\mathcal{V}}^1_{s,k,C}(0)$ for all $s\in\mathcal{S}^R$ and all $k$. By the same arguments, $x^{0\ast\boldsymbol\eta}_{s,k}(V)$ and $\theta^{0\ast\boldsymbol\eta}_{s,k}(V)$ are $C^1$ at $(V,\boldsymbol\eta_0)$ for all $V\notin \tilde{\mathcal{V}}^1_{s,k}$. We will show that $\bar{U}^{\ast\boldsymbol\eta}_{s,k,j}$ is also $C^1$ at $(V,\boldsymbol\eta_0)$ with $V\notin \tilde{\mathcal{V}}^1_{s,k}$. We first re-write that function as an iterated integral
 \begin{align*}
\bar{U}^{\ast\boldsymbol\eta}_{s,k,j}(V)=&\int^{+\infty}_{\theta^{0\ast\boldsymbol\eta}_{s,k}(V)}U^{\boldsymbol\eta}_{s,j}(x^{0\ast\boldsymbol\eta}_{s,k}(V),\theta_{s,k},V_j)\left(...\int^{\theta^{k'\boldsymbol\eta}_{s,k}(V,\theta_{s,k})}_{-\infty}... f_s(\boldsymbol\theta_s)...d\theta_{s,k'}...\right)d\theta_{s,k}.
\end{align*}
Observe that for all $k'\ne k$, we have $\theta^{k'\boldsymbol\eta}_{s,k}(V,\theta_{s,k})$ takes one of two forms
\begin{align*}
\theta^{k'\boldsymbol\eta}_{s,k}(V,\theta_{s,k})=\left\{
\begin{aligned}
&U^{\ast\boldsymbol\eta}_{s,i_s}(x^{0\ast\boldsymbol\eta}_{s,k}(V),0,V_{i_s})-U^{\boldsymbol\eta}_{s,i_s}(x^{0\ast\boldsymbol\eta}_{s,k'}(V),0,V_{i_s})+\theta_{s,k}\\
&\theta^{0\ast\boldsymbol\eta}_{s,k'}(V)
\end{aligned}
\right., k'\ne k.
\end{align*}
As a result $\theta^{k'\boldsymbol\eta}_{s,k}(V,\theta_{s,k})$ is continuously differentiable at $V,\boldsymbol\eta_0$ for all but a unique $\theta_{s,k}$ at which the two possible incarnations of $\theta^{k'\boldsymbol\eta}_{s,k}(V,\theta_{s,k})$ are equal.  Then, the integrand of the outer integral in the iterated integral form of $\bar{U}^{\ast\boldsymbol\eta}_{s,k,j}(V)$ is differentiable at $V,\boldsymbol\eta_0$ for all but at most $K_s-1$ values of $\theta_{s,k}$.  By the Lebesgue Dominated Convergence Theorem and repeated application of Leibniz's rule of differentiation we evaluate the derivative with respect to $V,\boldsymbol\eta$ at $V,\boldsymbol\eta_0$ as
\begin{align*}
&D_{V,\boldsymbol\eta}\bar{U}^{\ast\boldsymbol\eta_0}_{s,k,j}(V)=\int^{+\infty}_{\theta^{0\ast\boldsymbol\eta_0}_{s,k}(V)}\left(\begin{aligned}U^{\boldsymbol\eta_0}_{s,j}(x^{0\ast\boldsymbol\eta_0}_{s,k}(V),\theta_{s,k},V_j)\sum_{k'\ne k}D_{V,\boldsymbol\eta}\theta^{k'\boldsymbol\eta_0}_{s,k}(V,\theta_{s,k})\times\\
\left(...\int_{-\infty}^{\theta^{k''\boldsymbol\eta_0}_{s,k}(V,\theta_{s,k})}...f_s(\boldsymbol\theta_{s,-k'},\theta^{k'\boldsymbol\eta_0}_{s,k}(V,\theta_{s,k}))...d\theta_{s,k''}...\right)\end{aligned}\right)d\theta_{s,k}+\\
&\int^{+\infty}_{\theta^{0\ast\boldsymbol\eta_0}_{s,k}(V)}D_{V,\boldsymbol\eta}U^{\boldsymbol\eta_0}_{s,j}(x^{0\ast\boldsymbol\eta_0}_{s,k}(V),\theta_{s,k},V_j)\left(...\int^{\theta^{k'\boldsymbol\eta_0}_{s,k}(V,\theta_{s,k})}_{-\infty}... f_s(\boldsymbol\theta_s)...d\theta_{s,k'}...\right)d\theta_{s,k}-\\
&U_{s,j}(x^{0\ast\boldsymbol\eta_0}_{s,k}(V),\theta^{0\ast\boldsymbol\eta_0}_{s,k}(V),V_j)\left(...\int_{-\infty}^{\theta^{k'\boldsymbol\eta_0}_{s,k}(V,\theta^{0\ast\boldsymbol\eta_0}_{s,k}(V))}... f_s(\boldsymbol\theta_{s,-k},\theta^{0\ast\boldsymbol\eta_0}_{s,k}(V))...d\theta_{s,k'}...\right) D_{V,\boldsymbol\eta}\theta^{0\ast\boldsymbol\eta_0}_{s,k}(V) 
\end{align*}
which is continuous at $V,\boldsymbol\eta_0$ concluding the proof.
\end{proof}

\begin{proof}[\textbf{Proof of Theorem \ref{Th:CS1}}]
Define set $\tilde{E}^{1}$ as
\begin{equation*}\label{eq:E1}
\tilde{E}^{1}=\left(\bigcup_{s\in \mathcal{S},k} \tilde{E}^{1}_{s,k}\right)\bigcup \left(\mathcal{P}\times \left(\bigcup_{s\in\mathcal{S}^R,k} \tilde{\mathcal{V}}^{1}_{s,k}\right)\times\mathcal{B}\right).
\end{equation*}
By Lemma~\ref{Lem:C1} and Fubini's Theorem, $\tilde{E}^{1}$ is closed and null. By construction (see Lemma~\ref{Lem:C1}) $\tilde{E}^0\subseteq \tilde{E}^{1}$ and $A^\ast_{s,k}$ is a $C^1$ single-valued function outside $\tilde{E}^{1}$ (as either the ratio of $C^1$ functions or a locally constant function in Case 2 of the proof of Lemma \ref{Lem:pwL}).  It follows that $\Phi$ is $C^1$ as a single-valued function outside $\tilde{E}^{1}$ as the sum, product, and composition of $C^1$ functions (by Lemma~\ref{Lem:C1}). Define $\tilde{\tilde{\Theta}}=\Phi(\tilde{E}^{1}\setminus \tilde{E}^0;\boldsymbol\eta_0)\cup\tilde{\Theta},$ which is clearly a superset of $\tilde{\Theta}$.  As argued for Theorem~\ref{Th:G}, the restriction of $\Phi$ on $E\ \setminus \tilde{E}^0$ satisfies Lusin's condition (N) as a pwL function, so we have $\Phi(\tilde{E}^{1}\setminus \tilde{E}^0;\boldsymbol\eta_0)$ and, as a consequence, $\tilde{\tilde{\Theta}}$ are both null sets. We will argue that $\tilde{\tilde{\Theta}}$ is a closed set.  Consider any convergent sequence $\{\boldsymbol\theta_n\}\subseteq \tilde{\tilde{\Theta}}, \theta_n \to \boldsymbol\theta^\ast$. We need to show that $\boldsymbol\theta^\ast\in \tilde{\tilde{\Theta}}$.  Because $\tilde{E}^D\subseteq \tilde{E}^{1}$, for all $n$ there is $e_n\in \tilde{E}^S\cup \tilde{E}^1$ such that $\boldsymbol\theta_n\in \Phi(e_n;\boldsymbol\eta_0)\Leftrightarrow 0\in \hat{\Phi}(e_n;\boldsymbol\theta_n,\boldsymbol\eta_0)$. By Lemma \ref{Lem:AhatH}, there is a subsequence (still indexed by $n$) and $e^\ast$ such that $e_n\to e^\ast$.  By upper-semicontinuity of $\hat{\Phi}$ we conclude $0\in \hat{\Phi}(e^\ast;\boldsymbol\theta^\ast,\boldsymbol\eta_0)$. It now suffices to show that $e^\ast\in  \tilde{E}^S\cup \tilde{E}^1$. If not, then $\hat{\Phi}$ is continuously differentiable at $e^\ast$ with a non-singular derivative $D_e\hat{\Phi}(e^\ast;\boldsymbol\theta^\ast,\boldsymbol\eta_0)$, which are both open properties and there exists $\bar{n}$ such that $\hat{\Phi}$ is continuously differentiable at $e_n,\boldsymbol\theta_n,\boldsymbol\eta_0$ and $D_e\hat{\Phi}(e_n;\boldsymbol\theta_n,\boldsymbol\eta_0)$ is non-singular for all $n>\bar{n}$, contradicting $e_n\in \tilde{E}^S\cup \tilde{E}^1$. We conclude that $\boldsymbol\theta^\ast \in \tilde{\tilde{\Theta}}$ as we wished to show. For all $\boldsymbol\theta_0\notin \tilde{\tilde{\Theta}}$ and any $e_0$ such that $0\in \hat{\Phi}(e_0; \boldsymbol\theta_0,\boldsymbol\eta_0)$ we have $e_0\notin  \tilde{E}^S\cup \tilde{E}^{1}$ and $\hat{\Phi}$ is $C^1$ at $e_0,\boldsymbol\theta_0,\boldsymbol\eta_0$ and $D_e\hat{\Phi}(e_0;\boldsymbol\theta_0,\boldsymbol\eta_0)$ is non-singular.  The second part of the Theorem is the classic Implicit Function Theorem.
\end{proof}

\section{Auxiliary Results}\label{App:Auxiliary}
I start with some notation and definitions.  First, for all $s,k,$ and $C\subseteq C_{s,k}$, I introduce auxiliary programs for \ref{D:PthetaV} and \ref{D:PbaruV}, respectively,
 \begin{align}
&\max_{x} \{U_{s,i_s}(x,\theta,V_{i_s})\mid U_{s,C}(x,\theta,V)\geq 0, G_{s,k}(x)\geq 0, H_{s,k}(x)= 0\}, \label{D:PthetaVC}\tag*{$P_{s,k,C}(\theta,V)$}\\
&\max_{x,\theta} \{-\theta \mid U_{s,i_s}(x,\theta,V_{i_s})\geq U_s, U_{s,C}(x,\theta,V)\geq 0, G_{s,k}(x)\geq 0, H_{s,k}(x)= 0\}.\label{D:PbaruVC}\tag*{$P^{\ast}_{s,k,C}(U_s,V)$}
\end{align}
In the special case $\mathcal{C}_{s,k}$ is singleton \ref{D:PthetaV} coincides with $P_{s,k,C_{s,k}}(\theta_{s,k},V)$ and \ref{D:PbaruV} with $P^\ast_{s,k,C_{s,k}}(U_s,V)$. Scalar $\theta$ is explicitly added as an input of \ref{D:PthetaVC} in order to unify notation in solution conditions between these auxiliary programs where $\theta$ is either an exogenous input or an endogenous variable. I recall necessary (and I will show also sufficient) conditions for solutions to these programs.  For program  \ref{D:PthetaVC} which need not satisfy a constraint qualification, I rely on necessary conditions of the Fritz-John variety. Let $\lambda=(\lambda^{U},\lambda^{G},\lambda^{H})$ be multiplier variable vectors of conforming dimension and define
\begin{align}\label{Lagrange}
L_{s,k,C}(x,\theta,\lambda,V)=\lambda^{U\top} U_{s,C\cup\{i_s\}}(x,\theta,V)+ \lambda^{G\top} G_{s,k}(x)+ \lambda^{H\top} H_{s,k}(x),
\end{align}
\noindent to be the generalized (allowing for a multiplier on the objective function) Lagrangean of \ref{D:PthetaVC}.  The necessary Fritz-John conditions are\footnote{The Fritz-John necessary conditions require $(\lambda^{U\top}\text{ } \lambda^{G\top}\text{ } \lambda^{H\top})\ne 0$ instead of  \eqref{FJn0} (\cite{MangasarianFromovitz67}).  Because of \hyperlink{a:LI}{(LI)}, the two formulations are equivalent in this setup.}
\begin{subequations}\label{FJ}
\begin{align}
D_{x}L_{s,k,C}(x,\theta,\lambda,V)&=0,\label{FJx}\\
D_{\theta}L_{s,k,C}(x,\theta,\lambda,V)&=1,\label{FJn0}\\
U_{s,C}(x,\theta,V)\geq 0, \lambda^{U}\geq 0,\lambda^{U\top}_{C}U_{s,C}(x,\theta,V)&=0,  \label{FJU}\\
G_{s,k}(x)\geq 0, \lambda^{G}\geq 0,\lambda^{G\top}G_{s,k}(x)&=0,  \label{FJG}\\
H_{s,k}(x)&=0. \label{FJH}
\end{align}
\end{subequations}
Building on the above notation, the Lagrangean of \ref{D:PbaruVC} can be written as
\begin{align*}
L^\ast_{s,k,C}(x,\theta,\lambda,V,U_s)=-\theta- \lambda^U_{i_s}U_s+L_{s,k,C}(x,\theta,\lambda,V),
\end{align*} 
and the KKT conditions are equivalent to \eqref{FJ} and:
\begin{align}
U_{s,i_s}(x,\theta,V_{i_s})\geq U_s, \lambda^U_{i_s}(U_{s,i_s}(x,\theta,V_{i_s})-U_s)&=0.\label{KKT}
\end{align}

We first show that the Fritz-John conditions \eqref{FJ} of \ref{D:PthetaVC} or the KKT conditions \eqref{FJ} and \eqref{KKT} of \ref{D:PbaruVC} have at most one solution.
\begin{Alemma}\label{Lem:AFJKKT}
Fix arbitrary $s,k,C\subseteq C_{s,k}$. For all $\theta,V$, there is at most one $x$ that satisfies \eqref{FJ} for some $\lambda$. For all $U_s,V$, there is at most one $(x,\theta)$ that satisfies \eqref{FJ} and \eqref{KKT} for some $\lambda$.
\end{Alemma}
\begin{proof}
Throughout fix  $s,k,C\subseteq C_{s,k}$.  For the first part also fix $\theta,V$. We will show that there cannot exist $x,\lambda$ and $x',\lambda'$ with $x\ne x'$ that both satisfy \eqref{FJ}.  Assume the existence of such $x,\lambda$ and $x',\lambda'$ to get a contradiction. Without loss of generality, assume $U_{s,i_s}(x',\theta,V_{i_s})\geq U_{s,i_s}(x,\theta,V_{i_s})$. Let $C_0=\{i_s\}\cup \{j\in C\mid U_{s,j}(x,\theta,V_j)=0\}$. Since $U_{s,C}(x',\theta,V)\geq 0$ by \eqref{FJU}, we have $U_{s,C_0}(x',\theta,V_j)\geq U_{s,C_0}(x,\theta,V_j)$. Then, by \hyperlink{a:CO}{(CO)}, there exists $d\ne 0$ such that $D_xU_{s,C_0}(x,\theta,V)  d>0$, $D_x \bar{G}_{s,k}(x)  d> 0$, and  $D_x H_{s,k}(x)  d= 0$.  But $\lambda$ satisfying \eqref{FJx} and \eqref{FJn0} and the existence of above $d$ are contradicted by Motzkin's Theorem of the alternative (see \cite{MangasarianFromovitz67}).  For the second part, fix $U_s,V$ and proceed analogously. Suppose there are two KKT points $(x,\theta,\lambda)$ and $(x',\theta',\lambda')$ with $(x,\theta)\ne (x',\theta')$ to obtain a contradiction. Assume without loss of generality that $\theta\geq \theta'$. First, we argue $x\ne x'$.  If $x=x'$, then $\theta>\theta'$ and $\lambda^U_j=0$ for all $j\in \mathcal{J}_{s,k}(x)\cap\left(C\cup\{i_s\}\right)$, because $U_{s,j}(x,\theta,V_j)>U_{s,j}(x,\theta',V_j)=U_{s,j}(x',\theta',V_j)\geq \mathbbm{1}_{\{i_s\}}(j)U_s$ (by \hyperlink{a:PR}{(PR)}.(\textit{a}) and \eqref{FJU}, \eqref{KKT}).  But that is impossible as such $x,\theta,\lambda$ cannot satisfy \eqref{FJn0}.  So $x\ne x'$ and (also by \hyperlink{a:PR}{(PR)}.(\textit{a})) $(x',\theta)$ is also feasible as $U_{s,C\cup \{i_s\}}(x',\theta,V)\geq U_{s,C\cup \{i_s\}}(x',\theta',V)$.  Let $C_0=\{j\in C\cup\{i_s\}:U_{s,j}(x,\theta,V_j)=\mathbbm{1}_{\{i_s\}}(j)U_s\}$, which must be non-empty by \eqref{FJn0}. Then $(x',\theta)$ feasible implies $U_{s,C_0}(x',\theta,V)\geq U_{s,C_0}(x,\theta,V)$. By \hyperlink{a:CO}{(CO)}, there exists $d$ such that $D_{x}U_{s,C_0}(x,\theta,V) d> 0$, $D_{x} \bar{G}_{s,k}(x) d> 0$, $ D_{x} H_{s,k}(x) d=0$. Once more the existence of such $d$ is contradicted by \eqref{FJx} and  \eqref{FJn0} and Motzkin's Theorem.
\end{proof}

For $FJ$-point $(x,\lambda)$ of \ref{D:PthetaVC} define the set of 
\emph{critical directions}
\begin{align}\label{eq:critical}
\mathcal{D}_{s,k,C}=\left\{d\in \mathbb{R}^D \middle\vert \begin{aligned}d\ne 0, D_xU_{s,j}(x,\theta,V_j)d=0, j\in C\text{ s.t. }\lambda^U_j>0,\\D_xG_{s,k,\ell}(x)d=0, \ell\text{ s.t. }\lambda^G_\ell>0,D_xH_{s,k}(x)d=0\end{aligned}\right\},
\end{align}
and the corresponding set for a KKT point $(x,\theta,\lambda)$ of \ref{D:PbaruVC}
\begin{align}\label{eq:ucritical}
\mathcal{D}^\ast_{s,k,C}=\left\{d\in \mathbb{R}^{D+1}\middle\vert \begin{aligned}&d\ne 0,D_{x,\theta}U_{s,j}(x,\theta,V_j)d=0, j\in C\cup\{i_s\}\text{ s.t. }\lambda^U_j>0,\\&D_{x,\theta}G_{s,k,\ell}(x)d=0, \ell\text{ s.t. }\lambda^G_\ell>0,D_{x,\theta}H_{s,k}(x)d=0\end{aligned}\right\}.
\end{align}
Further highlighting the connection between programs \ref{D:PthetaVC} and \ref{D:PbaruVC} we have:
\begin{Alemma}\label{Lem:ACrit}
For all $s,k,C\subseteq  C_{s,k}$, let $(x,\theta,\lambda)$ satisfy \eqref{FJ} for some $V$.  Then $d=(d^\top_x,d_\theta)^\top\in \mathcal{D}^\ast_{s,k,C}$ if and only if $d_\theta=0$ and $d_x\in  \mathcal{D}_{s,k,C}$.
\end{Alemma}
\begin{proof}
If $(d^\top_x,d_\theta)^\top\in \mathcal{D}^\ast_{s,k,C}$, then \eqref{FJx} and \eqref{FJn0} imply $d_\theta=0$ (a critical direction nullifies the gradient of the objective of \ref{D:PbaruVC}). $d_x\in  \mathcal{D}_{s,k,C}$ follows as conditions of \eqref{eq:critical} are a subset of those in \eqref{eq:ucritical} when $d_\theta=0$.  For the other direction, assume $d_x\in  \mathcal{D}_{s,k,C}$.  By \eqref{FJx} we have $D_{x}U_{s,i_s}(x,\theta,V_{i_s})d_x=0$ if $\lambda^U_{i_s}>0$. Then $(d^\top_x,0)^\top\in \mathcal{D}^\ast_{s,k,C}$ as it satisfies all conditions in \eqref{eq:ucritical}.
\end{proof}

We next show:
\begin{Alemma}\label{Lem:ACQSO}
For all $s,k,C\subseteq C_{s,k},U_s,V$, \ref{D:PbaruVC} satisfies the MFCQ and the GSSOSC. 
\end{Alemma}
\begin{proof}
Fix arbitrary $s,k,C\subseteq C_{s,k},U_s,V$. We first show that the MFCQ holds for \ref{D:PbaruVC}. Fix any feasible $x,\theta$.  The equality constraint gradients $D_{x,\theta} H_{s,k}(x)$ are linearly independent by \hyperlink{a:LI}{(LI)}. Define the set of players with binding constraints $\bar{C}=\{j\in C\cup \{i_s\}\mid U_{s,j}(x,\theta,V_j)=\mathbbm{1}_{\{i_s\}}(j)U_s\}$. We need to show that there exists direction $d^\top=(d^\top_x,d_\theta)$ such that $D_{x,\theta} U_{s,\bar{C}}(x,\theta,V) d> 0$, $D_{x,\theta} \bar{G}_{s,k}(x) d> 0$, $ D_{x,\theta} H_{s,k}(x) d=0$. Let $C_0=\bar{C}\setminus \mathcal{J}_{s,k}(x)$ and $C_+=\bar{C}\cap \mathcal{J}_{s,k}(x)$. If $C_0$ is not empty, by \hyperlink{a:PR}{(PR).(a), (d)} there exists $\bar{x},\bar{\theta}$ such that $U_{s,C_0}(\bar{x},\bar{\theta},V)=U_{s,C_0}(\bar{x},\theta,V)>0=U_{s,C_0}(x,\theta,V)$. By \hyperlink{a:CO}{(CO)} we conclude the existence of $d_x$ such that $D_x U_{s,C_0}(x,\theta,V_j) d_x>0$, and $D_x \bar{G}_{s,k}(x) d_x> 0$, $ D_x H_{s,k}(x) d_x=0$.  It now suffices to build $d$ ($d^\top=(d^\top_x,d_\theta)$) such that $D_{x,\theta}U_{s,C_+}(x,\theta,V) d=D_x U_{s,C_+}(x,\theta,V) d_x+D_\theta U_{s,C_+}(x,\theta,V) d_\theta> 0$. Setting $d_\theta>\underset{{j\in C_+}}\max\frac{-D_x U_{s,j}(x,\theta,V_j) d_x}{D_\theta u_{j}(x,\theta)}$ indeed ensures $D_{x,\theta} U_{s,\bar{C}}(x,\theta,V) d> 0$, establishing the MFCQ.  Next we show that the GSSOSC holds, that is, for all KKT points $(x,\theta,\lambda)$ of \ref{D:PbaruVC} $d^\top D^2_{(x,\theta),(x,\theta)}L^\ast_{s,k,C}(x,\theta,\lambda,V,U_s) d<0$ for all critical directions $(d^\top_x,d_\theta)^\top\in \mathcal{D}^\ast_{s,k,C}$. Because $(x,\theta,\lambda)$ satisfies \eqref{FJ}, we have $d_\theta=0$ and $d_x\in \mathcal{D}_{s,k,C}$ by Lemma \ref{Lem:ACrit}. We now have $d^\top D^2_{(x,\theta),(x,\theta)}L^\ast_{s,k,C}(x,\theta,\lambda,V,U_s) d=d^\top_x D^2_{x,x}L_{s,k,C}(x,\theta,\lambda,V) d_x<0,$ the second inequality by \hyperlink{a:SO}{(SO)}, thus establishing the GSSOSC.
\end{proof}

\begin{Alemma}\label{Lem:ApwL}
Functions $x^{\ast\eta}_{s,k}(e)$ and $\theta^{\ast\eta}_{s,k}(e)$ for all $s\in \mathcal{S}$ and $x^{0\ast\eta}_{s,k}(V)$ and $\theta^{0\ast\eta}_{s,k}(V)$ for all $s\in\mathcal{S}^R$ are pwL continuous at $e,\eta_0$ and $V,\eta_0$ for all $e$ and all $V$, respectively.
\end{Alemma}
\begin{proof}
Fix $s\in \mathcal{S}\cup\mathcal{S}^R,k$.  First we argue that for all $C\in \mathcal{C}_{s,k}$, $\eta\in \mathcal{H}$, solution function $(U_s,V,\eta) \mapsto (x^{\ast\eta}_{s,k,C}(U_s,V),\theta^{\ast\eta}_{s,k,C}(U_s,V))$ of \ref{D:PbaruVC} is pwL continuous.  By Lemma \ref{Lem:ACQSO} the MFCQ and the GSSOSC hold for \ref{D:PbaruVC}.  Since the latter implies the GSOSC, it follows that for all $C\in \mathcal{C}_{s,k}$, $(U_s,V,\eta) \mapsto (x^{\ast\eta}_{s,k,C}(U_s,V),\theta^{\ast\eta}_{s,k,C}(U_s,V))$ is indeed pwL continuous (by \cite{Robinson82}, Corollary 4.3, page 218 -- see also \cite{FiaccoIshizuka90}, Theorem 5.4, page 228).  Then, $x^{\ast\eta}_{s,k}(e), \theta^{\ast\eta}_{s,k}(e)$ (respectively, $x^{0\ast\eta}_{s,k}(V), \theta^{0\ast\eta}_{s,k}(V)$) are pwL continuous as piecewise continuous (see \eqref{eq:Usol}) functions of the pwL continuous functions $x^{\ast\eta}_{s,k,C}([-p_{s,0}]_+,V),\theta^{\ast\eta}_{s,k,C}([-p_{s,0}]_+,V)$ (respectively, $x^{\ast\eta}_{s,k,C}(0,V),\theta^{\ast\eta}_{s,k,C}(0,V)$). 
\end{proof}

The next Lemma establishes that at any KKT point of \ref{D:PbaruVC} the player inequality constraints are satisfied with SCS, generically in those players' interim continuation values:
\begin{Alemma}\label{Lem:ASCS}
For all $s,k$ all $C\subseteq C_{s,k},$ all $j\in \{i_s\}\cup C$, and all $U_s$, the set 
\begin{align}\label{eq:NullVi}
\tilde{\mathcal{V}}^{j}_{s,k,C}(U_s)=\left\{V\in \mathcal{V}_\Theta\middle\vert \begin{aligned}&\text{There exists }(\hat{x},\hat{\theta},\lambda) \text{ that satisfies \eqref{FJ} and \eqref{KKT}}\\ &\text{of \ref{D:PbaruVC} with $\lambda^U_{j}=U_{s,j}(\hat{x},\hat{\theta},V_j)= 0$}\end{aligned}\right\}
\end{align} 
is closed and null in $\mathcal{V}_\Theta$.
\end{Alemma}
\begin{proof}
Fix $s,k,C\subseteq C_{s,k}$, $j\in C\cup\{i_s\}$, and $U_s, V_{-j}$. We will first show that the following set is closed and null in $\mathbb{R}^{|\mathcal{R}|}$:
\begin{align*}
\tilde{\mathcal{V}}^{j}_{s,k,C}(U_s,V_{-j})=\left\{V_j\in  \mathbb{R}^{|\mathcal{R}|}\middle\vert \begin{aligned}&\text{There exists }(\hat{x},\hat{\theta},\lambda) \text{ that satisfies \eqref{FJ} and \eqref{KKT} of}\\ &\text{\ref{D:PbaruVC} with $\lambda^U_{j}=U_{s,j}(\hat{x},\hat{\theta},V_j)= 0$, $V=(V_j,V_{-j})$}\end{aligned}\right\}
\end{align*} 
\noindent Consider conditions \eqref{FJ} and \eqref{KKT} without the complementary slackness condition and inequality of the constraint corresponding to $j$.  Any solution to this smaller set of conditions does not depend on $V_{j}$ when $\lambda^U_{j}=0$. Distinguish two cases. If this reduced set of conditions has no solution $\hat{x},\hat{\theta}$ for some $\lambda$ with $\lambda^U_{j}=0$ then $\tilde{\mathcal{V}}^{j}_{s,k,C}(U_s,V_{-j})=\emptyset$, which is closed and null.  If, on the other hand, this reduced set of conditions has a solution $\hat{x},\hat{\theta}$ for some $\lambda$ with $\lambda^U_{j}=0$ then, arguing identically as in the second part of Lemma \ref{Lem:AFJKKT}, $(\hat{x},\hat{\theta})$ is unique.  Because $\hat{x},\hat{\theta}$ is unique and independent of $V_{j}$, we have
$$
\tilde{\mathcal{V}}^{j}_{s,k,C}(U_s,V_{-j})=\left\{V_j\in  \mathbb{R}^{|\mathcal{R}|} | U_{s,j}(\hat{x},\hat{\theta},V_j)=\mathbbm{1}_{\{i_s\}}(j)U_s \right\}.
$$  
Obviously, if $U_{s,j}(\hat{x},\hat{\theta},V_j)\ne \mathbbm{1}_{\{i_s\}}(j)U_s$ for all $V_j$ then once more $\tilde{\mathcal{V}}^{j}_{s,k,C}(U_s,V_{-j})=\emptyset$, which is closed and null.  If $U_{s,j}(\hat{x},\hat{\theta},V_j)= \mathbbm{1}_{\{i_s\}}(j)U_s$ for some $V_j$, we claim $\sum_r |q(r\mid s,\hat{x})-q^{sq}(r\mid s)|\ne 0$. For suppose not and $\sum_r |q(r\mid s,\hat{x})-q^{sq}(r\mid s)|= 0$. Because $\hat{x},\hat{\theta},\lambda$ satisfy \eqref{FJn0} with $\lambda^U_{j}=0$, there also exists $j' \in C\cup \{i_s\}, j'\ne j,$ such that $U_{s,j'}(\hat{x},\hat{\theta},V_{j'})= \mathbbm{1}_{\{i_s\}}(j')U_s$. Now $j$ or $j'$ or both belong in $C_{s,k}$ and by  \hyperlink{a:PR}{(PR).(c)} we have $U_{s,j}(\hat{x},\hat{\theta},V_j)=u_{s,j}(\hat{x},\hat{\theta})-u^{sq}_{s,j}\ne 0$ for all $V_j$ or $U_{s,j'}(\hat{x},\hat{\theta},V_{j'})=u_{s,j'}(\hat{x},\hat{\theta})-u^{sq}_{s,j'}\ne 0$ (or both), a contradiction.  So indeed, $\sum_r |q(r\mid s,\hat{x})-q^{sq}(r\mid s)|\ne 0$ and the Jacobian derivative of $U_{s,j}(\hat{x},\hat{\theta},V_{j})-\mathbbm{1}_{\{i_s\}}(j)U_s$ with respect to $V_{j}$ has full rank.   By the Transversality Theorem, except for $V_{j}$ in a null set, $U_{s,j}(\hat{x},\hat{\theta},V_{j})-\mathbbm{1}_{\{i_s\}}(j)U_s$ is transversal to zero which can only be if $U_{s,j}(\hat{x},\hat{\theta},V_{j})-\mathbbm{1}_{\{i_s\}}(j)U_s\ne 0$. Thus for all $U_s,V_{-j}$, the set $\tilde{\mathcal{V}}^{j}_{s,k,C}(U_s,V_{-j})$ of $V_{j}$ at which $U_{s,j}(\hat{x},\hat{\theta},V_{j})=\mathbbm{1}_{\{i_s\}}(j)U_s$ is of measure zero, and is closed by continuity.  It follows that $\tilde{\mathcal{V}}^{j}_{s,k,C}(U_s)$ is also also a closed set of measure zero by Fubini's Theorem.  
\end{proof}

Next we show that for almost all interim values, solutions of \ref{D:PbaruVC} satisfy LICQ.
\begin{Alemma}\label{Lem:ALICQ}
For all $s,k,$ all $C\in C_{s,k}$, all $U_s$, and all $V$ outside a closed null set $\tilde{\mathcal{V}}^{LI}_{s,k,C}(U_s)$, \ref{D:PbaruVC} satisfies LICQ. 
\end{Alemma}
\begin{proof}
Fix $s,k,$ $C\in C_{s,k}$, and $U_s$. 
By \hyperlink{a:C2}{(C2)} there is an open set $X^o_{s,k}$ such that $X_{s,k}\subset X^o_{s,k}$ and $U_{s,j},G_{s,k},H_{s,k}$ are $C^2$ at all $(x,\theta)\in X^o_{s,k}\times \mathbb{R}$.  Define a function $F_{s,k,C,U_s}:X^o_{s,k}\times \mathbb{R}\times \mathbb{R}^{|C|+N^{in}}\times  \mathcal{V}_{\Theta}\to \mathbb{R}^{|C|+N^{in}_{s,k}+N^{eq}_{s,k}}$ where  $N^{in}_{s,k}, N^{eq}_{s,k}$ are the number of inequality and equality feasibility constraints defining $X_{s,k}$, respectively, and $F_{s,k,U_s,C}$ takes the form:
\begin{align*}
F_{s,k,C,U_s}(x,\theta,\gamma,V)=\left(\begin{aligned}
&(U_{s,j}(x,\theta,V_j)-\mathbbm{1}_{\{i_s\}}(j)U_s)_{j\in \hat{C}}-[\gamma^U]_+\\
&G_{s,k}(x)-[\gamma^G]_+\\
 &H_{s,k}(x)
\end{aligned}\right).
\end{align*}
We will show that $F_{s,k,C,U_s}$ is transversal to zero.  We need to show that for all $(x,\theta,\gamma,V)$ such that $F_{s,k,C,U_s}(x,\theta,\gamma,V)=0$, the Jacobian matrix $D_{(x,\theta,\gamma,V)}F_{s,k,C,U_s}(x,\theta,\gamma,V)$ has full (row) rank. Fix such $(x,\theta,\gamma,V)$.  We have $x\in X_{s,k}$, and splitting the coordinates of $\gamma=(\gamma^U,\gamma^G)$ in a conforming fashion $\gamma^U=(\bar{\gamma}^U, \ubar{\gamma}^U)$, $\bar{\gamma}^U\leq 0$ corresponds to player constraints $\bar{C}\subseteq \{j\in C\cup\{i_s\}\mid U_{s,j}(x,\theta,V_j)=\mathbbm{1}_{\{i_s\}}(j)U_s\}$ that bind and $\ubar{\gamma}^U>0$ to the complement set $\ubar{C}=C\cup\{i_s\}\setminus \bar{C}$ of player constraints that are slack. Similarly, $\gamma^G=(\bar{\gamma}^G, \ubar{\gamma}^G)$ with $\bar{\gamma}^G\leq 0$ corresponding to binding feasibility constraints $\bar{G}_{s,k}(x)$ and $\ubar{\gamma}^G>0$  to the subset of inequality constraints that are slack at $x$, denoted by $\ubar{G}_{s,k}(x)$.  Finally split $V=(\bar{V},\ubar{V})$ to be the interim values of binding and non-binding player constraints. We then have (rearranging rows and omitting arguments of the derivative functions to conserve space):
$$
D_{x,\theta,\gamma,V}F_{s,k,C,U_s}(x,\theta,\gamma,V)=
\begin{pmatrix}
D_{x,\theta}  U_{s,\bar{C}} &0&0&0&0&	D_{\bar{V}} U_{s,\bar{C}}&0\\
D_{x,\theta}  \bar{G}_{s,k}  	                &0&0&0&0&0&		0\\
D_{x,\theta}  H_{s,k}	    		                &0&0&0&0&0&0	\\
D_{x,\theta}   U_{s,\ubar{C}} 	&0&\diag([\ubar{\gamma}^U]'_+)&0&0&0&	D_{\ubar{V}} U_{s,\ubar{C}}\\
D_{x,\theta}  \ubar{G}_{s,k}	                &0&0&0&\diag([\ubar{\gamma}^G]'_+)&0&		0\\
\end{pmatrix}.
$$
We immediately have full rank for $\diag([\ubar{\gamma}^U]'_+)$, $\diag([\ubar{\gamma}^G]'_+)$, and $\begin{pmatrix}D_x \bar{G}_{s,k}		\\
D_xH_{s,k}	  \end{pmatrix}$ by \hyperlink{a:LI}{(LI)}, so that if $\bar{C}=\emptyset$, then we have full rank for $D_{x,\theta,\gamma,V}F_{s,k,C,U_s}(x,\theta,\gamma,V)$.  If $\bar{C}\ne \emptyset$, we distinguish two cases:  First, $\sum_r\mid q(r\mid s,x)- q^{sq}(r\mid s)\mid=0$. Then by \hyperlink{a:PR}{(PR).(c)}, $\bar{C}=\{i_s\}$ and $\mathcal{J}_{s,k}(x)=\{i_s\}$ by  \hyperlink{a:PR}{(PR).(a)} as $\mathcal{J}_{s,k}(x)\cap (C\cup \{i_s\})$ is non-empty.  Then, $D_\theta U_{s,\bar{C}}=\frac{\partial u_{s,i_s}(x,\theta)}{\partial \theta}>0$, and again $D_{x,\theta,\gamma,V}F_{s,k,C,U_s}(x,\theta,\gamma,V)$ has full rank.  The final case is $\bar{C}\ne \emptyset$ and $q(r\mid s,x)\ne q^{sq}(r\mid s)$ for some $r$.   We now conclude that $D_{\bar{V}} U_{s,\bar{C}}$ has full rank as for all $j\in \bar{C}$ the entry corresponding to differentiation with respect to $V_{r,j}$ is $q(r\mid s,x)- q^{sq}(r\mid s)\ne 0$ and all other entries in that column are zero.  We conclude that $D_{x,\theta,\gamma,V}F_{s,k,C,U_s}(x,\theta,\gamma,V)$ has full rank in all cases.

By the Transversality Theorem there is a measure zero set $\tilde{\mathcal{V}}^{LI}_{s,k,C}(U_s)$ of $V$ outside of which $D_{x,\theta,\gamma}F_{s,k,C,U_s}(x,\theta,\gamma,V)$ has full rank for all $V\notin \tilde{\mathcal{V}}^{LI}_{s,k,C}(U_s)$ at all zeros of $F_{s,k,C,U_s}(\cdot,V)$.  But in order for $D_{x,\theta,\gamma}F_{s,k,C,U_s}(x,\theta,\gamma,V)$ to have full rank it must be that 
$\begin{pmatrix}
D_{x,\theta}U_{s,\bar{C}}(x,\theta,V)\\ 
D_{x,\theta}\bar{G}_{s,k}(x)\\ 
D_{x,\theta}H_{s,k}(x)\end{pmatrix}$ has full rank, that is, for all $V\notin \tilde{\mathcal{V}}^{LI}_{s,k,C}(U_s)$ LICQ holds for \ref{D:PbaruVC}. By continuity of the derivative function $D_{x,\theta,\gamma,V}F_{s,k,C,U_s}(x,\theta,\gamma,V)$, set $\tilde{\mathcal{V}}^{LI}_{s,k,C}(U_s)$ is closed.
\end{proof}

Next, under additional assumption \hyperlink{a:CS}{(CS)}, the solution of \ref{D:PbaruVC} is $C^1$.

\begin{Alemma}\label{Lem:AC1}
If \hyperlink{a:CS}{(CS)} holds, then for all $s,k$, all $C\in C_{s,k}$, all $U_s$, and all $V$ outside a closed null set $\tilde{\mathcal{V}}^{1}_{s,k,C}(U_s)$ defined in \eqref{eq:Vscs}, the solution to \ref{D:PbaruVC}, $(U_s,V,\boldsymbol \eta)\mapsto (x^{\ast\boldsymbol\eta}_{s,k,C}(U_s,V),\theta^{\ast\boldsymbol\eta}_{s,k,C}(U_s,V))$, is $C^1$ at $(U_s,V,\boldsymbol\eta_0)$.  Furthermore, $$U_{s,j}(x^{\ast\boldsymbol\eta_0}_{s,k,C}(U_s,V),\theta^{\ast\boldsymbol\eta_0}_{s,k,C}(U_s,V),V_j)\ne 0\text{ for all }j\in C_{s,k}\setminus C.$$
\end{Alemma}
\begin{proof}
Fix $s,k,C,U_s$ as premised and define
\begin{align}\label{eq:Vscs}
 \tilde{\mathcal{V}}^1_{s,k,C}(U_s)=\tilde{\mathcal{V}}^{LI}_{s,k,C}(U_s)\bigcup \left(\bigcup_{j'\in C_{s,k}}\bigcup_{j\in C\cup\{j',i_s\}} \tilde{\mathcal{V}}^{j}_{s,k,C\cup\{j'\}}(U_s)\right).
 \end{align}
Set $ \tilde{\mathcal{V}}^1_{s,k,C}(U_s)$ is null and closed by Lemmas~\ref{Lem:ASCS} and \ref{Lem:ALICQ} and Fubini's theorem. In what follows, fix arbitrary $U_s$, $V\notin  \tilde{\mathcal{V}}^1_{s,k,C}(U_s)$. At the solution ($(x^\ast,\theta^\ast)$ for brevity) of \ref{D:PbaruVC}, the SSOSC holds by Lemma~\ref{Lem:ACQSO} and LICQ holds by Lemma \ref{Lem:ALICQ}. Furthermore, SCS holds for all binding player constraints (by Lemma~\ref{Lem:ASCS}).  If SCS fails for any binding feasibility inequality constraint $\ell$, and since LICQ is satisfied then \hyperlink{a:CS}{(CS)} implies there is direction $d$ such that 
 $\left\{\begin{aligned}
&D_xU_{s,\bar{C}}(x^\ast,\theta^\ast,V)d>0\\
&D_x\bar{G}_{s,k,\ell'}(x^\ast)d\geq 0, \ell'\ne\ell,\\
&D_xH_{s,k}(x^\ast)d=0\end{aligned}\right.$ (with set $\bar{C}\subseteq \{i_s\}\cup C$ containing all players with binding inequality constraints as defined in  \hyperlink{a:CS}{(CS)}). But the existence of such a direction contradicts solution $(x^\ast,\theta^\ast)$ satisfying necessary KKT conditions \eqref{FJx} and \eqref{FJn0} with $\lambda^G_\ell=G_{s,k,\ell}(x^\ast)=0$, by Motzkin's Theorem of the alternative (\cite{MangasarianFromovitz67}).  So the SSOSC, LICQ, and SCS all hold at the solution, and continuous differentiability at $(U_s,V,\boldsymbol\eta_0)$ follows (see \cite{FiaccoIshizuka90}, Theorem 5.1, p. 224-25). It remains to argue that $U_{s,j}(x^\ast,\theta^\ast,V_j)\ne 0$ for any $j\in C_{s,k}\setminus C$.  Since $V\notin \tilde{V}^j_{s,k,C\cup\{j\}}(U_s)$, this follows from Lemma \ref{Lem:ASCS}.  In particular, if $U_{s,j}(x^\ast,\theta^\ast,V_j)= 0$, then $x^\ast,\theta^\ast$ also solves $P^\ast_{s,k,C\cup\{j\}}(U_s,V)$ with failure of SCS for $j$'s constraint.\end{proof}

The following Lemma establishes an inequality used to show pwL continuity of $\bar{U}^\ast_{s,k,j}$.
\begin{Alemma}\label{Lem:AIntLip}
For all $s\in\mathcal{S}^R$, all $k$, all $j$, all $V$, and all $\epsilon>0$, there exists $\bar{B}>0$ such that for all $V'\in B_\epsilon(V)$
\begin{align}\label{eq:UisDif}
\lvert\bar{U}^\ast_{s,k,j}(V)-\bar{U}^\ast_{s,k,j}(V')\rvert&\leq\\
\lvert U_{s,j}(x^{0\ast}_{s,k}(V),0,V_j)-U_{s,j}(x^{0\ast}_{s,k}(V'),0,V'_j) \rvert+& \nonumber\\
|\theta^{0\ast}_{s,k}(V)-\theta^{0\ast}_{s,k}(V')|\bar{B}+\sum_{k'\ne k} \max \{\lvert U_{s,i_s}(x^{0\ast}_{s,k}(V),0,V_{i_s})-U_{s,i_s}(x^{0\ast}_{s,k'}(V),0,V_{i_s})& \nonumber\\
-\left(U_{s,i_s}(x^{0\ast}_{s,k}(V'),0,V'_{i_s})-U_{s,i_s}(x^{0\ast}_{s,k'}(V'),0,V'_{i_s})\right)\rvert, \lvert\theta^{0\ast}_{s,k'}(V)-\theta^{0\ast}_{s,k'}(V')\rvert \}\bar{B}.&\nonumber
\end{align}
\end{Alemma}

\begin{proof}
Fix $s,k,j$, and $V$.  We have for all $V'$:
\begin{align*}
\lvert \int_{\Theta^\ast_{s,k}(V)} U_{s,j}(x^{0\ast}_{s,k}(V),\theta_{s,k},V_j)f_s(\boldsymbol\theta_s)d\boldsymbol\theta_{s}-\int_{\Theta^\ast_{s,k}(V')} U_{s,j}(x^{0\ast}_{s,k}(V'),\theta_{s,k},V'_j)f_s(\boldsymbol\theta_s)d\boldsymbol\theta_{s}\rvert&\leq\\
\lvert \int_{\Theta^\ast_{s,k}(V)}U_{s,j}(x^{0\ast}_{s,k}(V),\theta_{s,k},V_j) f_s(\boldsymbol\theta_s)d\boldsymbol\theta_{s}-\int_{\Theta^\ast_{s,k}(V')}U_{s,j}(x^{0\ast}_{s,k}(V),\theta_{s,k},V_j) f_s(\boldsymbol\theta_s)d\boldsymbol\theta_{s}&\nonumber\\
+\int_{\Theta^\ast_{s,k}(V')}U_{s,j}(x^{0\ast}_{s,k}(V),\theta_{s,k},V_j) f_s(\boldsymbol\theta_s)d\boldsymbol\theta_{s}-\int_{\Theta^\ast_{s,k}(V')}U_{s,j}(x^{0\ast}_{s,k}(V'),\theta_{s,k},V'_j) f_s(\boldsymbol\theta_s)d\boldsymbol\theta_{s} \rvert&\leq \nonumber\\
\begin{aligned}\lvert \int_{\Theta^\ast_{s,k}(V)\setminus \Theta^\ast_{s,k}(V')}U_{s,j}(x^{0\ast}_{s,k}(V),\theta_{s,k},V_j)  f_s(\boldsymbol\theta_s)d\boldsymbol\theta_{s}-\\
\int_{\Theta^\ast_{s,k}(V')\setminus \Theta^\ast_{s,k}(V)}U_{s,j}(x^{0\ast}_{s,k}(V),\theta_{s,k},V_j)  f_s(\boldsymbol\theta_s)d\boldsymbol\theta_{s}\rvert \end{aligned}&\nonumber\\
+\lvert \int_{\Theta^\ast_{s,k}(V')}\left(U_{s,j}(x^{0\ast}_{s,k}(V),0,V_j)-U_{s,j}(x^{0\ast}_{s,k}(V'),0,V'_j) \right)  f_s(\boldsymbol\theta_s)d\boldsymbol\theta_{s}\rvert&\leq \nonumber\\
\lvert \int_{\Theta^\ast_{s,k}(V)\setminus \Theta^\ast_{s,k}(V')} U_{s,j}(x^{0\ast}_{s,k}(V),\theta_{s,k},V_j) f_s(\boldsymbol\theta_s)d\boldsymbol\theta_{s}\rvert &\nonumber\\
+\lvert \int_{\Theta^\ast_{s,k}(V')\setminus \Theta^\ast_{s,k}(V)} U_{s,j}(x^{0\ast}_{s,k}(V),\theta_{s,k},V_j)f_s(\boldsymbol\theta_s)d\boldsymbol\theta_{s}\rvert &\nonumber\\
+\int_{\Theta^\ast_{s,k}(V')} \lvert U_{s,j}(x^{0\ast}_{s,k}(V),0,V_j)-U_{s,j}(x^{0\ast}_{s,k}(V'),0,V'_j) \rvert  f_s(\boldsymbol\theta_s)d\boldsymbol\theta_{s}&\leq \nonumber\\
 \int_{(\Theta^\ast_{s,k}(V)\setminus \Theta^\ast_{s,k}(V'))\cup(\Theta^\ast_{s,k}(V')\setminus \Theta^\ast_{s,k}(V))} \lvert U_{s,j}(x^{0\ast}_{s,k}(V), \theta_{s,k},V_j) \rvert f_s(\boldsymbol\theta_s)d\boldsymbol\theta_{s}&\nonumber\\
+\int \lvert U_{s,j}(x^{0\ast}_{s,k}(V),0,V_j)-U_{s,j}(x^{0\ast}_{s,k}(V'),0,V'_j) \rvert  f_s(\boldsymbol\theta_s)d\boldsymbol\theta_{s}&\leq \nonumber\\
\int^{\theta^{0\ast}_{s,k}(V)}_{\theta^{0\ast}_{s,k}(V')} \lvert U_{s,j}(x^{0\ast}_{s,k}(V),\theta_{s,k},V_j) \rvert  \int f_s(\boldsymbol\theta_s)  d\boldsymbol\theta_{s,-k}d\theta_{s,k}+&\nonumber\\
\sum_{k'\ne k}\int \lvert U_{s,j}(x^{0\ast}_{s,k}(V),\theta_{s,k},V_j)  \lvert \int^{\theta^{k'}_{s,k} (V,\theta_{s,k})}_{\theta^{k'}_{s,k} (V',\theta_{s,k})}f_s(\boldsymbol\theta_{s}) d\theta_{s,k'}d\boldsymbol\theta_{s,-k'}&\nonumber\\
 + \lvert U_{s,j}(x^{0\ast}_{s,k}(V),0,V_j)-U_{s,j}(x^{0\ast}_{s,k}(V'),0,V'_j) \rvert &\nonumber
\end{align*}
where (without affecting the arguments that follow) in the second and third to last lines, $\int^{\theta^{0\ast}_{s,k}(V)}_{\theta^{0\ast}_{s,k}(V')}\ldots$ or $\int^{\theta^{k'}_{s,k} (V,\theta_{s,k})}_{\theta^{k'}_{s,k} (V',\theta_{s,k})}\ldots$ may actually be $\int^{\theta^{0\ast}_{s,k}(V')}_{\theta^{0\ast}_{s,k}(V)}\ldots$ or $\int^{\theta^{k'}_{s,k} (V',\theta_{s,k})}_{\theta^{k'}_{s,k} (V,\theta_{s,k})}\ldots$, respectively, depending on how the bounds of integration are ordered.  

The third to last line of the above chain of inequalities satisfies 
\begin{align*}
\int^{\theta^{0\ast}_{s,k}(V)}_{\theta^{0\ast}_{s,k}(V')}\lvert U_{s,j}(x^{0\ast}_{s,k}(V),\theta_{s,k},V_j) \rvert\int f_s(\boldsymbol\theta_s)  d\boldsymbol\theta_{s,-k}d\theta_{s,k}&\leq\\ 
\lvert \theta^{0\ast}_{s,k}(V)-\theta^{0\ast}_{s,k}(V')\rvert \sup_{\hat{V},\hat{V}'\in B_{\epsilon}(V)}\lvert U_{s,j}(x^{0\ast}_{s,k}(\hat{V}),|\theta^{0\ast}_{s,k}(\hat{V}')|,\hat{V}_j) \rvert B_s
\end{align*}
for all $\epsilon>0$ and all $V'\in B_\epsilon(V)$, by \hyperlink{a:RA}{(RA)}.(c).

In the second to last line, we have for all $k'\ne k$ 
\begin{align*}
 \int^{\theta^{k'}_{s,k} (V,\theta_{s,k})}_{\theta^{k'}_{s,k} (V',\theta_{s,k})}f_s(\boldsymbol\theta) d\theta_{s,k'}\leq\rvert \theta^{k'}_{s,k} (V,\theta_{s,k})-\theta^{k'}_{s,k} (V',\theta_{s,k})\rvert \sup_{\theta_{s,k'}}f_s(\boldsymbol\theta_{s}) &\nonumber.
\end{align*}
Using the definition of function $\theta^{k'}_{s,k}(V,\theta_{s,k})$ in \eqref{eq:Max2} and \hyperlink{a:RA}{(RA)}.(b) which yields $U_{s,i_s}(x^{0\ast}_{s,k}(V),\theta,V_{i_s})=U_{s,i_s}(x^{0\ast}_{s,k}(V),0,V_{i_s})+\theta$, we obtain
\begin{align*}
\lvert \theta^{k'}_{s,k} (V,\theta_{s,k})-\theta^{k'}_{s,k} (V',\theta_{s,k})\rvert \leq \max \{\lvert U_{s,i_s}(x^{0\ast}_{s,k}(V),0,V_{i_s})-U_{s,i_s}(x^{0\ast}_{s,k'}(V),0,V_{i_s}) &\\
-\left(U_{s,i_s}(x^{0\ast}_{s,k}(V'),0,V'_{i_s})-U_{s,i_s}(x^{0\ast}_{s,k'}(V'),0,V'_{i_s})\right)\rvert, \lvert\theta^{0\ast}_{s,k'}(V)-\theta^{0\ast}_{s,k'}(V')\rvert \},&
\end{align*}
which is independent of $\theta_{s,k}$.  Once more by \hyperlink{a:RA}{(RA)}.(c) we have for all $\epsilon>0$ and all  $V'\in B_\epsilon(V)$ 
\begin{align*}
\int \lvert U_{s,j}(x^{0\ast}_{s,k}(V),\theta_{s,k},V_j)  \lvert \int^{\theta^{k'}_{s,k} (V,\theta_{s,k})}_{\theta^{k'}_{s,k} (V',\theta_{s,k})}f_s(\boldsymbol\theta_{s}) d\theta_{s,k'}d\boldsymbol\theta_{s,-k'}&\leq \nonumber\\
\int\left( \lvert U_{s,j}(x^{0\ast}_{s,k}(V),0,V_j) \rvert+\lvert\theta_{s,k} \rvert \right) \rvert \theta^{k'}_{s,k} (V,\theta_{s,k})-\theta^{k'}_{s,k} (V',\theta_{s,k})\rvert \sup_{\theta_{s,k'}}f_s(\boldsymbol\theta_{s})d\boldsymbol\theta_{s,-k'}&\leq \nonumber\\
 \max \{\lvert U_{s,i_s}(x^{0\ast}_{s,k}(V),0,V_{i_s})-U_{s,i_s}(x^{0\ast}_{s,k'}(V),0,V_{i_s}) &\nonumber\\
-\left(U_{s,i_s}(x^{0\ast}_{s,k}(V'),0,V'_{i_s})-U_{s,i_s}(x^{0\ast}_{s,k'}(V'),0,V'_{i_s})\right)\rvert, \lvert\theta^{0\ast}_{s,k'}(V)-\theta^{0\ast}_{s,k'}(V')\rvert \} &\times\\
\left(\sup_{\hat{V}\in B_{\epsilon}(V)} \lvert U_{s,j}(x^{0\ast}_{s,k}(\hat{V}),0,\hat{V}_j)\rvert+B_s \right)B_s&.
\end{align*}
\eqref{eq:UisDif} follows by setting $\bar{B}=\max\left\{\begin{aligned}\sup_{\hat{V},\hat{V}'\in B_{\epsilon}(V)}&\lvert U_{s,j}(x^{0\ast}_{s,k}(\hat{V}),|\theta^{0\ast}_{s,k}(\hat{V}')|,\hat{V}_j) \rvert ,\\
\sup_{\hat{V}\in B_{\epsilon}(V)}& \lvert U_{s,j}(x^{0\ast}_{s,k}(\hat{V}),0,\hat{V}_j)\rvert+B_s \end{aligned}\right\}B_s.$\end{proof}

\section{Rejector-dependent protocols}\label{App:RP}
I use the general model of subsection \ref{sub:G} in order to model state transitions from disagreement at the bargaining stage that depend on the rejecting players. Specifically, I assume that for all $s$ and all proposals $x$ there is a strict order on players, $\succ_{s,x}$, and a player-specific disagreement interim transition $q^{sq}_j(r\mid s)$ for all $j$ so that if coalition $C$ vote to approve proposal $x$ at state $s$, $q(r\mid s,x,C)$ of \eqref{eq:uandq} now takes the form: 
\begin{align}\label{eq:uandqN}
q(r\mid s,x,C)=\left\{
\begin{aligned}
&q(r\mid s,x)&&\text{if }C\in\mathcal{C}_s(x),\\
&q^{sq}_j(r\mid s)&&\text{if }\begin{aligned}C\notin\mathcal{C}_s(x)\ne \emptyset, j\notin C\cup\{i_s\},\\ j\succ_{s,x} j'\text{ for all }j'\notin C\cup\{i_s,j\},\end{aligned}\\
&q^{sq}_{i_s}(r\mid s)&&\mathcal{C}_s(x)=\emptyset.
\end{aligned}\right.\tag{$4^\prime$}
\end{align}
Modify the surplus payoff in \eqref{eq:uj} to be in reference to the distribution induced by $j$'s rejection
\begin{align}\label{eq:ujN}
U_{s,j}(x,\theta,V_j)&= u_{s,j}\left(x,\theta\right)-u^{sq}_{s,j}+\sum_{r}\left(q(r\mid s, x)-q^{sq}_j(r\mid s)\right)V_{r,j}.\tag{$5'$}
\end{align}
Both \eqref{eq:uandqN} and \eqref{eq:ujN} coincide with \eqref{eq:uandq} and \eqref{eq:uj}, respectively, in the special case $q^{sq}_j(r\mid s)=q^{sq}(r\mid s)$ for all $j$.  Let the states with rejector-dependent protocols be in $$\mathcal{S}_{RP}=\{s\in \mathcal{S}\cup\mathcal{S}^R\mid \sum_r \left| q^{sq}_{j}(r\mid s)-q^{sq}_{j'}(r\mid s)\right|\ne 0 \text{ for some }j,j'\}.$$ 
Maintaining all other assumptions,\footnote{In particular, \hyperlink{a:PR}{(PR).(c)} now reads: $\sum_r  \left| q(r\mid s,x)-q^{sq}_j(r\mid s)\right|+\left|u_{s,j}(x,\theta)-u^{sq}_{s,j}\right|\ne 0$ for all $x\in X_{s,k}$, all $\theta\in \mathbb{R}$, and all $j\in C_{s,k}$; and $U_{s,j}$ is defined as in \eqref{eq:ujN} in all other assumptions.} add: \hypertarget{a:RP}{\textbf{(R-P)}} For all $s\in \mathcal{S}_{RP}$ and all $k$ (a) $\mathcal{J}_{s,k}(x)=\{i_s\}$ for all $x\in X_{s,k}$.
(b) For all $j$ there exists $r(s,j)\in \mathcal{R}$ such that (i) $q^{sq}_{j}(r(s,j)\mid s)=1$ for all $j$, (ii) $Z_{r(s,j),j}= Z_{r(s,j'),j'}$ and $Z_{r(s,j),j'}=0$ for all $j'\ne j$, (iii) $q(s\mid r(s,j), (z,\boldsymbol z_{-j}))=q(s\mid r(s,j'), (z,\boldsymbol z_{-j'}))$ for all $s,j'$ and $z\in \{0,\dots,Z_{r(s,j),j}\}$, (iv) $w_{r(s,j),j'}(\boldsymbol z)=0$ for all $j', \boldsymbol z$, and (v) $\theta_{r(s,j),j,z}> \theta_{r(s,j'),j,0}$ for all $z\in \{0,\ldots, Z_{r(s,j),j}\}$ and $j'\ne j$. By \hyperlink{a:RP}{(R-P).(a)}, at states with rejection dependent protocols there exists a proposal that members of each possible coalition strictly prefer (but possibly not the proposer by \hyperlink{a:PR}{(PR).(d)}). \hyperlink{a:RP}{(R-P).(b)} has many parts but they can be summarized in two batches: Parts (i)-(iii) state that any rejection forces a transition to an interim state at which the rejector has a menu (common among rejectors) of unilateral choices. As a special case this menu can be the choice of the player to offer the next proposal (it is intuitive in that interpretation that the rejector would choose that task for themselves but in the current formulation they have the option to pass the role to another player).   Combined with parts (iv)-(v), this ensures that players (including the proposer) strictly prefer to make the choice from their own post-rejection menu over having another player make this post-rejection choice. I summarize this in the following Remark:
\begin{remark}\label{rem:rbet}
For all $s\in \mathcal{S}_{RP}$, $\sum_{r}q^{sq}_j(r\mid s)V^\sigma_{r,j}>\sum_{r}q^{sq}_{j'}(r\mid s)V^\sigma_{r,j}$ for all distinct $j,j'$ and every equilibrium $\sigma$.
\end{remark} 
\noindent Though it is natural in this setting to assume voting is sequential according to order $\succ_{s,x}$, voting can also be simultaneous.  In either case, equilibrium condition \ref{eq:VEq} is modified to:
\begin{align}\label{eq:VEqN}
\alpha_{s,j}(\boldsymbol\theta_s,x)=\left\{\begin{aligned}
1& \text{ if $U_{s,C\cup\{j\}}(x,\hat{\theta}_s(\boldsymbol\theta_s,x,C),V^{\sigma}_{j}) >  0$ for some }C\in \mathcal{C}_s(x)\\
0&\text{ if $U_{s,j}(x,\hat{\theta}_s(\boldsymbol\theta_s,x,C),V^{\sigma}_j) <  0$ for all $C\in \mathcal{C}_s(x)$},
\end{aligned}\right.&&\begin{aligned}\text{for all $s$,}\\\text{$x$, $j\ne i_s$.}\end{aligned}\tag*{($A'$)}
\end{align}
\noindent All results in the main body of the paper still hold if \ref{eq:VEq}  is replaced by \ref{eq:VEqN}.  The difference with rejector-dependent protocols is that it is no longer weakly dominated for $j$ to reject if $U_{s,j}(x,\hat{\theta}_s(\boldsymbol\theta_s,x,C),V^{\sigma}_j) >  0$ because $j$ may anticipate the proposal fails (in which case by Remark \ref{rem:rbet} $j$ would certainly wish to be the responsible rejector -- if possible).  But the proposal is not rejected in any subgame perfect equilibrium under sequential voting if the conditional in the first line of \ref{eq:VEqN} is met.  On the other hand, Remark \ref{rem:rbet} ensures that approval is still weakly dominated when $U_{s,j}(x,\hat{\theta}_s(\boldsymbol\theta_s,x,C),V^{\sigma}_j) <  0$, and the second line of \ref{eq:VEqN} coincides with the second line of \ref{eq:VEq}.  As a result, candidate optimal proposals are still obtained as solutions $x^\ast_{s,k}(e),x^{0\ast}_{s,k}(V)$ of program \ref{D:PbaruV} and the conclusions of Lemmas \ref{Lem:Unique}-\ref{Lem:IntpwL} go through verbatim.  By virtue of the above, equilibria are still characterized by the same mapping $\Phi$ once \eqref{eq:Usq} is modified to
\begin{align}\label{eq:UsqN}
U^{sq}_{s,j}(e)=&u^{sq}_{s,j}+\sum_r\left( \pi_{s,0}(e)q^{sq}_{i_s}(r\mid s)+(1-\pi_{s,0}(e))q^{sq}_j(r\mid s)\right)V_{r,j},
\tag{$10^\prime$}
\end{align}
where $\pi_{s,0}(e)=[p_{s,0}]_+$ if $s\in \mathcal{S}$ and $\pi_{s,0}(e)=\int_{\mathbb{R}^{K_s}\setminus \cup_k\Theta^\ast_{s,k}(V)}F_s(d\boldsymbol\theta_s)$ if $s\in \mathcal{S}^R$. In particular, for all $s\in \mathcal{S}_{RP}\cap \mathcal{S}$ we have $\tilde{E}_{s,k}=\emptyset$ for all $k$ and $A^\ast_{s,k}(e)=\{1\}$ for all $e$.  Note that by Remark \ref{rem:rbet} any proposal $x\in X_{s,k}$ at states $s\in \mathcal{S}_{RP}$ is approved with probability one if approved at all, even if proposer's surplus is zero. In other words, $A^\ast_{s,k}(e)=\{1\}$ when $U^\sigma_s=[-p_{s,0}]_+=0$ is the only possible voting consistent with equilibrium. The conclusions of Theorems \ref{Th:G}-\ref{Th:CS1} then also apply for this more general version of the model.

\section{Continuous Interim Action Sets}\label{App:interim}
I elaborate on the extension of the model mentioned at the end of subsection \ref{sub:G} in which players choose from continuous instead of discrete action sets.  I focus on box-constrained feasible sets, which essentially maintains the same setup. Let player $j$'s action set at interim state $r$ be given by $B_{r,j}=\{1\}\times [0,1]^{Z_{r,j}}$.  Let $\beta_{r,j}\in B_{r,j}$ still denote $j$'s (pure instead of mixed) behavioral strategy at $r$. If action profile $\boldsymbol \beta_r$ prevails at interim state $r$ each $j$ receives interim stage payoff $w_j(r,\boldsymbol \beta_r)+\theta^\top_{r,j}\beta_{r,j}$, and then the game moves to state $s$ according to a distribution that depends on the joint action profile, so that the probability of reaching state $s$ is $q(s\mid r, \boldsymbol \beta_r)$, with $\sum_{s}q(s\mid r, \boldsymbol \beta_r)\leq 1$ for all $ \boldsymbol \beta_r$.  Assume $w_j(r,\boldsymbol \beta_{r})$ for all $j$ and $q(s\mid r, \boldsymbol \beta_{r})$ for all $s$ are $C^2$ in $\boldsymbol \beta_{r}$. Smooth manifold $\mathcal{B}_{r,j}$ is given by $\mathcal{B}_{r,j}=\{b_{r,j}\in \mathbb{R}^{Z_{r,j}+1}\mid b_{r,j,0}=1\}$ which is also $Z_{r,j}$-dimensional.  Using a smooth function $[\cdot]^1_0$ identically zero on $(+\infty,0]$, identically one on $[1,+\infty)$, and strictly increasing on $(0,1)$, define
\begin{align*}
\theta^{\ast}_{r,j,z}(e)=&[b_{r,j,z}-1]_+-[-b_{r,j,z}]_+-\frac{\partial w_j(r,[\boldsymbol b_r]^1_0)}{\partial \beta_{r,j,z}}-\delta_{j}\sum_{s}\frac{\partial q(s\mid r,[\boldsymbol b_r]^1_0)}{\partial \beta_{r,j,z}}\bar{U}_{s,j}(e), \text{ all }r, j, z>0,
\end{align*}
and let equilibrium mapping, $\Phi:E\to \mathbb{R}^{|\mathcal{S}|K+|\mathcal{R}||\mathcal{J}|+L}$, be the LHS of \eqref{eq:EqMapa} and \eqref{eq:EqMapNc}
\begin{subequations}\label{eq:EqMapNc}
\begin{align}
V_{r,j}-w_j(r,[\boldsymbol b_r]^1_0)-\sum_{z>0}[b_{r,j,z}]^1_0\theta^\ast_{r,j,z}(e)-\delta_{j}\sum_{s}q(s\mid  r, [\boldsymbol b_r]^1_0)\bar{U}_{s,j}(e)=\theta_{r,j,0}\text{ all }r,j,&\label{eq:EqMapNca}\\
\theta^{\ast}_{r,j,z}(e)=\theta_{r,j,z}\text{ all }r,j, z>0.&\label{eq:EqMapNcb}
\end{align}
\end{subequations}
Equations \eqref{eq:EqMapNc}  replace \eqref{eq:EqMapN} and \eqref{eq:EqMapNcb} represents the necessary first-order optimality conditions for the box-constrained optimization of players choosing from a continuous action set, with each coordinate $b_{r,j,z}, z>0$, having zero marginal effect in the interior of $[0,1]$, positive marginal effect equal to $[b_{r,j,z}-1]_+$ when $[b_{r,j,z}]^1_0=1$, and negative effect $-[-b_{r,j,z}]_+$ when $[b_{r,j,z}]^1_0=0$. Equation \eqref{eq:EqMapNca} generalizes \eqref{eq:EqMapb} for players with continuous action sets in the interim strategic form at $r$. Since $\frac{\partial w_j(r,\cdot)}{\partial \beta_{r,j,z}}$ and $\frac{\partial q(s\mid r,\cdot)}{\partial \beta_{r,j,z}}$ are $C^1$ and $[\cdot]^1_0$ is smooth, all arguments in Theorem \ref{Th:G} go through unchanged.  But note that only one direction of Theorem \ref{Th:Econnection} applies for this version of the model, as conditions  \eqref{eq:EqMapNcb} are necessary but not sufficient for a best response.  Existence of equilibrium would then require additional sufficiency conditions (essentially pseudo-concavity of each player's own interim payoff in own action), and Theorem \ref{Th:Exist} does not automatically obtain.  It is straightforward to specify a hybrid version in which subsets of players choose from continuous action sets and the remainder choose from discrete sets at each $r$.

\section{Equilibrium Mappings}\label{App:exist}
To clarify the connection between correspondences $\Phi$ (of section \ref{s:nice}) and $\hat{\Phi}$ (of sections \ref{s:Exist} and \ref{s:CS}), their solutions $e\in E$, and equilibria $\sigma$, I start with some definitions. 
\begin{definition}\label{Def:OutEq}
Equilibrium strategy profiles $\sigma, \sigma'$ are \emph{outcome equivalent} if $V^\sigma=V^{\sigma'}$, $\beta=\beta'$, and for all $s\in \mathcal{S}$, all $k$, and all $x\in X_{s,k}$, $\pi_s(\boldsymbol\theta_s)(\{x\})a^\sigma_{s,k}(\boldsymbol\theta_s,x)=\pi'_s(\boldsymbol\theta_s)(\{x\})a^{\sigma'}_{s,k}(\boldsymbol\theta_s,x)$.
\end{definition}
\noindent Outcome equivalence is stronger than payoff equivalence as it requires identical distributions over agreement outcomes.  Outcome equivalent equilibria exhibit a benign form of multiplicity that can arise due to:
\begin{enumerate}[topsep=0pt,noitemsep]
\item Off the path of play behavior of indifferent voters.
\item On the path of play behavior of indifferent voters that results in the same overall probability of acceptance for optimal proposals.
\item Variable behavior of both the proposer and voters if both the proposer and voters are indifferent between an agreement and the status quo, that otherwise leaves the probability of agreement outcomes identical.
\item Proposer behavior when the best outcome is the status quo.
\end{enumerate}
Also say that:
\begin{definition}
Strategy profile $\sigma$ is \emph{equivalent} to $e=(\boldsymbol p,V,\boldsymbol b)$ if $V^\sigma=V$, $\beta_{r,j,z}=[b_{r,j,z}]_+$ for all $r,j,z$, and there is a selection $(a_{s,k})_{s\in \mathcal{S},k}$ with $a_{s,k}\in A^\ast_{s,k}(e)$ for all $s\in \mathcal{S},k$ such that $$\pi_s(\boldsymbol\theta_s)(\{x^\ast_{s,k}(e)\})a^\sigma_{s,k}(\boldsymbol\theta_s,x^\ast_{s,k}(e))=\sum_{k': x^\ast_{s,k'}(e)=x^\ast_{s,k}(e)}[p_{s,k'}]_+a_{s,k'}\text{ for all }s\in \mathcal{S}\text{ and all }k.$$ 
\end{definition}
\noindent It follows that if equilibrium $\sigma$ is equivalent to $e\in \Phi^{-1}(\boldsymbol\theta)$ then $e$ is equivalent to all equilibria $\sigma'$ that are outcome equivalent to $\sigma$ (as in Definition \ref{Def:OutEq}). From Lemma~\ref{Lem:Connection} and the fact that equilibrium play at states $s\in\mathcal{S}^R$ with random agreement payoffs is characterized (up to knife-edge indifferences) by interim values $V$, equilibrium mappings $\Phi, \hat{\Phi}$ satisfy the following background result:
\begin{ATheorem}\label{Th:Econnection}
Strategy profile $\sigma$ is an equilibrium of game $\Gamma(\boldsymbol\theta)$ if and only if there exists equivalent $e$ such that $\boldsymbol\theta\in \Phi(e)$ (equivalently, $0\in \hat{\Phi}(e;\boldsymbol\theta)$).
\end{ATheorem}
\begin{proof}
Assume $\sigma$ is an equilibrium of $\Gamma(\boldsymbol\theta)$.  We will construct equivalent $e$ such that $\boldsymbol\theta\in \Phi(e)$. In what follows, $[\cdot]^{-1}_+$ is the inverse of the strictly monotone part of $[\cdot]_+$ (on $\mathbb{R}_+$).  Throughout, set $V=V^{\sigma}$ and for interim strategy variables $\boldsymbol b$ let for all $r,j,z$
\begin{align*}
b_{r,j,z}&=
\begin{cases}
-\left[V_{r,j}-\left( \bar{w}_{r,j}(z, \beta_{r,-j})+\theta_{r,j,z}+\delta_{j}\sum_{s}\bar{q}(s\mid r,z,\beta_{r,-j})\bar{U}^\sigma_{s,j}\right)\right]^{-1}_+&\text{if } \beta_{r,j,z}= 0,\\
[\beta_{r,j,z}]^{-1}_+&\text{if } \beta_{r,j,z}>0.
\end{cases}
\end{align*}
\noindent For all $s\in \mathcal{S}$ and all $k$, let $(x^\ast_{s,k},\theta^\ast_{s,k})$ be the solution of \ref{D:PbaruV} with $U_s=U_s^{\sigma}$. For all $s\in \mathcal{S}$, $k$ define $\mu^\sigma_{s,k}=\pi_s(\{x^\ast_{s,k}\})  \alpha^\sigma_{s,k}(\boldsymbol\theta_s,x^\ast_{s,k})$.  If $\mu^\sigma_{s,k}>0$ and there exists $k'\ne k$ with $x^\ast_{s,k}=x^\ast_{s,k'}$ and $\theta_{s,k}=\theta_{s,k'}$, then $U_{s,i_s}(x^\ast_{s,k},\theta_{s,k},V_{i_s})=U_s^{\sigma}$ for all such $k$ by Step 3 of Lemma~\ref{Lem:Connection}.  Select a single $k$ in that class to set $p_{s,k}=[\mu^\sigma_{s,k}]^{-1}_+$ and set $p_{s,k'}=0$ for the remaining $k'$ in that class.  For all other $k$ where this type of indifference does not arise, set $p_{s,k}$ so that
\begin{subequations}\label{eq:Bpsk}
\begin{align}
p_{s,k}&=-[\theta^\ast_{s,k}-\theta_{s,k}]^{-1}_+, &&\text{ if }\mu^\sigma_{s,k}=0, \theta^\ast_{s,k}\geq \theta_{s,k},\\
p_{s,k}&=[\mu^\sigma_{s,k}]^{-1}_+&&\text{ if }\mu^\sigma_{s,k}>0,U_{s,i_s}(x^\ast_{s,k},\theta_{s,k},V_{i_s})=U_s^{\sigma},\\
p_{s,k}&=[\frac{\mu^\sigma_{s,k}U_{s,i_s}(x^\ast_{s,k},\theta_{s,k},V_{i_s})}{U_s^{\sigma}}]^{-1}_+&&\text{ if }\mu^\sigma_{s,k}>0,U_{s,i_s}(x^\ast_{s,k},\theta_{s,k},V_{i_s})>U_s^{\sigma}.\label{eq:Bpskc}
\end{align}
\end{subequations}
In the third case above, if $\mu^\sigma_{s,k}>0$ and $U_{s,i_s}(x^\ast_{s,k},\theta_{s,k},V_{i_s})>U_s^{\sigma}$, then $U_s^{\sigma}>0$ by \eqref{eq:PropIndiff} of Lemma~\ref{Lem:Connection}. Finally, with all $p_{s,k}$ fixed, set $p_{s,0}=-[U_s^{\sigma}]^{-1}_+$ if $\sum_k [p_{s,k}]_+=1$ and $p_{s,0}=[1-\sum_k [p_{s,k}]_+]^{-1}_+$ otherwise. 
\noindent By selecting $a_{s,k}=1\in A^\ast_{s,k}(e)$ in all cases except those in \eqref{eq:Bpskc} where $a_{s,k}\in (0,1)$ is given by the first line of \eqref{eq:VotMix}, $e$ is equivalent to $\sigma$.  By this equivalence 
we have $\boldsymbol\theta\in \Phi(e)$.

For the other direction, consider $e$ such that $\boldsymbol\theta\in \Phi(e)$. We construct equivalent $\sigma$ and then argue it is an equilibrium of $\Gamma(\boldsymbol\theta)$.  First, fix interim strategies so that $\beta_{r,j,z}=[b_{r,j,z}]_+$ for all $r,j, z$. For proposal and voting strategies at states $s\in\mathcal{S}^R$: Set voting strategies to
$$
\alpha_{s,j}(\boldsymbol\theta_s,x)=
\begin{cases}
1&\text{if $x\in X_{s,k}$ and $U_{s,j}(x,\theta_{s,k},V_j)\geq 0$ for some $k$,} \\
0 &\text{otherwise,}
\end{cases}\text{ for all }x,\boldsymbol\theta_s, j\ne i_s.
$$
Let $\pi_s(\boldsymbol\theta_s)(\{x^{0\ast}_{s,k}(V)\})=1$ for all $k$ and all $\boldsymbol\theta_s \in \interior(\Theta^\ast_{s,k}(V))\cap Support(f_s)$, let  $\pi_s(\boldsymbol\theta_s)(\{\mathbb{R}^D\setminus \cup_kX_{s,k})=1$ for all $\boldsymbol\theta_s\in Support(f_s)\setminus\left(\cup_k \Theta^\ast_{s,k}(V))\right)$, and for the remaining measure zero set of $\boldsymbol\theta_s$ corresponding to proposer indifference(s) specify $\pi_s(\boldsymbol\theta_s)$ with arbitrary support on optimal $x$'s, given the above.  Finally, for states $s\in \mathcal{S}$, let $(a^\ast_{s,k})_{s\in \mathcal{S},k}$ be (one of) the selection(s) from $A^\ast_{s,k}(e)$ for which $\boldsymbol\theta\in \Phi(e)$.  Set $\pi_s(\boldsymbol\theta_s)(\{x^\ast_{s,k}(e)\})=\sum_{k':x^\ast_{s,k'}(e)=x^\ast_{s,k}(e)}[p_{s,k'}]_+$ for all $k$ and $\pi_s(\boldsymbol\theta_s)(\{\mathbb{R}^D\setminus \cup_kX_{s,k})=[p_{s,0}]_+$. Define the sets 
\begin{align*}
C^+_{s,k}(e)&=\{j\in C_{s,k}\mid U_{s,j}(x^\ast_{s,k}(e),\theta_{s,k},V_j)>0\},\\
C^0_{s,k}(e)&=\{j\in C_{s,k}\mid U_{s,j}(x^\ast_{s,k}(e),\theta_{s,k},V_j)=0\}.
\end{align*}
Let $j_1,\ldots,j_h,\ldots,j_{|\mathcal{J}|}$ be an arbitrary enumeration of players in $\mathcal{J}$ (or enumerate in the order of sequential voting if voting is sequential). Define $h^\ast_{s,k}(e)$ as the unique (in that enumeration)
$$h^\ast_{s,k}(e)=\min_h\left\{h\geq 0\mid \left(C^+_{s,k}(e)\cup \{j_{h'}\in C^0_{s,k}(e)\mid h'\leq h\}\right)\in \mathcal{C}_{s}(x^\ast_{s,k}(e))\right\}.$$
At this point we show \textbf{Claim:} {For all $s,k$ for which selection $a^\ast_{s,k}\in [0,1)$ and $p_{s,k}\geq 0$ we have, $X_{s,k}\cap X_{s,k'}=\emptyset$ for all $k'\ne k$, $C^0_{s,k}(e)\ne \emptyset$, and $C^+_{s,k}(e)\notin \mathcal{C}_{s}(x^\ast_{s,k}(e))$ so that $h^\ast_{s,k}(e)>0$.}  In particular, by $a^\ast_{s,k}\in [0,1)$ either $U_{s,i_s}(x^\ast_{s,k}(e),\theta^\ast_{s,k}(e), V_{i_s})>[-p_{s,0}]_+$ or $e\in \tilde{E}^0_{s,k}$. In either case there exists $C^\ast\in \mathcal{C}_{s,k}$ and $(x^\ast_{s,k,C^\ast},\theta^\ast_{s,k,C^\ast})$ that solve $P^\ast_{s,k,C^\ast}([-p_{s,0}]_+,V)$ and  $x^\ast_{s,k}(e)=x^\ast_{s,k,C^\ast}$, $\theta^\ast_{s,k}(e)=\theta^\ast_{s,k,C^\ast}$, and satisfy \eqref{FJ} and \eqref{KKT} with $\lambda^U_{i_s}= 0$ ($\lambda^U_{i_s}=U_{s,i_s}(x^\ast_{s,k}(e),\theta^\ast_{s,k}(e), V_{i_s})= 0$ if $e\in \tilde{E}^0_{s,k}$ by the definition of $\tilde{\mathcal{V}}^{i_s}_{s,k,C^\ast}(0)$). We must have $|\mathcal{J}_{s,k}(x^\ast_{s,k}(e))|>1$ as \eqref{FJn0} is satisfied with $\lambda^U_{i_s}= 0$, so $X_{s,k}\cap X_{s,k'}=\emptyset$ for all $k'\ne k$ by \hyperlink{a:PR}{(PR).(b)} and by \hyperlink{a:PR}{(PR).(e)} we have $|X_{s,k}|=1$ or $|\mathcal{C}_{s,k}|=1$. We also have $\theta^\ast_{s,k}(e)=\theta_{s,k}$ because $p_{s,k}\geq 0$ (from \eqref{eq:EqMapa}).
We conclude $C^0_{s,k}(e)\ne \emptyset$ and $C^+_{s,k}(e)\notin \mathcal{C}_{s}(x^\ast_{s,k}(e))$, which is obvious if $|\mathcal{C}_{s,k}|=1$ and follows by the definition of $e\in \tilde{E}^0_{s,k}$ or by the fact that $U_{s,i_s}(x^\ast_{s,k}(e),\theta^\ast_{s,k}(e),V_{i_s})> 0$ if $e\notin \tilde{E}^0_{s,k}$ when $|X_{s,k}|=1$ and $|\mathcal{C}_{s,k}|>1$. We then have $h^\ast_{s,k}(e)>0$, completing the proof of the Claim.
\noindent Set voting strategies for proposals $x$ at $s\in \mathcal{S}$ so that for all $j\ne i_s$
$$
\alpha_{s,j}(\boldsymbol\theta_s,x)=
\begin{cases}
1&\text{if }x\in X_{s,k}\text{ and }U_{s,j}(x,\theta_{s,k},V_j)> 0\text{ for some $k$},\\
1&\text{if }x=x^\ast_{s,k}(e), j\in C^0_{s,k}(e), j=j_h, h< h^\ast_{s,k}(e)\text{ for some $k$},\\
a^\ast_{s,k}&\text{if }x=x^\ast_{s,k}(e), j\in C^0_{s,k}(e), j=j_h, h= h^\ast_{s,k}(e)\text{ for some $k$},\\
0&\text{otherwise.}
\end{cases}
$$
These produce $a^\ast_{s,k}=\alpha^\sigma_{s,k}(\boldsymbol\theta_s,x^\ast_{s,k}(e))$ if $a^\ast_{s,k}\in [0,1)$ and $p_{s,k}\geq 0$ (by the Claim) and $a^\ast_{s,k}=\alpha^\sigma_{s}(\boldsymbol\theta_s,x^\ast_{s,k}(e))=1$ in any other cases $p_{s,k}>0$.  If $a^\ast_{s,k}\in [0,1]$ and $p_{s,k}< 0$ we certainly have $[p_{s,k}]_+a^\ast_{s,k}=\pi_s(\boldsymbol\theta_s)(\{x^\ast_{s,k}(e)\})=\pi_s(\boldsymbol\theta_s)(\{x^\ast_{s,k}(e)\})\alpha^\sigma_{s,k}(\boldsymbol\theta_s,x^\ast_{s,k}(e))=0$. By construction, $\sigma$ is equivalent to $e$.  It is immediate that voting strategies satisfy \ref{eq:VEq} and form part of a subgame perfect equilibrium, interim strategies are best responses, and (by the definition of $\Theta^\ast_{s,k}(V)$) proposal strategies for states $s\in\mathcal{S}^R$ are optimal. It remains to argue that proposal strategies for states $s\in \mathcal{S}$ are also best. Note that at states $s\in \mathcal{S}$ we have that any $x\in Support\left(\pi_s\right)$ yields proposer surplus $U_s^{\sigma}=[-p_{s,0}]_+$ by the definition of the correspondence from which $a^\ast_{s,k}$ are selected and no other proposal can yield higher expected payoff because $\theta_{s,k}<\theta^\ast_{s,k}(e)$ if $p_{s,k}<0$ and (by Lemma~\ref{Lem:StarUnique}) $x^\ast_{s,k}(e)$ solves \ref{D:PthetaV} and is the only feasible point of that program if $\alpha^\sigma_{s,k}(\boldsymbol\theta_s,x^\ast_{s,k}(e))<1$ and $U_s^{\sigma}=[-p_{s,0}]_+>0$.
\end{proof}

\section{Replacing smooth $y\mapsto [y]_+$ with Lipschitz function $y\mapsto \max\{0,y\}$}\label{App:Lipschitz}
I outline how the arguments proving Theorem \ref{Th:G} (hence also Theorems \ref{Th:D} and \ref{Th:R}) go through if we use the Lipschitz function $y\mapsto \max\{0,y\}$ instead of the smoothed version $y\mapsto [y]_+$.  I recall some definitions: A pair $M,\mathcal{A}$, with $M\subset \mathbb{R}^n$ and $\mathcal{A}=\{(U_a,\phi_a)\}_a$, is an $m$-dimensional, $m\leq n$, smooth (resp. Lipschitz) manifold if:
\begin{enumerate}[topsep=0pt,noitemsep]
\item $U_a$ is an open subset of $M$, $U_a\subseteq M$, for all $a$ and $M=\bigcup_{a}U_a$.
\item Function $\phi_a:U_a \to \mathbb{R}^m$ is a homeomorphism to the open set $\phi_a(U_a)\subset \mathbb{R}^m$.
\item For all $a,a'$ such that $U_a\cap U_{a'}\ne \emptyset$, the transition map $\phi_a\circ\phi^{-1}_{a'}\mid_{\phi_{a'}(U_a\cap U_{a'})}: \phi_{a'}(U_a\cap U_{a'})\to \phi_{a}(U_a\cap U_{a'})$ is a diffeomorphism (resp. locally bi-Lipschitz homeomorphism).
\end{enumerate}  
The atlas $\mathcal{A}$ defines a smooth (resp. Lipschitz) structure for $M$ (see \cite{Lee13} Proposition 1.17 and ensuing discussion, p. 13-15). By these definitions, every smooth manifold is a Lipschitz manifold, but the converse is not true. Lipschitz (and therefore also smooth) manifolds allow a definition of null sets but differentiability is limited to smooth manifolds.  Specifically, a subset $B\subset M$ of a $m$-dimensional Lipschitz manifold $M, \mathcal{A},$ is null if and only if $\phi_a(U_a\cap B)$ has Lebesgue measure zero in $\mathbb{R}^m$ for all $a$ in the atlas of $M$.  For a smooth manifold $M, \mathcal{A}$, a function $F:M\to  \mathbb{R}^\ell$ is differentiable at $x\in M$ if there exists a chart $(U_a, \phi_a)$ in the atlas of $M$ such that $x\in U_a$ and the function $F\circ \phi^{-1}_a:\phi_a(U_a)\to  \mathbb{R}^\ell$ is differentiable at $\phi_a(x)$.

If manifolds $\mathcal{P}_s$ or $\mathcal{B}_{r,j}$ are defined with $y\mapsto \max\{0,y\}$ instead of $y\mapsto [y]_+$, then they become Lipschitz manifolds (a finite atlas is available upon request). The subset of these Lipschitz manifolds at which at least one of the coordinates is zero is a null set and the complement of that set is a smooth submanifold without boundary.  As a result, (with $y\mapsto \max\{0,y\}$ replacing $y\mapsto [y]_+$) $E$ is now a Lipschitz manifold whereas $E\setminus \hat{E}$ is still a smooth manifold of the same dimension, after subtracting the null set
 $$\hat{E}=\{e\in E\mid p_{s,0}=0\text{ for some }s,\text{ or } p_{s,k}=0\text{ for some }s,k,\text{ or }b_{r,j,z}=0\text{ for some }r,j,z\}.$$
Because locally Lipschitz functions $f:B\subset\mathbb{R}^m\to \mathbb{R}^m$, satisfy Lusin's condition (N) we obtain the following strengthening of Lemma \ref{Lem:ALusin} (using the exact same line of argument):
\begin{Alemma}\label{Lem:ALusinLip}
If $F:M\to \mathbb{R}^m$ is pwL continuous and $(M,\mathcal{A})$ is a Lipschitz $m$-dimensional submanifold of $\mathbb{R}^{n}$, $m\leq n$, then $F$ satisfies Lusin's condition (N).  
\end{Alemma}
\noindent Using that result, the conclusion of Lemma \ref{Lem:AE0} goes through as is.  The rest of the proof of Theorem \ref{Th:G} is the same except we would define
\begin{align*}
\tilde{E}^D&=\{e\in E\setminus \tilde{E}^0\mid e\in \hat{E}\text{ or }\Phi\mid_{E\setminus (\tilde{E}^0\cup \hat{E})}\text{ is not differentiable at }e\}, \text{ and}\\
\tilde{E}^S&=\{e\in E\setminus (\tilde{E}^0\cup \hat{E})\mid  \Phi\mid_{E\setminus (\tilde{E}^0\cup \hat{E})}\text{ is differentiable at $e$ and }detD\Phi(e)=0\}.
\end{align*}
Roughly, the main difference is that singular points that previously belong in $\tilde{E}^S$ are now eliminated in set $\tilde{E}^D$. The rest of the proof goes through unchanged.

\section{Coalition Formation with Externalities Example}\label{App:example}

Consider three players $\mathcal{J}=\{1,2,3\}$ and three possible coalitions $C_1=\{1,2,3\}$, $C_2=\{1,2\}$, and $C_3=\{1,3\}$.  Each period a coalition has not yet formed, player 1 makes a proposal $y\in Y$ where $Y=[-2,2]^2$ to one of the coalitions $C_k, k=1,2,3$ (or passes on the opportunity to form a coalition).  If all members of coalition $C_k$ approve $y$, then coalition $C_k$ forms, implements $y$, each player $j$ receives payoff $v_{j}(y)+\mathbbm{1}_{C_k}(j)\theta_k$ and the game ends. Payoffs from agreement are negative quadratic $v_{j}(y)=-(y-\hat{y}_j)^\top(y-\hat{y}_j)$, with the ideal points of 1, 2, and 3 set at $\hat{y}_1=(0,0), \hat{y}_2=(2,1)$, and $\hat{y}_3=(-2,1)$, respectively. If the proposal is rejected by any member of $C_k$ or if the proposer passes in any period, players receive status quo payoff and the game moves to the next period with a new round of proposing and voting. Players discount at a common rate $\delta=\tfrac{1}{2}$.  

This game is an instance of the CF model with externalities of subsection \ref{sub:CF} under assumption \hyperlink{a:CF}{(CF).(c)}.  There is one state $\mathcal{S}=\{s\}$, one interim state $\mathcal{R}=\{r\}$, the proposer at the unique state is player 1, $i_s=1$, and there are three possible coalition/feasible agreement pairs, $K_s=3$,  with $\mathcal{C}_{s,1}=\{\{2,3\}\}$,  $\mathcal{C}_{s,2}=\{\{2\}\}$, $\mathcal{C}_{s,3}=\{\{3\}\}$, and $X_{s,k}=\{k\}\times  [-2,2]^2$, $k=1,2,3$.  Since a successful proposal leads to termination of the game,  transition functions satisfy $q(r\mid s,x)=0$ for all $x\in X_{s,k}, k=1,2,3$, and $q^{sq}(r\mid s)=1$.  Payoff from agreement $x=(k,y)$ is given by $u_{s,j}(x,\theta_{k})=v_j(y)+\mathbbm{1}_{C_k}(j)\theta_{k}$, and payoff from the status quo $\tilde{x}_s$ is given by $\theta_{r,j}$ for all $j$ by setting $u^{sq}_{s,j}=0$ for all $j$. 

\begin{figure}
\begin{center}
\begin{tikzpicture}
\begin{scope}[xshift=3.5cm]
    \node[anchor=south west,inner sep=0] (image) at (0,0) {\includegraphics[scale=1]{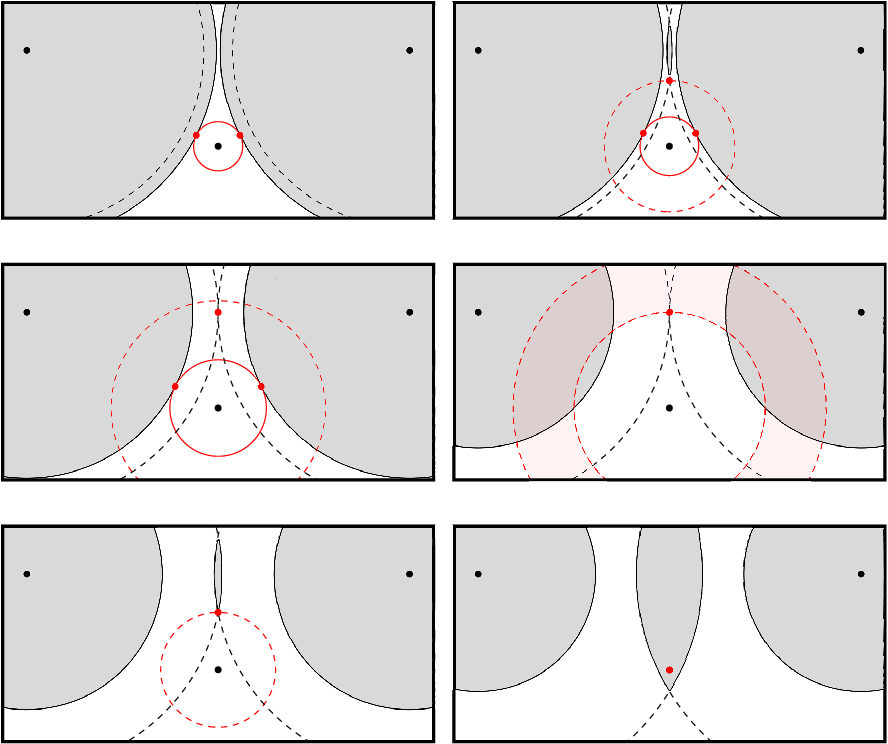}};    
          \node at (3.2,5.95+4.45) {$\color{red}y_3$};
          \node at (4.45,5.95+4.45) {$ \color{red}y_2$};
          
          \node at (2.8,6.15) {$\color{red}y_3$};
          \node at (4.8,6.15) {$ \color{red}y_2$};
          \node at (4.08,7.35) {$\color{red}y_1$};     
    
          \node at (4.08,2.35) {$\color{red}y_1$};
          
          \node at (4.15+7.6,6.8+4.5) {$\color{red}y_1$};
          \node at (3.1+7.6,6+4.45) {$\color{red}y_3$};
          \node at (4.6+7.6,6+4.45) {$ \color{red}y_2$};
         
          \node at (4.15+7.6,7.4) {$\color{red}y_1$};
     
          \node at (11.7,1.3) {$\color{red}y_1$};
     
          \node at (0.65,7.65+4.45) {$\hat{y}_3$};
          \node at (7.12,7.65+4.45) {$\hat{y}_2$};
          \node at (3.85,5.5+4.45) {$\hat{y}_1$};
                    
          \node at (0.65,7.65) {$\hat{y}_3$};
          \node at (7.12,7.65) {$\hat{y}_2$};
          \node at (3.85,5.5) {$\hat{y}_1$};
          
          \node at (0.65,7.65-4.45) {$\hat{y}_3$};
          \node at (7.12,7.65-4.45) {$\hat{y}_2$};
          \node at (3.85,5.5-4.45) {$\hat{y}_1$};
          
          \node at (0.65+7.6,7.65+4.45) {$\hat{y}_3$};
          \node at (7.12+7.6,7.65+4.45) {$\hat{y}_2$};
          \node at (3.85+7.6,5.5+4.45) {$\hat{y}_1$};
          
          \node at (0.65+7.6,7.65) {$\hat{y}_3$};
          \node at (7.12+7.6,7.65) {$\hat{y}_2$};
          \node at (3.85+7.6,5.5) {$\hat{y}_1$};
          
          \node at (0.65+7.6,7.65-4.45) {$\hat{y}_3$};
          \node at (7.12+7.6,7.65-4.45) {$\hat{y}_2$};
          \node at (3.85+7.6,5.5-4.45) {$\hat{y}_1$};         

          \node at (2.3,8.6) {$a.$ $\theta_1\in (-\infty,\frac{618 - 72 \sqrt{71}}{5} ]$};
          \node at (9.8,8.6) {$b.$ $\theta_1\in (\frac{618 - 72 \sqrt{71}}{5},2.8]$};
          
          \node at (1.45,4.2) {$c.$ $\theta_1\in (2.8,4)$};
          \node at (8.6,4.2) {$d.$ $\theta_1=4$};
         
          \node at (1.3,-0.2)  {$e.$ $\theta_1\in (4,5)$};          
          \node at (9.1,-0.2) {$f.$ $\theta_1\in [5,+\infty)$};
\end{scope}
\end{tikzpicture}
\end{center}
\inlineblack $U_{s,j}(x,\theta_k,V)=0,j=k\in \{2,3\}$; \inlinedashblack $U_{s,j}(x,\theta_1,V)=0,j\in \{2,3\}$;\newline
\inlinered $U_{s,1}(x,\theta_k,V)=[-p_{s,0}]_+, k=2,3$; \inlinedashred $U_{s,1}(x,\theta_1,V)=[-p_{s,0}]_+$.
\caption{Equilibrium change as agreement payoff from grand coalition, $\theta_1$, varies, holding $\theta_2=\theta_3=2$, $\theta_{r,j}=0,j=1,2,3$. Proposal to coalition $C_k$ is $x=(k,y_k)$.}
\begin{parbox}{6in}{\vspace{0.1in} \small  
\begin{enumerate}[topsep=0pt,noitemsep]
\item[a.] Coalitions $C_2,C_3$ proposed with probability $\frac{1}{2}$ each and accepted with probability one.
\item[b.] All three coalitions proposed with positive probability and all proposals are accepted with probability one.
\item[c.] All three coalitions proposed with positive probability, proposal to coalitions $C_2,C_3$ is accepted with probability one, and grand coalition proposal is accepted with probability strictly between zero and one.
\item[d.] A continuum of equilibria in which a proposal to form the grand coalition $C_1$ is offered with probability one and accepted with probability ranging in the interval $[\frac{4 \sqrt{10}-5}{27},1]$.
\item[e.] Compromise proposal to form grand coalition $C_1$ is proposed with probability one and accepted with probability one.
\item[f.] Grand coalition $C_1$ proposed with probability one at the ideal point of $1$ and accepted with probability one.
\end{enumerate}
\label{fig:example}}
\end{parbox}
\end{figure}    

Denote a proposal $x$ to coalition $C_k$ by $(k,y_k)$.  Figure \ref{fig:example} displays the change in equilibrium as the agreement parameter for the grand coalition, $\theta_1$, varies, holding the value of coalitions $C_2,C_3$ at $\theta_2=\theta_3=2$ and interim (or in this case status quo) payoffs $\theta_{r,j}=0$ for all $j$.  There are two types of equilibria of note in this game:  First, there is an equilibrium in which all three coalitions are proposed with positive probability, the minimal coalitions $C_2,C_3$ are accepted with probability one, but the grand coalition $C_1$ is only accepted with intermediate probability strictly between zero and one.  In this type of equilibrium, the proposer's optimization program \ref{D:PthetaV}, $k=1$, is singular, failing both LICQ and MFCQ, and there is a unique proposal that is weakly acceptable by coalition members 2 and 3. This amounts to a multiplier equal to zero for the proposer's objective function in the Fritz-John conditions for optimality for that program, and translates to the proposer's constraint being slack in the regularized parameter inversion program \ref{D:PbaruV}, $k=1$.  This latter program is regular, and satisfies LICQ, SCS, and the SSOSC.  Note that as discussed in case 2 of possible benign multiplicities discussed in Appendix \ref{App:exist}, there is a continuum of voting strategies by players 2 and 3 that are consistent with such equilibria in the same outcome equivalent class in the sense of Definition \ref{Def:OutEq} (in this case, as long as the product of the two coalition members' mixed acceptance probabilities equals the unique collective acceptance probability satisfying equation \eqref{eq:PropIndiff} of Lemma~\ref{Lem:Connection}). Since \hyperlink{a:CS}{(CS)} is easily satisfied in this model, this type of equilibrium is a regular solution of the equilibrium equations in the sense of Theorem \ref{Th:CS1} and changes in a continuously differentiable fashion in an open set of payoff parameters (including parameters $\theta_2\ne \theta_3$ as well as interim parameters which are set to zero in this game).  This type of equilibrium is displayed in Figure \ref{fig:example}.c, and exists for all $\theta_1\in (2.8,4)$ when the value of coalitions $C_2,C_3$ is fixed at $\theta_2=\theta_3=2$.  More generally, such an equilibrium exist in an open set of parameters $\boldsymbol\theta$ and is characterized by the equations
\begin{align*}
\theta^\ast_{s,k}(e)-[-p_{s,k}]_+&=\theta_k, k=1,2,3,\\
V_{r,j}-\frac{1}{2}(\sum_{k=1}^3[p_{s,k}]_+A^\ast_{s,k}(e)\left(u_{s,j}(x^\ast_{s,k}(e),\theta^\ast_{s,k}(e))-V_{r,j}\right)+V_{r,j})&=\theta_{r,j},j=1,2,3
\end{align*}
where the relevant functions of the endogenous variables are given by:
\begin{align*}
\theta^\ast_{s,1}(e)&=\frac{V_{r,2}^2 - 2 V_{r,2} (V_{r,3} -16) + (16 + V_{r,3})^2}{64}\\
\theta^\ast_{s,k}(e)&=\frac{([-p_{s,0}]_++5 + V_{r,1})^2 - 2 ([-p_{s,0}]_+-5 + V_{r,1}) V_{r,k} + V_{r,k}^2}{20}, k=2,3\\
x^\ast_{s,1}(e)&=(1,\frac{V_{r,2} - V_{r,3}}{8},1)\\
x^\ast_{s,k}(e)&=(k,\frac{5 - [-p_{s,0}]_+ - V_{r,1} + V_{r,k}}{5},\frac{5 - [-p_{s,0}]_+ - V_{r,1} + V_{r,k}}{10}), k=2,3\\
A^\ast_{s,1}(e)&=\frac{[-p_{s,0}]_+}{u_{s,1}(x^\ast_{s,1}(e),\theta^\ast_{s,1}(e))-V_{r,1}}\\
A^\ast_{s,k}(e)&=1,k=2,3.
\end{align*}
At $\theta_1=3,\theta_2=\theta_3=2,\theta_{r,j}=0, j=1,2,3$ the (regular) solution is:
\begin{align*}
&V_{r,1}=\sqrt{15}-3, V_{r,k}=-1, k=2,3, [-p_{s,0}]_+=\sqrt{15}-3, [p_{s,1}]_+=\tfrac{11 - \sqrt{15}}{16}, [p_{s,k}]_+=\tfrac{5 + \sqrt{15}}{32}, k=2,3,
\end{align*}
and the proposal to the grand coalition is approved with probability $A^\ast_{s,1}(e)=\sqrt{\frac{3}{5}}$.

The second equilibria of note are those displayed in Figure \ref{fig:example}.d and correspond to agreement payoff parameter $\theta_1=4$ (holding $\theta_2=\theta_3=2,\theta_{r,j}=0, j=1,2,3$).  For these parameter values, the game is singular (not nice) and there is a continuum of equilibria in which the grand coalition $C_1$ is proposed with probability one. Multiplicity arises from non-outcome equivalent voting strategies with the proposal to the grand coalition accepted with any probability in the interval $[\frac{4 \sqrt{10}-5}{27},1]$.

\bibliography{GREGBIB}
\bibliographystyle{ecta}
\end{document}